\RequirePackage[T1]{fontenc}
\documentclass[journal,onecolumn]{IEEEtran}
\usepackage{amsmath,amssymb,amsthm,mathtools,bm}
\usepackage{cite,microtype}
\usepackage[hidelinks]{hyperref}
\allowdisplaybreaks
\newtheorem{theorem}{Theorem}
\newtheorem{proposition}{Proposition}
\newtheorem{lemma}{Lemma}
\newtheorem{corollary}{Corollary}
\theoremstyle{definition}
\newtheorem{definition}{Definition}
\theoremstyle{remark}

\DeclareMathOperator{\Var}{Var}
\DeclareMathOperator{\Cov}{Cov}
\DeclareMathOperator{\supp}{supp}
\DeclareMathOperator{\dist}{dist}

\newcommand{\E}{\mathbb E}
\newcommand{\R}{\mathbb R}
\newcommand{\C}{\mathbb C}
\newcommand{\dd}{\mathop{}\!\mathrm d}
\newcommand{\ii}{\mathrm i}
\newcommand{\capacity}{\mathsf C}
\title{Support Asymptotics of the Capacity-Achieving Input Distribution for the Gaussian Channel With Peak and Average Power Constraints via Heat Flow}
\author{Longguang Li\thanks{Longguang Li is with the SJTU Paris Elite Institute of Technology, Shanghai Jiao Tong University, Shanghai 200240, China (e-mail: llg9012@sjtu.edu.cn).}}
\begin{document}
\maketitle

\begin{abstract}
The capacity-achieving input distribution of a scalar Gaussian channel
with peak and average power constraints is known to be discrete with
finite support. In this paper, we determine the first two terms in
its support cardinality as the normalized peak amplitude $A$ tends
to infinity, with the allowed average power equal to a fixed fraction
$0<\alpha<1$ of the squared peak amplitude. Specifically, we prove that
\[
 N_\alpha(A)=\frac{3}{4\pi}\left(\frac{3\pi}{2}\right)^{1/3}A^{4/3}
   +\frac{3}{4\pi}\left(\frac{2}{3\pi}\right)^{1/3}
     \left(1+\frac{27\eta_\alpha}{70}\right)A^{2/3}
   +o(A^{2/3}),
\]
where $\eta_\alpha$ is the quadratic coefficient in the negative
logarithm of the maximum-entropy density on the normalized input
interval under the normalized power constraint. For $0<\alpha<1/3$, this density is a truncated Gaussian
and $\eta_\alpha>0$. For $\alpha\ge1/3$, it is uniform and
$\eta_\alpha=0$. Thus the average power constraint affects the
second coefficient while preserving the leading growth law.

To establish this expansion, we use Gaussian heat flow to connect
the optimality conditions with the spacing between neighboring mass
points. An exponential weight incorporates the average power
constraint into the first heat evolution, and the second acts on
the logarithm of the resulting weighted output density. The
optimality conditions require the final function to attain its
minimum over the input interval at every mass point. Analyzing
this requirement through the two evolutions determines the leading
behavior and the first correction of the averaged reciprocal spacing.
Integrating the reciprocal spacing then yields both coefficients
of the support cardinality, with the errors near the origin and
the endpoints controlled to the order needed for the correction.
\end{abstract}


\section{Introduction}\label{sec:paper-introduction}

For a scalar Gaussian channel subject to peak and average power
constraints, Smith~\cite{smith} proved that the capacity-achieving
input distribution is unique, symmetric, and discrete with finite
support. This result reduces its characterization to determining
the number, locations, and probabilities of its mass points, but
does not provide an explicit description for general constraint
values. Dytso, Yagli, Poor, and Shamai~\cite{dytso} obtained
quantitative information about this support by establishing lower
and upper bounds on its cardinality under the joint constraints.
Related structural results have been developed for quadrature
and vector Gaussian channels. Shamai and
Bar-David~\cite{ShamaiBarDavid} showed that the capacity-achieving
input of the jointly constrained quadrature channel has finitely
many amplitudes and an independent uniform phase.
Rassouli and Clerckx~\cite{RassouliClerckx} obtained an analogous
description for vector Gaussian channels with an identity channel
matrix under peak and average constraints on the squared input
norm. In that setting, the input is supported on finitely many
spheres and is uniform on each sphere. Beyond these symmetric
models, Chan, Hranilovic, and
Kschischang~\cite{ChanHranilovicKschischang} established existence
and necessary and sufficient optimality conditions for
conditionally Gaussian channels with bounded inputs and average
cost constraints, including quadratic power constraints.
Eisen, Mazumdar, and Mitran~\cite{EisenMazumdarMitran} further
proved that the optimal support has Lebesgue measure zero for
vector Gaussian channels with compact input sets and radial
even-moment constraints, including the second-moment constraint.

The present paper concerns the asymptotic support cardinality for
the scalar channel when the peak amplitude and the average power
budget increase together. We write $A$ for the peak amplitude
normalized by the noise standard deviation and take the allowed
average power to be $\alpha A^2$, with $0<\alpha<1$ fixed.
Under this scaling, the bounds of Dytso, Yagli, Poor, and
Shamai~\cite{dytso} give a lower bound of $\Omega(A)$ and an upper
bound of $O(A^2)$. More precise asymptotics have recently been
obtained under a peak constraint alone. Li~\cite{paperI} and,
independently, Fan, Zou, Gao, and Wang~\cite{fan} determined the
$A^{4/3}$ growth order and its exact leading coefficient.
These peak-only results do not determine how an additional
average power constraint changes the support cardinality.
In particular, they leave open whether its effect appears in
the leading term or in a smaller correction.

In this paper, we determine the first two terms of the support
cardinality under the joint constraints. The proof connects the
optimality conditions to the spacing between neighboring mass
points through two Gaussian heat evolutions. The quadratic power
penalty is incorporated into the first evolution by an exponential
weight, and the second acts on the logarithm of the weighted
output density. The resulting relation for the averaged reciprocal
spacing, together with estimates for the accumulated error and
the contributions near the origin and endpoints, determines both
terms after integration. Our main contributions are as follows.
\begin{enumerate}
\item We prove that, for every fixed $0<\alpha<1$, the support
cardinality has leading order $A^{4/3}$ with coefficient
$\frac{3}{4\pi}\bigl(\frac{3\pi}{2}\bigr)^{1/3}$.
Thus the leading term is independent of the prescribed power
fraction and agrees with the peak-only asymptotics.
The result holds as $A\to\infty$ over all amplitudes.
\item We determine the exact coefficient of the correction of
order $A^{2/3}$ and identify its dependence on the power fraction.
For $0<\alpha<1/3$, the normalized capacity-achieving input
converges weakly to a truncated Gaussian distribution. The
parameter of this limiting distribution determines the second
coefficient, which increases as $\alpha$ decreases.
For $\alpha\ge1/3$, the limiting input is uniform, and the
support cardinality agrees with the peak-only expansion through
order $A^{2/3}$.
\end{enumerate}

We end this section with the notation used throughout the paper.
Section~\ref{sec:paper-model} formulates the constrained and penalized
problems and states the main result. Section~\ref{sec:exact} relates
the zeros of the contact function to the two heat evolutions.
Section~\ref{sec:spacing-main} presents the spacing equation and
the estimates needed near the origin and the endpoints.
Section~\ref{sec:paper-count} integrates this equation and identifies
the limiting power multiplier to complete the proof.
Section~\ref{sec:conclusion} concludes the paper. The appendices
contain the proofs of the interpolation, spacing, and heat-flow
estimates.

\subsection*{Notation}
Throughout the paper, logarithms are natural and information is
measured in nats. For a density $p$, its differential entropy is
\begin{equation}
 \mathcal H(p)=-\int_\R p(y)\log p(y)\dd y,
\end{equation}
whenever the integral is well defined, with $0\log0=0$.
We also write $h(U)$ for the differential entropy
of a random variable $U$ with a density. Relative entropy and
mutual information are denoted by
\begin{equation}
 D(P\Vert Q)=\int\log\!\left(\frac{\dd P}{\dd Q}\right)\dd P
\end{equation}
when $P\ll Q$, with value $+\infty$ otherwise, and by
\begin{equation}
 I(U;V)=D(P_{U,V}\Vert P_U\otimes P_V),
\end{equation}
respectively. Weak convergence of probability measures is denoted
by $\Rightarrow$. For locally finite measures, the same notation
with the qualifier ``locally'' means convergence against compactly
supported continuous test functions.

For $t>0$, the Gaussian density of variance $t$ is
\begin{equation}
 \phi_t(x)=\frac{1}{\sqrt{2\pi t}}e^{-x^2/(2t)},
\end{equation}
and $\phi=\phi_1$. Whenever the integrals converge, the heat
operator acts on functions by
\begin{equation}
 \mathsf P_t f(x)=\int_\R\phi_t(x-y)f(y)\dd y
\end{equation}
and on measures by
\begin{equation}
 \mathsf P_t\nu(x)=\int_\R\phi_t(x-y)\nu(\dd y).
\end{equation}
For $f\in L^1(\R)$, our Fourier transform convention is
\begin{equation}
 \widehat f(\xi)=\int_\R e^{-\ii x\xi}f(x)\dd x.
\end{equation}
For $\mathsf D=-\ii\partial_x$, a Fourier multiplier with symbol
$m$ is defined, whenever the right side belongs to $L^2(\R)$, by
\begin{equation}
 \widehat{m(\mathsf D)f}(\xi)=m(\xi)\widehat f(\xi).
\end{equation}
We use the $L^2$ extension of the Fourier transform in this definition.

For an interval $J$, $\|f\|_{L^p(J)}$ denotes the usual Lebesgue
norm, abbreviated to $\|f\|_p$ when the domain is clear.
We use the one-dimensional description of $H^1(J)$ as the space of
locally absolutely continuous functions for which both $f$ and its
derivative are square integrable, with norm
\begin{equation}
 \|f\|_{H^1(J)}=\bigl(\|f\|_{L^2(J)}^2+\|f'\|_{L^2(J)}^2\bigr)^{1/2}.
\end{equation}
The norm $\|f\|_{C^r(J)}$ is the maximum of the
supremum norms of the derivatives through order $r$. For functions of several variables, subscripts on a mixed norm
specify the order of integration. For example,
\begin{equation}
 \|f\|_{L^2_tL^\infty_x}
 =\left(\int \bigl(\operatorname*{ess\,sup}_x|f(t,x)|\bigr)^2
          \dd t\right)^{1/2}.
\end{equation} The
distance to a set $E$ is
\begin{equation}
 \dist(x,E)=\inf_{y\in E}|x-y|.
\end{equation}
The symbol $\delta_x$ denotes a unit point mass at $x$.
For a nonzero real analytic function $f$, $Z(f)$ denotes the
number of its real zeros, counted with multiplicity.
For a real-valued function $f$, $V(f)$ denotes its number of sign
changes. When the domain is smaller than $\R$, it is
specified explicitly. Constants in $O(\cdot)$, $o(\cdot)$ and
$\asymp$ are uniform in the parameter ranges stated with the
estimate. The symbols $c$ and $C$ in inequalities denote positive
constants whose value may change between occurrences.

\section{Problem Formulation and Main Result}\label{sec:paper-model}

\subsection{The channel and the power constraint}
We consider the channel $Y=X+Z$, where $Z$ is a standard Gaussian
random variable independent of $X$. For $A>0$ and $0<\alpha<1$,
the constraints are
\begin{align}
 |X|&\le A\quad\text{almost surely},\label{eq:paper-channel}\\
 \E X^2&\le\alpha A^2.\label{eq:paper-power-constraint}
\end{align}
The corresponding capacity is
\begin{equation}\label{eq:paper-capacity}
 \capacity_A(\alpha)=\sup_{\substack{\supp P\subset[-A,A]\\
                                      \E_PX^2\le\alpha A^2}} I(P),
\end{equation}
where $I(P)=I(X;X+Z)$ for $X\sim P$. Write $P_A^\star$ for the
capacity-achieving input distribution and
$N_\alpha(A)=|\supp P_A^\star|$ for its support cardinality.

We also use the penalized problem
\begin{equation}\label{eq:paper-penalized}
 \Phi_A(\eta)=\sup_{\supp P\subset[-A,A]}
 \left\{I(P)-\frac{\eta}{A^2}\E_PX^2\right\},\qquad \eta\ge0.
\end{equation}
We denote its optimizer by $P_{A,\eta}$ and its support cardinality
by $N(A,\eta)$. The relation $\lambda=\eta/A^2$ defines the unscaled
power multiplier. Keeping $\eta$ in a fixed interval $[0,M]$ allows
the penalty to affect the normalized input distribution while
$\lambda$ tends to zero. Unless a different range is stated,
all uniform estimates below refer to $0\le\eta\le M$, with $M$
fixed and $A$ sufficiently large that $\lambda<1/2$.

\subsection{The two coefficients}
Set $c_*=3\pi/2$. The leading coefficient is
\begin{equation}\label{eq:paper-constants}
 K=\frac{3c_*^{1/3}}{4\pi}.
\end{equation}
For the correction, we use
\begin{equation}\label{eq:paper-second-constant}
 \Gamma=\frac{3}{4\pi c_*^{1/3}}.
\end{equation}
To specify the dependence on the power fraction, let
\begin{equation}\label{eq:paper-partition}
 z(\eta)=\int_{-1}^1e^{-\eta u^2}\dd u
\end{equation}
and define the truncated Gaussian density
\begin{equation}\label{eq:paper-truncated-density}
 f_\eta(u)=\frac{e^{-\eta u^2}}{z(\eta)}\mathbf1_{[-1,1]}(u).
\end{equation}
The normalized second moment of this density is
\begin{equation}\label{eq:paper-moment}
 \nu(\eta)=\int_{-1}^1u^2 f_\eta(u)\dd u=-(\log z)'(\eta).
\end{equation}
Differentiation under the integral yields
\begin{equation}
 \nu'(\eta)=-\Var_{f_\eta}(U^2)<0.
\end{equation}
Here $U$ has density $f_\eta$, and the variance is strictly positive
because $U^2$ is not constant. Direct integration gives
$\nu(0)=1/3$. For $\eta\ge1$, the substitution $v=\sqrt\eta\,u$
yields
\begin{equation}
 \nu(\eta)
 =\frac1\eta
   \frac{\int_{-\sqrt\eta}^{\sqrt\eta}v^2e^{-v^2}\dd v}
        {\int_{-\sqrt\eta}^{\sqrt\eta}e^{-v^2}\dd v}
 \le\frac1\eta
   \frac{\int_\R v^2e^{-v^2}\dd v}{\int_{-1}^1e^{-v^2}\dd v}.
\end{equation}
Consequently $\nu(\eta)\to0$, so the parameter
\begin{equation}\label{eq:paper-eta}
 \eta_\alpha=
 \begin{cases}
  \nu^{-1}(\alpha),&0<\alpha<1/3,\\
  0,&1/3\le\alpha<1
 \end{cases}
\end{equation}
is well defined. It also characterizes the maximum-entropy density
on $[-1,1]$ under the normalized second-moment constraint.
Indeed, if $p$ is any admissible density of finite entropy, then
\begin{equation}
 \mathcal H(f_{\eta_\alpha})-\mathcal H(p)
 =D(p\Vert f_{\eta_\alpha})
  +\eta_\alpha\left(\alpha-\int_{-1}^1u^2p(u)\dd u\right)\ge0.
\end{equation}
For $\alpha\ge1/3$ the second term vanishes, whereas for
$\alpha<1/3$ the density $f_{\eta_\alpha}$ has second moment
$\alpha$. Equality holds only for $p=f_{\eta_\alpha}$ almost
everywhere.

\begin{theorem}[Support cardinality under peak and average power constraints]
\label{thm:paper-leading}\label{thm:paper-second}
For every fixed $0<\alpha<1$,
\begin{equation}\label{eq:paper-second-constrained}
 N_\alpha(A)=K A^{4/3}
  +\Gamma\left(1+\frac{27\eta_\alpha}{70}\right)A^{2/3}
  +o(A^{2/3}),\qquad A\to\infty.
\end{equation}
More generally, the penalized support cardinality satisfies
\begin{equation}\label{eq:paper-second-uniform}
 \lim_{A\to\infty}\sup_{0\le\eta\le M}
 \frac{\left|N(A,\eta)-K A^{4/3}
       -\Gamma(1+27\eta/70)A^{2/3}\right|}{A^{2/3}}=0
\end{equation}
for every fixed $M<\infty$.
\end{theorem}
\begin{proof}
We first prove the uniform penalized expansion
in Eq.~\eqref{eq:paper-second-uniform}. Section~\ref{sec:exact}
constructs the two heat evolutions and identifies the contact
configurations at which the critical points can be followed
through both stages. Section~\ref{sec:spacing-main} states the
spacing equation obtained from this construction. Its proof is
given in the appendices. Section~\ref{sec:paper-count} integrates
the equation, including the errors near the origin and the
endpoints, and uses continuity to extend the expansion to every
amplitude. The same section identifies the limiting power
multiplier and thereby proves
Eq.~\eqref{eq:paper-second-constrained}.
\end{proof}

Thus the first-order term and the correction are consequences of
the same spacing equation. In particular, the leading coefficient
does not depend on the power fraction, although the limiting
input density does. For Gaussian noise of variance $\sigma^2$,
the corresponding formulas follow by replacing $A$ with $A/\sigma$.
The fraction $\alpha$ is unchanged by this normalization.

\subsection{Existence and continuity of the optimizers}
We will vary both the amplitude and the power multiplier, so we
first establish continuity on a fixed space of input laws.
Write $X=AU$ and let $Q$ be the law of $U$ on $[-1,1]$.
For $0<A\le A_0$, every corresponding output density satisfies
\begin{equation}\label{eq:multiplier-entropy-envelope}
 \frac{e^{-(|y|+A_0)^2/2}}{\sqrt{2\pi}}
 \le p_Y(y)\le
 \frac{e^{-(|y|-A_0)_+^2/2}}{\sqrt{2\pi}},\qquad y\in\R,
\end{equation}
where $s_+=\max(s,0)$. If $A_j\to A$ and $Q_j\Rightarrow Q$,
then $p_{Y_j}(y)\to p_Y(y)$ for every $y$. To verify this, subtract
the integrals of $\phi(y-A_ju)$ and $\phi(y-Au)$ against $Q_j$.
Their difference tends to zero uniformly in $u\in[-1,1]$, and the
remaining integral converges by weak convergence. Moreover,
Eq.~\eqref{eq:multiplier-entropy-envelope} implies
\begin{equation}\label{eq:entropy-integrand-majorant}
 |p_Y(y)\log p_Y(y)|
 \le C_{A_0}(1+y^2)e^{-(|y|-A_0)_+^2/2}.
\end{equation}
The right side is integrable and independent of the input law.
Dominated convergence therefore proves joint continuity of the
output entropy in $(A,Q)$.

The probability measures on $[-1,1]$ form a weakly compact set.
The additional condition $\int u^2Q(\dd u)\le\alpha$ defines a
closed subset. Since the penalty
$\eta\int u^2Q(\dd u)$ is continuous, both objectives attain their
suprema. If two input laws gave the same output density, equality
of their characteristic functions after multiplication by
$e^{-\xi^2/2}$ would imply equality of the input laws. Thus
distinct inputs give distinct outputs. Strict concavity of
entropy and linearity of the penalty now give uniqueness in
both problems.

To prove continuity of the penalized optimizer, take a convergent
sequence $(A_j,\eta_j)\to(A,\eta)$ with $A>0$. Any subsequence of
the normalized optimizing laws has a further weakly convergent
subsequence. Comparing its objective with that of an arbitrary
fixed law and passing to the limit shows that its limit maximizes
the objective at $(A,\eta)$. Uniqueness identifies this limit,
so the entire sequence converges. Joint continuity of the
objective then also gives continuity of $\Phi_A(\eta)$.

\section{Optimality and the Two Heat Evolutions}
\label{sec:exact}

The support enters the heat-flow argument through the zeros of
the optimality contact function. We first determine their possible
multiplicities and explain how these multiplicities control
changes in the support cardinality. We then construct the heat
evolutions that connect the atomic input to this contact function.

Fix $M<\infty$ and $0\le\eta\le M$, and take $A$ large enough that
$b=1-2\lambda>0$, where $\lambda=\eta/A^2$. Write
$P_*=P_{A,\eta}$, $\rho=\phi*P_*$, and $\Phi=\Phi_A(\eta)$.
With $h_Z=\frac12\log(2\pi e)$, define
\begin{equation}\label{eq:main-output-normalization}
 m=\exp\{\Phi+h_Z-\lambda\}.
\end{equation}
All asymptotic estimates in this section are uniform for
$\eta\in[0,M]$.

\subsection{The contact function and its zeros}
Define the output divergence
\begin{equation}\label{eq:main-output-divergence}
 \imath(x)=D\bigl(\mathcal N(x,1)\Vert\rho(y)\dd y\bigr)
\end{equation}
and the contact function
\begin{equation}\label{eq:contact}
 h(x)=\Phi-\imath(x)+\lambda x^2.
\end{equation}
For $x\in[-A,A]$, consider
$P_\epsilon=(1-\epsilon)P_*+\epsilon\delta_x$.
The Gaussian bounds in Eq.~\eqref{eq:multiplier-entropy-envelope}
justify differentiating its output entropy at $\epsilon=0+$.
The directional derivative of the penalized objective is therefore
\begin{equation}\label{eq:main-objective-derivative}
 \left.\frac{\dd}{\dd\epsilon}
  \bigl(I(P_\epsilon)-\lambda\E_{P_\epsilon}X^2\bigr)
 \right|_{\epsilon=0+}
 =\imath(x)-I(P_*)-\lambda\bigl(x^2-\E_{P_*}X^2\bigr)
 =-h(x).
\end{equation}
Optimality makes this derivative nonpositive. Also,
$\int\imath\,\dd P_*=I(P_*)$, so
\begin{equation}\label{eq:main-contact-optimality}
 h(x)\ge0,\qquad -A\le x\le A,
\end{equation}
and
\begin{equation}\label{eq:main-contact-equality}
 \int h(x)P_*(\dd x)=0.
\end{equation}
If $h$ were positive at a point of $\supp P_*$, continuity would
make its integral over a neighborhood of that point positive.
Eqs.~\eqref{eq:main-contact-optimality}
and~\eqref{eq:main-contact-equality} thus imply that $h$ vanishes
on the support.

To express this condition in terms of heat flow, define
\begin{equation}\label{eq:F-definition}
 \mathcal F(y)=m e^{\lambda y^2}\rho(y).
\end{equation}
Since $\mathsf P_1(y^2)(x)=x^2+1$ and
$\imath(x)=-h_Z-\mathsf P_1\log\rho(x)$, the normalization
in Eq.~\eqref{eq:main-output-normalization} gives
\begin{equation}\label{eq:contact-heat}
 h=\mathsf P_1\log\mathcal F.
\end{equation}
For every real $x$, completing the square gives
\begin{equation}\label{eq:complete-square}
 e^{\lambda y^2}\phi(y-x)
 =b^{-1/2}e^{\lambda x^2/b}\phi_{1/b}(y-x/b).
\end{equation}

\begin{proposition}
\label{prop:contacts}
For $A>0$ and $0\le\lambda<1/2$, the penalized optimal law is
unique, symmetric, and finitely supported.  If its support contains $N$ points, then both endpoints
$-A,A$ are occupied and
\begin{align}
 Z(h)&\le2N,\label{eq:zero-budget}\\
 Z(h')&\le2N-1,\label{eq:derivative-zero-budget}
\end{align}
where zeros are counted with multiplicity. The endpoint zeros of
$h$ are simple, with $h'(-A)>0>h'(A)$.  Every nonzero interior contact
is an occupied double zero.  The only possible additional contact
multiplicity is an unsupported double zero at the origin or a
fourth-order zero at an occupied origin.  Moreover, $h<0$ outside
$[-A,A]$, and $h'<0$ on $(A,\infty)$.
\end{proposition}

\begin{proof}
The existence and uniqueness argument in
Section~\ref{sec:paper-model} applies for every $A>0$.
Reflection preserves the objective and the constraint, so uniqueness
gives symmetry.
To prove finiteness of the support, use
Eq.~\eqref{eq:contact-heat} to extend $h$ to complex arguments.
For $z\in\C$,
\begin{equation}
 |\phi(z-y)|=e^{(\operatorname{Im}z)^2/2}
                    \phi(\operatorname{Re}z-y).
\end{equation}
Together with the quadratic growth of $\log\mathcal F$, this
identity supplies an integrable majorant on each compact set
of complex arguments. Differentiating under the integral shows
that $h$ is entire. The Gaussian envelope also gives
\begin{equation}\label{eq:main-contact-tail}
 h(x)=-\frac12(1-2\lambda)x^2+O(|x|+1),
 \qquad |x|\to\infty.
\end{equation}
Since $1-2\lambda>0$, the function is not identically zero.
An infinite support in $[-A,A]$ would have an accumulation point
of contact zeros, contradicting the identity theorem. The support
is therefore finite.

We next bound the zeros of $\mathcal F'$, then pass this bound
through the logarithmic heat evolution. Dividing $\mathcal F'$
by its positive Gaussian factor leaves a sum of $N$ exponentials
with distinct real exponents and affine coefficients. A nonzero
sum of this form has at most $2N-1$ real zeros with multiplicity.
For completeness, divide by the exponential with the least
exponent and differentiate twice. This removes its affine
coefficient. The resulting sum has at most $N-1$ exponential
terms, so induction and Rolle's theorem give at most
$(2N-3)+2=2N-1$ zeros. The case $N=1$ is the zero bound for
a nonzero affine function. If the second derivative vanishes
identically at an induction step, the function before
differentiation is affine and satisfies the same bound.

To pass through the second heat evolution, let $f$ be a nonzero continuous
function of polynomial growth with finitely many sign changes, and put
\begin{equation}
 L_f(x)=\int_\R e^{xy-y^2/2}f(y)\dd y.
\end{equation}
The function $L_f$ has the same zeros as $\mathsf P_1f$. If $f$ has
no sign change, $L_f$ has a strict sign. Otherwise choose a sign-change
point $a$. The function $(y-a)f(y)$ has one fewer sign change, and
Gaussian domination permits differentiation under the integral to give
\begin{equation}
 \frac{\dd}{\dd x}\bigl(e^{-ax}L_f(x)\bigr)
       =e^{-ax}L_{(\cdot-a)f}(x).
\end{equation}
Induction on the number of sign changes, followed by Rolle's theorem
with multiplicities, therefore gives $Z(\mathsf P_1f)\le V(f)$.
Apply this to $f=(\log\mathcal F)'$, which has at most linear growth.
Since $\mathcal F>0$, we obtain
\begin{equation}\label{eq:contact-zero-chain}
 Z(h')\le V(\mathcal F'/\mathcal F)\le Z(\mathcal F')\le2N-1.
\end{equation}
A final application of Rolle's theorem gives $Z(h)\le2N$.

By symmetry, either both endpoints belong to the support or
neither does. In the latter case the $N$ mass points are interior
minima, so their contact zeros contribute at least $2N$
multiplicities. Since $h$ is nonnegative on $[-A,A]$ and negative
for large $|x|$ by Eq.~\eqref{eq:main-contact-tail}, there must
also be a zero beyond the outermost mass point on each side.
This contradicts Eq.~\eqref{eq:zero-budget}. Hence both endpoints
are occupied.

The endpoint contacts and the interior mass points contribute
at least $2N-2$ multiplicities. If an endpoint had odd order at
least three, the two endpoints would add at least four more.
If an endpoint had even order, $h$ would remain positive just
outside it and would need another zero before becoming negative.
Its reflected endpoint would make the same contribution, again
adding at least four. Thus both endpoint contacts are simple.
Nonnegativity inside the interval gives their stated slopes.
Since $h$ is negative immediately outside either endpoint and
in both tails, any further exterior zero would contribute at
least two multiplicities on each side. Eq.~\eqref{eq:zero-budget}
excludes such zeros.

At a nonzero interior point, an unoccupied contact or an occupied
contact of order at least four would add at least four
multiplicities together with its reflection. Thus the only
possible multiplicity beyond $2N-2$ is a pair at the origin.
It is either a double zero at an unoccupied origin or two
additional multiplicities at an occupied origin.

It remains to determine the sign of $h'$ outside the input
interval. Let $m_p(y)=\E[X\mid X+Z=y]$ under $P_*$.
Differentiating the Gaussian mixture gives
\begin{equation}
 (\log\rho)'(y)=m_p(y)-y,\qquad |m_p(y)|\le A.
\end{equation}
Consequently Eq.~\eqref{eq:contact-heat} implies
\begin{equation}\label{eq:main-contact-derivative}
 h'(x)=-(1-2\lambda)x+\E[m_p(x+Z)].
\end{equation}
This identity makes $h'$ negative for sufficiently large positive
$x$, while the simple endpoint contact gives $h'(A)<0$.
A zero in $(A,\infty)$ would therefore contribute at
least two multiplicities, including any further zero needed
to restore the negative sign. Reflection would contribute two
more on the left. Rolle's theorem already supplies at least
$2N-3$ multiplicities in $(-A,A)$, contradicting
Eq.~\eqref{eq:derivative-zero-budget}. Hence $h'<0$ on $(A,\infty)$.
\end{proof}

For the rest of the paper, write the finite optimizer as
\begin{equation}\label{eq:main-atomic-law}
 P_{A,\eta}=\sum_{i=1}^{N}p_i\delta_{x_i},\qquad p_i>0,
\end{equation}
where the mass points are ordered according to
\begin{equation}\label{eq:main-ordered-support}
 -A=x_1<x_2<\cdots<x_N=A.
\end{equation}
The exceptional central contact in Proposition~\ref{prop:contacts}
is the only way to attain the maximal contact multiplicity.
We use the following definition to specify these configurations.

\begin{definition}[Full saturation]\label{def:full-saturation}
A penalized optimizer with $N$ support points is \emph{fully saturated}
if $Z(h)=2N$, with real zeros counted with multiplicity.
\end{definition}

Rolle's theorem and Eq.~\eqref{eq:derivative-zero-budget} then give
$Z(h')=2N-1$. The zero list of $h$ consists of each endpoint once,
each interior occupied point twice, and two additional central
multiplicities.  Thus an unoccupied origin is a double contact,
whereas an occupied origin is a fourth-order contact.  In the latter
case $h'$ has a zero of order three at the origin. All other
zeros of $h'$ are simple, since Rolle's theorem already accounts
for its full zero count. Moreover, equality throughout
Eq.~\eqref{eq:contact-zero-chain} implies that $\mathcal F'$ has
$2N-1$ simple real zeros. Indeed, each zero must change sign and
contribute just one to the count with multiplicity. In the interpolation
determinants, a triple zero of $h'$ is represented by evaluation of
the function and its first two derivatives at the same point.

Full saturation will also allow us to pass from the spacing
analysis to arbitrary amplitudes. The next proposition shows that
an increase in support cardinality can occur only near a fully
saturated configuration. Its proof compares the contact functions
after rescaling the input interval to $[-1,1]$.

\begin{proposition}\label{prop:transfer}
At any parameter $(A_0,\eta_0)$ with $\eta_0/A_0^2<1/2$, all
sufficiently close parameters satisfy
\begin{equation}\label{eq:local-count}
 N(A_0,\eta_0)\le N(A,\eta)\le N(A_0,\eta_0)+1.
\end{equation}
If the larger count occurs arbitrarily close to $(A_0,\eta_0)$,
the optimizer at $(A_0,\eta_0)$ is fully saturated.
\end{proposition}
\begin{proof}
Write $h_{A,\eta}$ for the contact function at $(A,\eta)$.
By Section~\ref{sec:paper-model}, the normalized laws converge
weakly and the optimal values converge as the parameters approach
$(A_0,\eta_0)$. In Eq.~\eqref{eq:contact-heat}, the logarithms
converge pointwise and are bounded by a common quadratic polynomial
by Eq.~\eqref{eq:multiplier-entropy-envelope}. Differentiating the
Gaussian kernel shows that $h_{A,\eta}(Au)$ and its first four
derivatives in $u$ converge uniformly on $[-1,1]$. Indeed, each
derivative of the kernel is bounded there by a polynomial times
an integrable Gaussian tail, uniformly for nearby amplitudes.

Choose disjoint relative neighborhoods of the limiting zeros.
At a zero of order $j\le4$, choose the neighborhood small enough
that the $j$th derivative is bounded away from zero. The same
holds at nearby parameters, so repeated application of Rolle's
theorem gives at most $j$ zeros there, counted with multiplicity.
Uniform convergence excludes zeros on the compact complement.
For each limiting mass point, choose its neighborhood so that
the boundary carries no limiting input mass. Weak convergence
then makes its input probability positive at all sufficiently
close parameters. The disjoint neighborhoods therefore contain
at least as many mass points as the limiting optimizer.
For the upper bound, the preceding zero estimate and
Eq.~\eqref{eq:zero-budget} give
\begin{equation}
 2N(A,\eta)-2\le Z(h_{A,\eta})
       \le Z(h_{A_0,\eta_0})\le2N(A_0,\eta_0).
\end{equation}
This proves Eq.~\eqref{eq:local-count}. An increase by one forces
equality throughout, which is exactly full saturation at the
limiting parameter.
\end{proof}

\subsection{The two heat evolutions}

We now construct the evolutions whose critical points connect
the input support to the terminal contacts. The second evolution
is already specified by Eq.~\eqref{eq:contact-heat}. To connect
its initial function to the input measure, the first evolution
must produce the weighted density $\mathcal F$ rather than
$\rho$ alone. For this purpose, define
\begin{equation}\label{eq:main-heat-time-factor}
 \vartheta(t)=1-2\lambda+2\lambda t,\qquad 0\le t\le1,
\end{equation}
and put $a(t)=\lambda/\vartheta(t)$. On the first stage let
\begin{equation}\label{eq:main-first-heat-field}
 B(t,x)=m\sqrt{\vartheta(t)}\,e^{a(t)x^2}
                  \mathsf P_tP_{A,\eta}(x),\qquad 0<t\le1.
\end{equation}
Then $B(1,x)=\mathcal F(x)$. Since $a'=-2a^2$ and
$(\log\sqrt\vartheta)'=a$, differentiating
Eq.~\eqref{eq:main-first-heat-field} gives
\begin{equation}\label{eq:main-first-heat-equation}
 B_t=\frac12B_{xx}-2a(t)xB_x,\qquad 0<t<1.
\end{equation}
On the second stage we set
\begin{equation}\label{eq:main-second-heat-field}
 B(t,x)=\mathsf P_{t-1}\log\mathcal F(x),\qquad 1<t\le2.
\end{equation}
Thus $B(2,x)=h(x)$ and $B_t=B_{xx}/2$ on this stage.
The two evolutions are joined by replacing the first-stage
terminal function with its logarithm.

We follow their spatial derivative,
\begin{equation}\label{eq:main-two-stage-derivative}
 u(t,x)=
 \begin{cases}
  \partial_x\!\left(m\sqrt{\vartheta(t)}e^{a(t)x^2}
                              \mathsf P_tP_{A,\eta}(x)\right),&0<t\le1,\\
  \partial_x\!\left(\mathsf P_{t-1}\log\mathcal F(x)\right),&1<t\le2.
 \end{cases}
\end{equation}
The first-stage derivative satisfies
\begin{equation}\label{eq:main-first-derivative-equation}
 u_t=\frac12u_{xx}-2a(t)xu_x-2a(t)u,\qquad 0<t<1,
\end{equation}
whereas on the second stage
\begin{equation}\label{eq:main-second-derivative-equation}
 u_t=\frac12u_{xx},\qquad 1<t<2.
\end{equation}
Differentiation under the Gaussian integral is justified by the
quadratic growth of $\log\mathcal F$. An integration by parts
therefore gives
\begin{equation}
 \partial_x\bigl(\mathsf P_{t-1}\log\mathcal F\bigr)
      =\mathsf P_{t-1}(\log\mathcal F)',\qquad 1<t\le2.
\end{equation}
At the join, the chain rule gives the exact relation
\begin{equation}\label{eq:main-logarithmic-join}
 u(1+,x)=\frac{u(1-,x)}{\mathcal F(x)}.
\end{equation}
Assume now that the optimizer is fully saturated. We will show
that the zeros of $u(t,\cdot)$ remain simple for $0<t<2$,
including both one-sided values at the join. Define
\begin{equation}\label{eq:heat-initial-measure}
 \mu_0=m\sqrt b\sum_{i=1}^N p_i e^{\lambda x_i^2/b}\delta_{x_i}.
\end{equation}
For the time and space rescalings, put
\begin{align}
 v(t)&=\frac{bt}{\vartheta(t)},\\
 c(t)&=\frac b{\vartheta(t)}.
\end{align}
Completing the square in Eq.~\eqref{eq:main-first-heat-field} yields
\begin{equation}\label{eq:heat-dilation}
 B(t,x)=(\mathsf P_{v(t)}\mu_0)(c(t)x).
\end{equation}
Since $v'(t)=c(t)^2>0$ and $v(1)=b$, the derivative at time $t<1$
evolves to $\mathcal F'$ by a positive dilation, multiplication by a
positive constant and Gaussian convolution for time $b-v(t)$.
The inequality $Z(\mathsf P_s f)\le V(f)$ proved for $s=1$ above
holds for every $s>0$ by rescaling. Applied to the remaining time,
it gives
\begin{equation}\label{eq:early-simple-roots}
 2N-1=Z(\mathcal F')\le V(u(t,\cdot))\le Z(u(t,\cdot))\le2N-1.
\end{equation}
The last bound follows from the exponential sum argument used in
Eq.~\eqref{eq:contact-zero-chain}. Equality in that equation gives
simplicity at $t=1$, which Eq.~\eqref{eq:main-logarithmic-join}
preserves. Applying the same inequality on both sides of a time
$1<t<2$ gives
\begin{equation}\label{eq:late-simple-roots}
 2N-1=Z(h')\le V(u(t,\cdot))\le Z(u(t,\cdot))
       \le V((\log\mathcal F)')=2N-1.
\end{equation}
Thus each zero changes sign and has multiplicity one. The implicit
function theorem continues the ordered zeros up to the join and
then from the same locations on the second stage.

For fixed $A$ the zeros stay in $[-A/b,A/b]$. On the first stage
this follows from the centers $x_i/c(t)$ of the Gaussians. On the
second it follows from
\begin{equation}
 u(t,x)=-bx+\mathbb E[m_p(x+\sqrt{t-1}\,Z)],\qquad |m_p|\le A.
\end{equation}
As $t$ increases to $2$, all spatial derivatives converge locally
uniformly to the corresponding derivatives of $h'$. If $j$ zeros
converge to one point along a subsequence, repeated applications of
Rolle's theorem give a terminal zero of multiplicity at least $j$.
Since the total multiplicity is $2N-1$, every subsequential limit is
the ordered zero list of $h'$ with precisely its multiplicities.
Thus the order of the critical points is preserved before terminal
time, and their limits identify the terminal contacts with their
multiplicities. This correspondence is the input from the heat
evolution needed in the spacing analysis.

\section{The Spacing Equation}\label{sec:spacing-main}

Each gap contributes the same amount to the integral of its
reciprocal length. The support cardinality can therefore be
recovered from a local spacing estimate. The heat-flow analysis
first gives the correction after averaging against smooth test
functions. We apply this averaging to an antiderivative of the
reciprocal spacing, so that the final integral is determined by
two endpoint values. This choice avoids a separate error estimate
for replacing each individual gap by its average.

\subsection{The counting function and its derivative}
With the ordering in Eq.~\eqref{eq:main-ordered-support}, define
the reciprocal-gap function by
\begin{equation}\label{eq:main-gap-frequency}
 q_A(x)=\frac{2\pi}{x_{i+1}-x_i},\qquad x_i<x<x_{i+1}.
\end{equation}
The values at the mass points do not affect the integrals below.
We extend $q_A$ by zero outside $[-A,A]$. Each complete gap contributes
$2\pi$ to its integral. Symmetry therefore gives the exact identity
\begin{equation}\label{eq:push8-exact-count}
 N(A,\eta)-1=\frac1\pi\int_0^A q_A(x)\dd x.
\end{equation}
Define the counting function by
\begin{equation}\label{eq:main-counting-function}
 \Theta_A(x)=\int_0^x q_A(t)\dd t.
\end{equation}
It is continuous and affine on each gap, and its increment between
two successive mass points is $2\pi$.

By symmetry, it is enough to average on the positive half of
the input interval. We stop at distance $D_0=A^{1/4}$ from the
right endpoint, where a direct bound on the remaining number
of mass points will suffice. Fix an even nonnegative function
$\varpi\in C_c^\infty(-1,1)$ with integral one. For a fixed
$\varepsilon>0$, set
\begin{equation}\label{eq:main-smoothing-width}
 \ell_A(x)=\varepsilon(A-x)^{1/3},\qquad 0\le x\le A-D_0.
\end{equation}
The interval of averaging is contained in $[-A,A]$ for large $A$.
Define
\begin{equation}\label{eq:main-smoothed-phase}
 \overline\Theta_A(x)=
     \int_{-1}^1\varpi(v)\Theta_A(x+\ell_A(x)v)\dd v
\end{equation}
and write $\overline q_A=\overline\Theta_A'$. Differentiation of
the piecewise linear function under the integral gives
\begin{equation}\label{eq:main-smoothed-frequency}
 \overline q_A(x)=\int_{-1}^1\varpi(v)
      \bigl(1+\ell_A'(x)v\bigr)q_A(x+\ell_A(x)v)\dd v.
\end{equation}
To justify the differentiation, note that $\Theta_A$ is Lipschitz
for each fixed $A$, and only finitely many values of $v$ map to
its corners. Dominated convergence gives
Eq.~\eqref{eq:main-smoothed-frequency}. Since
$|\ell_A'(x)|\le(\varepsilon/3)D_0^{-2/3}$, the weights are
nonnegative for large $A$. Their integral is one because
$\varpi$ is even. After the change of variable
$y=x+\ell_A(x)v$, differentiation instead acts on the smooth
compactly supported kernel. This also shows that
$\overline\Theta_A$ is smooth.

\subsection{The corrected spacing equation}
The next proposition contains the estimates needed for the
integration. The constant term in its differential equation
determines the leading reciprocal spacing. The linear correction
to the cubic term and the contribution of the power multiplier
both affect the next coefficient. Near the origin, a derivative
bound replaces the differential equation.

\begin{proposition}\label{prop:paper-uniform-flux}
At fully saturated optimizers, the following estimates hold uniformly
for $0\le\eta\le M$. On $0\le x\le A-D_0$,
\begin{equation}\label{eq:push8-global-smoothed-natural}
 \overline q_A(x)\asymp(A-x)^{1/3}.
\end{equation}
Let $x_*=K_*A^{1/3}\log A$, with $K_*$ a sufficiently large
fixed constant. Near the origin we have
\begin{equation}\label{eq:count-central-frequency-derivative}
 |\overline q_A'(x)|\le C A^{-2/3},\qquad 0\le x\le x_*.
\end{equation}
On the remainder of the interval,
\begin{equation}\label{eq:push8-global-smoothed-flux}
 \frac{\dd}{\dd x}
 \left(\overline q_A(x)^3-\frac32\overline q_A(x)\right)
 =-c_*-3\lambda x\overline q_A(x)+r_A(x),
 \qquad x_*\le x\le A-D_0,
\end{equation}
where
\begin{equation}\label{eq:paper-uniform-flux-remainder}
 \lim_{A\to\infty}\sup_{x_*\le x\le A-D_0}
                   (A-x)^{2/3}|r_A(x)|=0.
\end{equation}
\end{proposition}
\begin{proof}
See Appendix~\ref{app:heat-correction}.
\end{proof}

We describe how the appendices establish
Proposition~\ref{prop:paper-uniform-flux}. The first part of the
argument determines the local scale of the gaps.
Appendices~\ref{app:gaussian-geometry}
and~\ref{app:quadrature} bound individual gaps and the Gaussian
interpolation cost of isolating a mass point.
Appendix~\ref{app:leading} then identifies the exact exponential
decay rate of the weighted output density's deviation from one.
The contact conditions relate this rate to the spacing and yield
the leading local density of mass points. These estimates remain
uniform when the distance from the endpoint is any fixed
positive power of $A$.

To obtain the correction, we also need to control how the
counting function differs from the leading approximation.
Appendix~\ref{app:costs} bounds the variation of the interpolation
costs. Appendix~\ref{app:hardy-comparison} relates those costs
to a logarithmic potential of the mass points.
Appendix~\ref{app:phase} uses this potential to estimate the
counting function up to an additive constant, then controls its
derivative by a finite sum of nonnegative quadratic terms.
The estimates remain valid on intervals meeting the origin.
They provide the central error bound required for integration
without asserting a pointwise correction there.

Appendix~\ref{app:boundary} uses a single even kernel to compare
the initial atomic measure and the terminal contact conditions
with the counting phase. In Appendix~\ref{app:heat-envelopes} we
show that the resulting field has a nonvanishing limit and fix
its change of argument by following the critical points.
Appendix~\ref{app:heat-correction} uses these boundary arguments
to compute both orders of the phase curvature in one integral
identity. Applying this identity to the averaging kernel in
Eq.~\eqref{eq:main-smoothed-phase} gives
Eq.~\eqref{eq:push8-global-smoothed-flux}, including the terms
due to the varying averaging width.

\section{Integration and Proof of the Support Expansion}\label{sec:paper-count}

We now use the spacing equation to prove the support expansion.
The calculation first applies to fully saturated optimizers.
We then compare an arbitrary amplitude with two saturated
amplitudes and finally choose the multiplier that enforces the
power constraint. Normalizing the distance from the endpoint
will make the integrable singularity in the spacing correction
explicit.

\subsection{Integration at full saturation}
\begin{proposition}\label{thm:push8-global-modulation-closure}
At fully saturated optimizers,
\begin{equation}\label{eq:paper-saturated-count}
 N(A,\eta)=K A^{4/3}
       +\Gamma\left(1+\frac{27\eta}{70}\right)A^{2/3}
       +o(A^{2/3})
\end{equation}
uniformly for $0\le\eta\le M$.
\end{proposition}
\begin{proof}
We first bound the error introduced by averaging and by removing
the endpoint interval. Oddness of $\Theta_A$ and evenness of
$\varpi$ give $\overline\Theta_A(0)=0$.
At $x=A-D_0$, the averaging interval in
Eq.~\eqref{eq:main-smoothed-phase} is contained in $[A-2D_0,A]$
for large $A$. Each gap meeting this interval contributes at
most $2\pi$ to the increment of $\Theta_A$. The number of such
gaps is at most one plus the number of mass points in the interval.
The endpoint bound in Eq.~\eqref{eq:natural-endpoint-count}
therefore gives
\begin{equation}\label{eq:count-phase-end}
 0\le\Theta_A(A)-\overline\Theta_A(A-D_0)
 \le 2\pi\bigl(1+N([A-2D_0,A])\bigr)=O(A^{1/3}),
\end{equation}
where $N(I)$ counts mass points in $I$.

Put $u=(A-x)/A$ and $\tau=A^{-2/3}$. The endpoint cutoff and
the edge of the central interval correspond respectively to
\begin{align}
 u_0&=D_0/A=A^{-3/4},\\
 u_1&=1-x_*/A=1-K_*\tau\log A.
\end{align}
Define the normalized frequency
\begin{equation}\label{eq:count-depth-frequency}
 p_A(u)=A^{-1/3}\overline q_A(A(1-u)),\qquad u_0\le u\le1.
\end{equation}
Integrating $\overline\Theta_A'$ and using
Eqs.~\eqref{eq:push8-exact-count} and~\eqref{eq:count-phase-end}
yields
\begin{equation}\label{eq:count-scaled}
 \frac{\pi(N(A,\eta)-1)}{A^{4/3}}
       =\int_{u_0}^1p_A(u)\dd u+O(A^{-1}).
\end{equation}

We now determine the first variation of this integral. By
Eq.~\eqref{eq:push8-global-smoothed-natural}, $p_A(u)\asymp u^{1/3}$.
Since $\lambda A^2=\eta$, changing variables in
Eq.~\eqref{eq:push8-global-smoothed-flux} gives
\begin{equation}\label{eq:count-scaled-flux}
 \frac{\dd}{\dd u}\left(p_A^3-\frac32\tau p_A\right)
      =c_*+3\eta\tau(1-u)p_A(u)-r_A(A(1-u)),
       \qquad u_0\le u\le u_1.
\end{equation}
Eq.~\eqref{eq:paper-uniform-flux-remainder} supplies a quantity
$\epsilon_A\to0$, uniform in $\eta$, such that
\begin{equation}
 |r_A(A(1-u))|\le\epsilon_A\tau u^{-2/3},
 \qquad u_0\le u\le u_1.
\end{equation}
Its integral is at most $3\epsilon_A\tau$.
At the lower endpoint, the comparison $p_A(u)\asymp u^{1/3}$
and $u_0=A^{-3/4}$ give
\begin{align}
 p_A(u_0)^3+c_*u_0&=O(A^{-3/4})=o(\tau),\\
 \tau p_A(u_0)&=O(\tau A^{-1/4})=o(\tau).
\end{align}
Integration of Eq.~\eqref{eq:count-scaled-flux} thus yields,
uniformly on $[u_0,u_1]$,
\begin{equation}\label{eq:count-integrated-cubic}
 p_A(u)^3=c_*u+\tau\left\{\frac32p_A(u)
       +3\eta\int_{u_0}^u(1-v)p_A(v)\dd v\right\}+o(\tau).
\end{equation}

Set $p(u)=(c_*u)^{1/3}$. The expression in braces in
Eq.~\eqref{eq:count-integrated-cubic} is uniformly bounded.
Factoring $p_A^3-p^3$ and using
$p_A^2+p_Ap+p^2\ge p^2$ therefore gives
\begin{equation}\label{eq:count-dominated}
 \left|\frac{p_A(u)-p(u)}{\tau}\right|
 =\frac{|p_A(u)^3-p(u)^3|}
        {\tau\{p_A(u)^2+p_A(u)p(u)+p(u)^2\}}
 \le C u^{-2/3},\qquad u_0\le u\le u_1.
\end{equation}
This bound also controls the integral in
Eq.~\eqref{eq:count-integrated-cubic} uniformly in $\eta$,
since
\begin{equation}
 \sup_{u_0\le u\le u_1}
 \left|\int_{u_0}^u(1-v)p_A(v)\dd v
             -\int_0^u(1-v)p(v)\dd v\right|
 \le C\tau+Cu_0^{4/3}=O(\tau).
\end{equation}
For every fixed $\varepsilon>0$, we may therefore divide
Eq.~\eqref{eq:count-integrated-cubic} by the difference-of-cubes
factor to obtain, uniformly on $[\varepsilon,u_1]$ and in $\eta$,
\begin{align}
 \frac{p_A(u)-p(u)}{\tau}
 &=\frac{\frac32p(u)+3\eta\int_0^u(1-v)p(v)\dd v}
          {3p(u)^2}+o(1)\label{eq:count-pointwise}\\
 &=\frac1{2p(u)}
   +\frac{\eta}{c_*^{1/3}}
          \left(\frac34u^{2/3}-\frac37u^{5/3}\right)+o(1).
          \label{eq:count-linear-correction}
\end{align}
Indeed, Eq.~\eqref{eq:count-dominated} makes $p_A-p=O_\varepsilon(\tau)$
on this interval, and the quadratic denominator tends uniformly
to $3p^2$, which is bounded away from zero.

Both the difference quotient and its explicit approximation in
Eq.~\eqref{eq:count-linear-correction} are bounded by $Cu^{-2/3}$.
Their integrals over $[u_0,\varepsilon]$ are consequently at most
$C\varepsilon^{1/3}$. Integrating first on $[\varepsilon,u_1]$
and then letting $\varepsilon\downarrow0$ proves convergence of
the correction integral uniformly in $\eta$.
The omitted leading integral on $[0,u_0]$ is $O(u_0^{4/3})=o(\tau)$.
On $[u_1,1]$, Eq.~\eqref{eq:count-central-frequency-derivative}
gives $|p_A'|\le C$, and $p'$ is bounded there as well.
Starting with the $O(\tau)$ difference at $u_1$ in
Eq.~\eqref{eq:count-dominated}, we obtain
\begin{equation}\label{eq:count-central-integral}
 \int_{u_1}^1|p_A-p|\dd u
 \le C\{\tau(1-u_1)+(1-u_1)^2\}=o(\tau).
\end{equation}
We have now justified the first variation of the whole integral
in Eq.~\eqref{eq:count-scaled}. The leading integral is
\begin{equation}
 \int_0^1p(u)\dd u=\frac34c_*^{1/3}=\pi K.
\end{equation}
Integrating Eq.~\eqref{eq:count-linear-correction} gives
\begin{equation}
 \frac{1}{c_*^{1/3}}
 \left\{\frac34+\eta\left(\frac9{20}-\frac9{56}\right)\right\}
 =\pi\Gamma\left(1+\frac{27\eta}{70}\right).
\end{equation}
Substitution in Eq.~\eqref{eq:count-scaled} proves
Eq.~\eqref{eq:paper-saturated-count}, with a remainder uniform
for $0\le\eta\le M$.
\end{proof}

\subsection{Completion of the proof at arbitrary amplitudes}
\begin{proof}[Completion of the proof of Theorem~\ref{thm:paper-second}]
Define the comparison function
\begin{equation}\label{eq:count-comparison-function}
 G(A,\eta)=K A^{4/3}
        +\Gamma\left(1+\frac{27\eta}{70}\right)A^{2/3}.
\end{equation}
It is increasing in $A$. We first extend the expansion from
Proposition~\ref{thm:push8-global-modulation-closure} to every
parameter with $0\le\eta\le M$.

Fix $A_{\min}>\sqrt{2M}$. The local bound in
Eq.~\eqref{eq:local-count}, followed by a finite-cover argument,
bounds $N$ uniformly on compact subsets of
$[A_{\min},\infty)\times[0,M]$. On the other hand,
Eq.~\eqref{eq:weighted-support-lower} makes $N(A,\eta)$ tend to
infinity uniformly in $\eta$. For a sufficiently large target
amplitude $A$, write $n=N(A,\eta)$ and define
\begin{align}
 A_-&=\inf\{s\ge A_{\min}:N(s,\eta)\ge n\},
       \label{eq:count-lower-crossing}\\
 A_+&=\inf\{s\ge A:N(s,\eta)\ge n+1\}.
       \label{eq:count-upper-crossing}
\end{align}
Both sets are nonempty by Eq.~\eqref{eq:weighted-support-lower},
and $A_-\le A\le A_+$. Each infimum lies outside its defining
set. Indeed, the lower bound in Eq.~\eqref{eq:local-count} makes
each threshold set relatively open, whereas the left endpoint
has a smaller count. Points in the set approach its infimum
from above. The upper bound in Eq.~\eqref{eq:local-count}
therefore gives
\begin{align}
 N(A_-,\eta)&=n-1,\label{eq:count-lower-cardinality}\\
 N(A_+,\eta)&=n.\label{eq:count-upper-cardinality}
\end{align}
Since larger counts occur arbitrarily close to each comparison
amplitude, Proposition~\ref{prop:transfer} makes both optimizers
fully saturated. The compact-set count bound and
Eq.~\eqref{eq:count-lower-cardinality} show that $A_-\to\infty$
uniformly in $\eta$, and hence also $A_+\to\infty$.

We may consequently apply Eq.~\eqref{eq:paper-saturated-count}
at both comparison amplitudes to obtain
\begin{equation}\label{eq:count-endpoint-comparison}
 G(A_\pm,\eta)=n+O(1)+o(A_\pm^{2/3}).
\end{equation}
The leading term of $G$ gives
\begin{equation}
 A_\pm=\left(\frac{n}{K}\right)^{3/4}(1+o(1)),
\end{equation}
so $A_-$, $A$, and $A_+$ are comparable. By monotonicity of $G$
in its first argument,
\begin{equation}
 G(A_-,\eta)\le G(A,\eta)\le G(A_+,\eta).
\end{equation}
It follows that
\begin{equation}
 |N(A,\eta)-G(A,\eta)|
 \le\max\{|n-G(A_-,\eta)|,|n-G(A_+,\eta)|\}
 =o(A^{2/3}).
\end{equation}
All estimates are uniform for $0\le\eta\le M$, which proves
Eq.~\eqref{eq:paper-second-uniform}.

It remains to impose the power constraint. Write
\begin{equation}
 \nu_A(\eta)=\frac{1}{A^2}\E_{P_{A,\eta}}X^2.
\end{equation}
This is continuous in $\eta$ by Section~\ref{sec:paper-model}.
Comparison with the point mass at zero in Eq.~\eqref{eq:paper-penalized}
gives
\begin{equation}
 0\le\eta\nu_A(\eta)\le I(P_{A,\eta})\le\Phi_A(0).
\end{equation}
Thus $\nu_A(\eta)\to0$ as $\eta\to\infty$ for fixed $A$. Let
$\eta(A)$ be the least nonnegative $\eta$ with $\nu_A(\eta)\le\alpha$.
By continuity, either $\eta(A)=0$ or $\nu_A(\eta(A))=\alpha$.
For any admissible input law $P$, optimality at $\eta=\eta(A)$
therefore gives
\begin{align}
 I(P)&\le I(P_{A,\eta})
       +\eta\left(\frac{\E_P X^2}{A^2}-\nu_A(\eta)\right)\\
     &\le I(P_{A,\eta}).
\end{align}
Uniqueness identifies $P_A^\star$ with $P_{A,\eta(A)}$.

To identify the limiting multiplier, we compare the normalized
input law with $f_\eta$. Retain $b=1-2\eta/A^2$ and write
$L_\mu=m\sqrt b$ for the total mass of the measure in
Appendix~\ref{app:gaussian-geometry}. For $X\sim P_{A,\eta}$, define
\begin{equation}
 Y_A=\frac{\sqrt b\,(X+Z)}{A}.
\end{equation}
Eq.~\eqref{eq:weighted-output-identity} shows that its density is
\begin{equation}
 p_{Y_A}(u)=\frac{A}{L_\mu}F(Au)w_0(Au).
\end{equation}
Consequently, the weighted integral estimate in
Eq.~\eqref{eq:endpoint-flatness-integral} gives, for every bounded
Lipschitz function $g$ on $\R$,
\begin{equation}
 \frac{L_\mu}{A}\E g(Y_A)
   =\int_{-1}^1 g(u)e^{-\eta u^2/b}\dd u+O_{M,g}(A^{-1}).
\end{equation}
Taking $g=1$ identifies the normalization,
\begin{equation}
 \frac{L_\mu}{A}=z(\eta/b)+O_M(A^{-1}).
\end{equation}
For $\eta\in[0,M]$, this quantity stays bounded away from zero.
Also, $|X|\le A$ gives
\begin{equation}
 \E|Y_A-X/A|\le 1-\sqrt b+\frac{\E|Z|}{A}=O_M(A^{-1}).
\end{equation}
Dividing by $L_\mu/A$ and using $\eta/b=\eta+O_M(A^{-2})$, we obtain
\begin{equation}\label{eq:count-input-test}
 \E g(X/A)=\int_{-1}^1g(u)f_\eta(u)\dd u+O_{M,g}(A^{-1}).
\end{equation}
Since $|X|\le A$, the choice $g(u)=\min\{u^2,1\}$ yields
\begin{equation}\label{eq:count-multiplier-uniform}
 \nu_A(\eta)=\nu(\eta)+O_M(A^{-1}),\qquad 0\le\eta\le M.
\end{equation}

Choose $M$ with $\nu(M)<\alpha$. Eq.~\eqref{eq:count-multiplier-uniform}
then gives $\nu_A(M)<\alpha$ for all sufficiently large $A$,
so the selected multipliers satisfy $\eta(A)\le M$.
Let $t$ be a limit point of $\eta(A)$. Feasibility and the
equality $\nu_A(\eta(A))=\alpha$ whenever $\eta(A)>0$ imply,
using Eq.~\eqref{eq:count-multiplier-uniform},
\begin{align}
 \nu(t)&\le\alpha,\\
 t\bigl(\alpha-\nu(t)\bigr)&=0.
\end{align}
Because $\nu$ is strictly decreasing and $\nu(0)=1/3$, these
two conditions have the unique solution $t=\eta_\alpha$.
All subsequential limits are therefore equal, which proves
\begin{equation}\label{eq:paper-multiplier-limit}
 \lim_{A\to\infty}\eta(A)=\eta_\alpha.
\end{equation}
It follows from Eq.~\eqref{eq:count-input-test} that under $P_A^\star$
the law of $X/A$ converges weakly to the law with density
$f_{\eta_\alpha}$, since continuous functions on $[-1,1]$ can be
uniformly approximated by piecewise linear functions extended
constantly beyond the endpoints.
For $\alpha<1/3$, the limit $\eta_\alpha$ is positive, so
$\eta(A)>0$ and the power constraint is active for all sufficiently
large $A$. For $\alpha>1/3$,
Eq.~\eqref{eq:count-multiplier-uniform} at $\eta=0$ shows that
the optimizer under the peak power constraint alone is eventually
strictly feasible. At $\alpha=1/3$,
Eq.~\eqref{eq:paper-multiplier-limit} still gives a zero limit
without requiring finite-amplitude inactivity.
Finally, apply Eq.~\eqref{eq:paper-second-uniform} to the bounded
sequence $\eta(A)$ and use
Eq.~\eqref{eq:paper-multiplier-limit}. The resulting expansion
is Eq.~\eqref{eq:paper-second-constrained}.
\end{proof}

\section{Conclusion}\label{sec:conclusion}
This paper studied the support cardinality of the
capacity-achieving input distribution for the scalar Gaussian
channel under joint peak and average power constraints.
For a fixed power fraction $\alpha$ and peak amplitude $A$
tending to infinity, the leading term is $K A^{4/3}$.
The next term is
$\Gamma(1+27\eta_\alpha/70)A^{2/3}$, where the limiting
power multiplier $\eta_\alpha$ is determined by the second
moment of a truncated Gaussian density. Thus the power constraint
changes the second coefficient when $\alpha<1/3$, while both
coefficients agree with those under a peak power constraint alone
when $\alpha\ge1/3$.

The two terms are obtained by integrating a spacing equation
derived from the weighted heat evolution of the input and the
subsequent heat evolution of its logarithm. The contact conditions
at the end of the second evolution constrain the phase and hence
the spacing of the mass points. Estimates at the join and at
both time boundaries retain the terms that contribute to the
correction. The averaging preserves the counting function at
the origin, and the endpoint estimate controls the omitted
part of its integral. These observations yield the expansion
first at fully saturated configurations. Continuity then extends
it to every amplitude, and the moment condition selects the
multiplier corresponding to the prescribed power fraction.

\section*{Acknowledgment}
The author used GPT-6 Astra (OpenAI) to assist in developing and
checking the mathematical proofs and in drafting and revising the
manuscript. The author takes full responsibility for the content
of this paper.

\appendices

\section{Gaussian Bounds and Interpolation Identities}\label{app:gaussian-geometry}

This appendix supplies the Gaussian estimates used in the quadrature
and spacing arguments. We first prove uniform interior flatness of
the weighted output. We then compare Fisher interpolation costs by
means of confluent determinants. Throughout the estimates for an
optimizer, constants may depend on a fixed upper bound for
$\lambda A^2$, but not on the optimizer or its number of atoms.

\subsection{An identity for Gaussian convolution}
Let $\omega$ be a finite real signed measure and set
$g_t=\mathsf P_t\omega$. We record the logarithmic convexity of its
squared $L^2$ norm, which will control both translations and the
local heat evolution.
If $g_t=0$ at a positive time, then
\begin{equation}
 \|g_{t/2}\|_2^2=\int g_t\,\dd\omega=0.
\end{equation}
The semigroup identity then gives $g_s=0$ for every $s\ge t/2$.
Iterating the argument proves the same statement for all $s>0$.
In the remaining case, define $H(t)=\log\|g_t\|_2^2$. Then
\begin{align}
 H'(t)&=-\frac{\|g_t'\|_2^2}{\|g_t\|_2^2},
       \label{eq:heat-log-slope}\\
 H''(t)&=\frac{\|g_t''-H'(t)g_t\|_2^2}{\|g_t\|_2^2}\ge0 .
       \label{eq:ie-log-curvature}
\end{align}
The primes on $g_t$ denote spatial derivatives. Indeed, the first
and second time derivatives of $\|g_t\|_2^2$ are
$-\|g_t'\|_2^2$ and $\|g_t''\|_2^2$, respectively. Integration by
parts proves these identities. It is justified uniformly on compact
positive time intervals because convolution of a Gaussian derivative
with a finite measure is continuous in $L^2$ and tends to zero at
spatial infinity. Thus $H$ is decreasing and convex.

\subsection{Weighted interior flatness}

\label{sec:weighted-flatness}
The quadratic penalty can be included in a symmetric integral kernel.
For this purpose, put $b=1-2\lambda$, $r=\sqrt b$, and
$a_0=\lambda/b$, and introduce the reference density
\begin{equation}
 w_0(x)=e^{-a_0x^2}
\end{equation}
and the positive atomic measure
\begin{equation}
 \mu=mr\sum_i p_i\delta_{x_i}.
\end{equation}
For functions $q$, define the Gaussian averaging operator by
\begin{equation}
 Tq(x)=\mathbb E q(rx+rZ).
\end{equation}
It admits the symmetric integral representation
\begin{equation}
 Tq(x)=\int_{\mathbb R}K(x,y)q(y)w_0(y)\dd y,
\end{equation}
where
\begin{equation}
 K(x,y)=K_\lambda(x,y)
 =\frac{\exp[-(x^2+y^2)/2+xy/r]}{r\sqrt{2\pi}}.
\end{equation}
For measures, use the same kernel with the convention
\begin{equation}
 T\nu(x)=\int_{\mathbb R}K(x,y)\,\nu(\dd y).
\end{equation}
These conventions give $T(w_0\dd x)=1$. Define
$F=T\mu$, $v=\log F$, and $h=Tv$. Completing the square yields
\begin{equation}\label{eq:weighted-output-identity}
 F(x)=m e^{\lambda x^2/b}\rho(x/r)=\mathcal F(x/r).
\end{equation}
The corresponding contact function is
\begin{equation}\label{eq:weighted-contact-identity}
 h(x)=\Phi-\imath(x)+\lambda x^2.
\end{equation}
The optimality conditions therefore say that $h\ge0$ on $[-A,A]$
and $h(x_i)=0$ at every mass point.

\begin{proposition}\label{prop:weighted-flatness}
Fix $M<\infty$. If $A$ is sufficiently large in terms of $M$ and
$0\le\lambda A^2\le M$, then each atom of $\mu$ satisfies
\begin{equation}\label{eq:wf-individual-mass}
 \mu\{x_i\}\le C_M(1+A-|x_i|)^{-1/3}.
\end{equation}
Its total mass obeys
\begin{equation}\label{eq:wf-total-mass}
 \mu(\mathbb R)\asymp_M A.
\end{equation}
For every fixed integer $j\ge0$, the weighted output obeys
\begin{equation}\label{eq:wf-interior-derivatives}
 |(F-1)^{(j)}(x)|
 \le C_{M,j}e^{-c_{M,j}d(x)^{2/3}},
 \qquad d(x)=A-|x|\ge3.
\end{equation}
The same bound holds for
$\partial_y^j[m e^{\lambda y^2}\rho(y)-1]$, with depth $A-|y|$.
Every consecutive source gap also satisfies
\begin{equation}\label{eq:wf-gap}
 g_i:=x_{i+1}-x_i
 \le C_M(1+d(x))^{-1/3},
 \qquad x\in[x_i,x_{i+1}].
\end{equation}
All constants are uniform over the stated range of $\lambda A^2$.
\end{proposition}
\begin{proof}
We begin with a global bound for $v$. Its leading constant will also
be used in Appendix~\ref{app:quadrature}. The function $F$ is a
positive sum of variance-one Gaussians centered at $x_i/r$.
Consequently, $v''+1$ is the posterior variance of these centers
and is nonnegative.

Let $z_0$ be a point where $v$ attains its global maximum. Give
$X=x_i$ probability $K(z_0,x_i)\mu\{x_i\}/F(z_0)$ and set
$\xi=X/r-z_0$. Comparing each Gaussian at $z_0+t$ and $z_0$ gives
\begin{equation}\label{eq:wqc-increment}
 v(z_0+t)=v(z_0)-\frac{t^2}{2}+\log\E e^{t\xi}.
\end{equation}
Differentiating at $t=0$ shows that $\E\xi=0$. In particular,
$z_0$ belongs to the convex hull of the centers, so $|z_0|\le A/r$.
For a standard Gaussian $Z$ independent of $X$, define
\begin{equation}
 R=b\xi-c_0+rZ,\qquad c_0=(1-b)z_0.
\end{equation}
Since $z_0+R=rX+rZ$, averaging the contact equality gives
$\E v(z_0+R)=\E h(X)=0$.

To estimate the logarithmic term in Eq.~\eqref{eq:wqc-increment},
write $p_R$ for the density of $R$. The Gaussian conditional density
of $R$ given $\xi$ gives
\begin{equation}
 L(t):=\frac{p_R(t)}{\phi_b(t+c_0)}
      =\E\exp\bigl((t+c_0)\xi-b\xi^2/2\bigr).
\end{equation}
The conditional law of $\xi$ given $R=t$ is its original law
multiplied by the exponential in this formula and divided by $L(t)$.
Jensen's inequality consequently gives
\begin{align}
 \log\E e^{t\xi}
 &=\log L(t)+\log\E\bigl[e^{b\xi^2/2-c_0\xi}\mid R=t\bigr]\\
 &\ge\log L(t)+\E\bigl[b\xi^2/2-c_0\xi\mid R=t\bigr].
\end{align}
Integration of $L\log L\ge L-1$ against
$\phi_b(t+c_0)\dd t$ yields $\E\log L(R)\ge0$.
The remaining conditional expectation averages to $b\E\xi^2/2$,
because $\E\xi=0$. Taking expectations in
Eq.~\eqref{eq:wqc-increment} now gives
\begin{align}
 v(z_0)&\le\frac12\bigl(\E R^2-b\E\xi^2\bigr)\\
       &=\frac12\bigl(b+c_0^2-b(1-b)\E\xi^2\bigr)\\
       &\le\frac b2+\frac{(1-b)^2A^2}{2b}
          =\frac12+O_M(A^{-2}).\label{eq:wf-max-upper}
\end{align}
For $|y|\le rA$, semiconvexity at the midpoint gives
\begin{equation}
 2v(y+rZ)\le v(y)+v(y+2rZ)+bZ^2.
\end{equation}
Since $\E v(y+rZ)=h(y/r)\ge0$ and $v\le C_M$, averaging this
inequality proves $v(y)\ge-C_M$. Semiconvexity also controls the
derivative in terms of the distance below the maximum:
\begin{equation}
|v'(y)|^2\le2\{v(z_0)-v(y)\}.
\end{equation}
To verify this estimate, integrate $v''\ge-1$ to obtain
\begin{equation}
 v(y+t)\ge v(y)+v'(y)t-\frac{t^2}{2}.
\end{equation}
Set $t=v'(y)$ and bound the left side by $v(z_0)$.
The distance between the interval just treated and the center hull is
\begin{equation}
 \frac A r-rA=\frac{2\lambda A}{r}=O_M(A^{-1}).
\end{equation}
Apply the lower value bound and the derivative estimate at each
endpoint of $[-rA,rA]$. Semiconvexity then extends the lower bound
across this enlargement. Thus $|v|\le C_M$ on the center hull and,
in particular, on $[-A,A]$. The same endpoint estimates give the
global polynomial bound
\begin{equation}\label{eq:wf-poly}
|v(y)|+|h(y)|\le C_M\{1+\operatorname{dist}(y,[-A,A])^2\}.
\end{equation}
The estimate for $h=Tv$ follows by Gaussian averaging and the
contraction $x\mapsto rx$. Evaluating $F$ at the center of each
unit interval bounds the mass of $\mu$ and of $e^{a_0x^2}\mu$
on that interval. Summing Gaussian derivatives over these intervals
therefore bounds every fixed derivative of $F$, uniformly in $A$.
Comparison of each mixture term with its value at $A/r$ also gives
\begin{equation}\label{eq:wf-tail}
F(A/r+s)\le C_M e^{-s^2/2},\qquad s\ge0,
\end{equation}
and the analogous estimate in the left tail.

We next obtain a localized energy estimate from the contact equations.
Fix $x_0$ with depth $d=A-|x_0|\ge1$ and put $\epsilon=d^{-1/3}$.
For $\nu=\mu-w_0\dd y$, choose the localization weight
\begin{equation}
 w(y)=\operatorname{sech}(\epsilon(y-x_0)).
\end{equation}
Apply $T$ to the localized measure:
\begin{equation}
 \sigma=T(w^2\nu)
\end{equation}
The error made by moving the weight outside the operator is
\begin{equation}
 R_0=\sigma-w^2(F-1).
\end{equation}
Set $S=\|wv\|_2$, $R=\|R_0/w\|_2$, and
$D=\|\sigma/w\|_2$. Symmetry of $K$ gives
\begin{align}
 \int_{\mathbb R}w^2(F-1)v w_0\dd y
 +\int_{\mathbb R}vR_0w_0\dd y
 &=\int_{\mathbb R}w^2h\,d\nu,\label{eq:wf-energy}\\
 &=-\int_{\mathbb R}w^2h w_0\dd y.\label{eq:wf-contact-cancellation}
\end{align}
The first equality is self-adjointness. The second uses
$h(x_i)=0$ at every atom. The contribution outside $[-A,A]$ to
the right side, and to $S^2$, is $O(e^{-c_M/\epsilon^2})$.
Indeed, Eq.~\eqref{eq:wf-poly} applies there, while
\begin{equation}
 |y-x_0|\ge d+\operatorname{dist}(y,[-A,A]),
\end{equation}
and $\epsilon d=\epsilon^{-2}$. On $[-A,A]$ we have
$(F-1)v\ge c_Mv^2$ and $w_0\ge e^{-M/b}$. On the complement,
$(F-1)v\ge0$. Since $w_0\le1$, Cauchy--Schwarz yields
\begin{equation}\label{eq:wf-coercive}
c_MS^2\le C_Me^{-c_M/\epsilon^2}+SR.
\end{equation}
It remains to make the error $R$ small relative to $S$.
We express that error through short translations and estimate them
using Eq.~\eqref{eq:heat-log-slope}. For $\iota\in\{-1,1\}$, put
\begin{equation}
 \sigma_\iota(x)=e^{\iota\epsilon(rx-x_0)}\sigma(x).
\end{equation}
Completion of the square gives the conjugacy formula
\begin{equation}\label{eq:wf-conjugacy}
T[e^{s(y-x_0)}\eta](x)=e^{s(rx-x_0)+bs^2/2}T\eta(x+rs).
\end{equation}
In particular,
\begin{equation}
\sigma_\iota(x)=e^{b\epsilon^2/2}T[e^{\iota\epsilon(y-x_0)}w(y)^2\nu(\dd y)](x-r\iota\epsilon).
\end{equation}
Thus, after a translation and multiplication by a bounded scalar,
$\sigma_\iota$ is a variance-one Gaussian convolution. Its source
measure has total variation at most $C_M/\epsilon$, as follows from
\begin{equation}
T\eta(x)=r^{-1}\int e^{a_0y^2}\phi(x-y/r)\,d\eta(y).
\end{equation}
In the reference part, $e^{a_0y^2}$ cancels $w_0(y)$.
In the atomic part it is bounded uniformly. The unit-interval
mass bound and $e^{\iota\epsilon(y-x_0)}w(y)\le2$ therefore give
\begin{align}
 \sigma_\iota&=\mathsf P_1\omega_\iota,\\
 \|\omega_\iota\|_{\rm TV}&\le C_M/\epsilon.
\end{align}
Moreover, $\|\sigma_\iota\|_2\le C_MD$, because
\begin{equation}
 w(x)e^{\iota\epsilon(rx-x_0)}
 \le2e^{\epsilon(1-r)|x_0|}\le C_M.
\end{equation}

Expand $w^{-2}$ as a sum of exponentials and apply
Eq.~\eqref{eq:wf-conjugacy} with $s=2\iota\epsilon$. This gives the
exact commutator identity
\begin{align}\label{eq:wf-commutator}
\frac{R_0(x)}{w(x)}
=\frac{w(x)}4\sum_{\iota=\pm1}e^{\iota\epsilon(rx-x_0)}
\bigl[e^{2\iota\epsilon(1-r)x}\sigma_\iota(x)
-\sigma_\iota(x+2r\iota\epsilon)\bigr].
\end{align}
Fix $0<\theta\le1$. If $d_\iota=\|\sigma_\iota\|_2=0$, its
translation error is zero. Otherwise apply the heat identities
to $\omega_\iota$ and choose $L_0=C_M/\epsilon$ so that
$\|\mathsf P_{1/2}\omega_\iota\|_2\le L_0$. Convexity gives
$H'(1)\ge2(H(1)-H(1/2))$. Hence
Eq.~\eqref{eq:heat-log-slope} implies
\begin{equation}
 \|\sigma_\iota'\|_2\le 2d_\iota\sqrt{\log(L_0/d_\iota)}.
\end{equation}
Write $u=\log(L_0/d_\iota)$. If
$u\le\theta^2/(4\epsilon^2)$, the derivative bound is at most
$\theta d_\iota/\epsilon$. In the other case use
$\sqrt u e^{-u}\le e^{-u/2}$ and $d_\iota=L_0e^{-u}$.
Integration along the translation then yields
\begin{equation}
 \|\sigma_\iota-\sigma_\iota(\cdot+2r\iota\epsilon)\|_2
 \le 2\theta d_\iota+C_M e^{-\theta^2/(8\epsilon^2)} .
\end{equation}
The prefactors in Eq.~\eqref{eq:wf-commutator} are bounded.
For the remaining multiplicative term, on $|x|\le2A$ we have
\begin{equation}
|e^{2\iota\epsilon(1-r)x}-1|\le C_M\epsilon(1-r)A.
\end{equation}
Its $L^2$ contribution is at most $C_M\epsilon(1-r)AD$, and
\begin{equation}\label{eq:wf-drift-small}
\epsilon(1-r)A\le C_M/A.
\end{equation}

We estimate the exterior error directly. Increase the lower bound
on $A$ so that $r\ge7/8$. The atomic part satisfies
$T(w^2\mu)\le F$, whose $L^2$ norm outside $[-2A,2A]$, after
division by $w$, is $O(e^{-c_MA^2})$ by Eq.~\eqref{eq:wf-tail}.
The reference part satisfies
\begin{equation}
T(w^2)(x)=\mathbb E w^2(rx+rZ)\le C e^{-2\epsilon|rx-x_0|}.
\end{equation}
For $x>2A$, division by $w(x)$ bounds this expression by
\begin{equation}
C e^{-\epsilon(2r-1)x+\epsilon x_0}
\le C e^{-\epsilon(2r-1)x+\epsilon A}.
\end{equation}
At $x=2A$ the exponent is at most $-\epsilon A/2$.
Reflection treats the left tail, and $w(F-1)$ has the same bound.
Consequently,
\begin{equation}
 \|R_0/w\|_{L^2(\{|x|>2A\})}\le C_M\epsilon^{-1/2}e^{-c_M\epsilon A}\le C_Me^{-c_M/\epsilon^2},
\end{equation}
where the last inequality uses $A\ge d=\epsilon^{-3}$.
These estimates also establish finiteness of $R$ and $D$.
Combining the interior and exterior bounds gives
\begin{equation}\label{eq:wf-R-bound}
R\le C_M\{\theta+\epsilon(1-r)A\}D+C_Me^{-c_M\theta^2/\epsilon^2}.
\end{equation}
The definition of $R_0$ gives $D\le C_MS+R$, since the global upper
bound for $v$ implies $|F-1|\le C_M|v|$. First choose $\theta$
sufficiently small, then choose $A$ sufficiently large.
Eqs.~\eqref{eq:wf-drift-small} and~\eqref{eq:wf-R-bound} then allow
the term proportional to $R$ to be absorbed, with the result
\begin{equation}
R\le(c_M/2)S+C_Me^{-c_M/\epsilon^2}.
\end{equation}
Substitution in Eq.~\eqref{eq:wf-coercive} and solution of the
resulting quadratic inequality prove, after adjusting constants,
\begin{equation}\label{eq:wf-final-energy}
\|wv\|_2+\|\sigma/w\|_2\le C_Me^{-c_M/\epsilon^2}.
\end{equation}

We first extract the derivative estimate from this energy bound.
Taylor's formula, finite differences, and the uniform derivative
bounds for $F$ give, for sufficiently small $\delta>0$,
\begin{equation}
|(F-1)^{(j)}(x_0)|\le C_{M,j}\delta^{-j-1/2}
\|F-1\|_{L^2([x_0,x_0+(j+1)\delta])}+C_{M,j}\delta.
\end{equation}
On this interval $w$ is bounded below and $|F-1|\le C_M|v|$.
Choose
\begin{equation}
 \delta=(j+1)^{-1}e^{-c_{M,j}/\epsilon^2}
\end{equation}
with a sufficiently small positive exponent. This proves
Eq.~\eqref{eq:wf-interior-derivatives}. The physical-coordinate
estimate follows from $m e^{\lambda y^2}\rho(y)=F(ry)$ and
$A-r|y|\ge A-|y|$.

For the atoms and gaps we use two tests with bounded frequency support.
Define
\begin{align}
 \Psi(u)&=\int_{-1/2}^{1/2}\cos(\pi t)e^{\ii tu}\dd t,
             \label{eq:cosine-window}\\
 P_\ell(u)&=(\ell^2-u^2)\Psi(u)^2,\qquad \ell>\pi .
             \label{eq:cosine-gap}
\end{align}
Each of $\Psi^2$ and $P_\ell$ is an integral of $e^{\ii tu}$ against a
finite signed measure supported on $[-1,1]$. To see this, integrate
by parts, using the endpoint zeros of the cosine:
\begin{equation}
 \ii u\Psi(u)=\pi\int_{-1/2}^{1/2}\sin(\pi t)e^{\ii tu}\dd t.
\end{equation}
Now use $P_\ell=\ell^2\Psi^2+(\ii u\Psi)^2$ and add the two frequency
variables in each product. A second integration by parts yields
\begin{equation}
 (\pi^2-u^2)\Psi(u)=2\pi\cos(u/2).
\end{equation}
It follows that $\Psi(u)=O((1+u^2)^{-1})$, so both tests are
integrable. We also have $\int_\R\Psi(u)\cos(u/2)\dd u=0$.
Indeed, inserting $e^{-su^2/2}$ into that integral gives
$2\pi(\mathsf P_s f)(1/2)$, where
$f(t)=\cos(\pi t)\mathbf1_{[-1/2,1/2]}(t)$.
This tends to zero as $s\downarrow0$, because $f$ is continuous
and vanishes at $1/2$. Dominated convergence therefore gives
\begin{equation}\label{eq:cosine-positive}
 \int_\R P_\ell=(\ell^2-\pi^2)\int_\R\Psi^2>0.
\end{equation}

Completion of the square represents $\sigma=\mathsf P_1\tau$, where
\begin{equation}
 \tau(\dd z)=\frac1r\sum_i e^{a_0x_i^2}w(x_i)^2\mu\{x_i\}
                   \delta_{x_i/r}(\dd z)-w(rz)^2\dd z.
\end{equation}
For $|\xi|\le L$, the Gaussian transform identity and
Eq.~\eqref{eq:wf-final-energy} imply
\begin{align}
 \left|\int e^{\ii\xi z}\tau(\dd z)\right|
    &= e^{\xi^2/2}\left|\int e^{\ii\xi z}\sigma(z)\dd z\right|\\
    &\le e^{L^2/2}\|w\|_2\|\sigma/w\|_2
     \le C_M\epsilon^{-1/2}e^{L^2/2-c_M/\epsilon^2}.
\end{align}
Choose $L=\gamma/\epsilon$ with $\gamma^2/2<c_M$ and put
$z_c=x_0/r$. Integration against the frequency measures of the
two tests gives
\begin{equation}\label{eq:wf-bandlimited-test}
 \left|\int P(L(z-z_c))\,\tau(\dd z)\right|
       \le C_{M,\ell}e^{-c/\epsilon^2},\qquad
 P\in\{\Psi^2,P_\ell\},
\end{equation}
for some $c>0$.

If $x_0=x_i$, the atom of $\tau$ at $z_c$ has mass at least
$\mu\{x_i\}$, whereas the density of its negative part is at most
one. Positivity of $\Psi^2$ then yields
\begin{equation}
 \Psi(0)^2\mu\{x_i\}
 \le L^{-1}\int_\R\Psi^2+C_Me^{-c/\epsilon^2}.
\end{equation}
Since $\Psi(0)=2/\pi$, this proves Eq.~\eqref{eq:wf-individual-mass}
when the depth is large. The unit-interval mass bound treats the
remaining depths.

For a gap, take $x_0$ to be its midpoint and fix $\ell>\pi$.
If $g_i\ge2r\ell/L$, then $P_\ell(L(z-z_c))$ is nonpositive at
every atom. Its integral against the reference density equals
\begin{equation}
 \frac1L\int_\R P_\ell(u)\operatorname{sech}^2(\epsilon r u/L)\dd u
 =\frac1L\left(\int_\R P_\ell+o(1)\right)
\end{equation}
as $\epsilon\downarrow0$, by dominated convergence.
This positive quantity contradicts
Eqs.~\eqref{eq:cosine-positive} and~\eqref{eq:wf-bandlimited-test}.
Thus $g_i\le C_M\epsilon$ for deep midpoints. A gap is at most
twice its midpoint depth, so gaps with bounded midpoint depth
are bounded as well. Since the depth varies by at most $g_i/2$
between the midpoint and either endpoint, the resulting estimate
holds throughout the gap, proving Eq.~\eqref{eq:wf-gap}.
Finally, symmetry of the kernel gives
\begin{equation}
 \mu(\mathbb R)=\int_{\mathbb R}F(y)w_0(y)\dd y.
\end{equation}
The interior lower bound for $F$ makes this integral at least
$c_MA$. The unit-interval mass bound gives the reverse estimate
$\mu(\mathbb R)\le C_MA$. This proves Eq.~\eqref{eq:wf-total-mass}.
\end{proof}

An immediate consequence of Eq.~\eqref{eq:wf-gap} is
\begin{equation}\label{eq:weighted-support-lower}
 N(A,\eta)\ge c_M A^{4/3}.
\end{equation}
Indeed, the gaps meeting $[-A/2,A/2]$ cover an interval of length
$A$, and each has length at most $C_MA^{-1/3}$. Their number is
therefore at least $c_MA^{4/3}$, uniformly for $0\le\eta\le M$.

\begin{proposition}\label{prop:weighted-endpoint-product}
In the normalization of Proposition~\ref{prop:weighted-flatness},
let $\kappa=a_0A^2$ and $s=-h'(A)>0$. Then
\begin{equation}\label{eq:weighted-endpoint-product}
\mu\{A\}s=e^{-\kappa}+O_M(A^{-1}).
\end{equation}
For sufficiently large $A$, both $\mu\{A\}$ and $s$ are bounded
above and below by positive constants depending only on $M$.
\end{proposition}
\begin{proof}
The interior and tail estimates of
Proposition~\ref{prop:weighted-flatness} imply
\begin{equation}\label{eq:endpoint-flatness-integral}
 \int_{\mathbb R}\left(1+\frac{y^2}{A^2}\right)
       |F(y)-\mathbf1_{[-A,A]}(y)|w_0(y)\dd y=O_M(1).
\end{equation}
The interior error is bounded by the integral of
$e^{-c_Md^{2/3}}$ over depth, and the exterior error by the
Gaussian moments in Eq.~\eqref{eq:wf-tail}. The same estimates give
\begin{equation}\label{eq:fisher-count-energy}
 \int_{\mathbb R}\left(1+\frac{y^2}{A^2}\right)
       \{v(y)^2+v'(y)^2\}F(y)w_0(y)\dd y\le C_M.
\end{equation}
Indeed, the interior lower bound for $F$ transfers its derivative
estimates to $v$ and $v'$. Outside the source interval,
Eq.~\eqref{eq:wf-poly} and
$|v'|^2\le2(\sup v-v)$ bound these factors by polynomials in
the exterior distance, while $F$ has Gaussian decay.

Let $x\mu$ denote multiplication of the measure $\mu$ by the
coordinate function. Differentiation of the kernel and symmetry give
\begin{align}
 T(x\mu)(y)&=r\{F'(y)+yF(y)\},\\
 \int xh'(x)\,\mu(\dd x)
   &=r\int v'(y)T(x\mu)(y)w_0(y)\dd y\\
   &=b\int\bigl\{(v'(y))^2F(y)+yF'(y)\bigr\}w_0(y)\dd y.
\end{align}
Here $h'=rTv'$. At each interior source $h'=0$, while
symmetry gives $h'(-A)=s$ and $h'(A)=-s$. Integrating the last
term by parts therefore yields the exact identity
\begin{equation}\label{eq:endpoint-product-identity}
 2A\mu\{A\}s
 =b\int_{\mathbb R}
       \bigl\{1-2a_0y^2-(v'(y))^2\bigr\}F(y)w_0(y)\dd y.
\end{equation}
The Gaussian tails justify these integrals and remove the boundary
terms. Since $\kappa=a_0A^2$ is bounded,
Eq.~\eqref{eq:endpoint-flatness-integral} and
$(yw_0(y))'=(1-2a_0y^2)w_0(y)$ give
\begin{equation}
 \int_{\mathbb R}(1-2a_0y^2)F(y)w_0(y)\dd y
   =\int_{-A}^A(yw_0(y))'\dd y+O_M(1)
   =2Ae^{-\kappa}+O_M(1).
\end{equation}
The derivative term is $O_M(1)$ by
Eq.~\eqref{eq:fisher-count-energy}. As $b=1+O_M(A^{-2})$,
Eq.~\eqref{eq:endpoint-product-identity} proves
Eq.~\eqref{eq:weighted-endpoint-product}.
Eq.~\eqref{eq:wf-individual-mass} bounds $\mu\{A\}$ above.
The bound for $v'$ used above, together with $rA\in[-A,A]$,
also gives
\begin{equation}
 s=|rTv'(A)|\le C_M\E[1+\dist(rA+rZ,[-A,A])]
                 \le C_M(1+\E|Z|).
\end{equation}
Finally, Eq.~\eqref{eq:weighted-endpoint-product} bounds the
product away from zero because $\kappa$ is bounded. The upper
bound on each factor therefore supplies a positive lower bound
on the other.
\end{proof}

\subsection{Mixed derivatives of Fisher determinants}
\label{sec:fisher-row-bound}

Keep $b,r,a_0,w_0$, and $K$ as defined above. In this subsection
only, $\lambda$ may be any number below $1/2$, and $\mu$ may be
any nonzero finite positive atomic measure. Put $F=T\mu$ and
$v=\log F$. Define the Fisher kernel by
 
\begin{equation}\label{eq:fisher-S-definition}
 S(x,y)=\int_{\mathbb R}
 \frac{K(x,z)K(y,z)}{F(z)}w_0(z)\,dz.
\end{equation}
The defining integrals and their parameter derivatives have Gaussian
tails, locally uniformly in the source parameters. Differentiation
under the integral is therefore valid.

\begin{proposition}
\label{prop:fisher-row-bound}
For two strictly increasing lists $x=(x_1,\ldots,x_m)$ and
$y=(y_1,\ldots,y_m)$, set
\begin{align}
 D_S(x,y)&=\det[S(x_i,y_j)]_{i,j=1}^m,\\
 W_{ij}&=\partial_{x_i}\partial_{y_j}\log D_S(x,y).
\end{align}
In these derivatives, hold the kernel $S$, its defining measure
$\mu$, and the field $F$ fixed. Then
\begin{align}
 W_{ij}&>0,\label{eq:fisher-substochastic}\\
 \sum_jW_{ij}&\le1,\\
 \sum_iW_{ij}&\le1.\label{eq:fisher-substochastic-last}
\end{align}
If $V(z)=(1+a_0)z^2+v(z)$ also satisfies $V''\le C_V$, then
\begin{equation}\label{eq:fisher-row-lower}
 \min\left\{\min_i\sum_j W_{ij},\min_j\sum_i W_{ij}\right\}
 \ge\frac{1}{C_Vr^2}.
\end{equation}
These estimates are uniform in the list length and in the node
positions. The normalized determinant comparisons obtained by
integration also hold for complete confluent lists, including
blocks of multiplicity three.
\end{proposition}

The proof rests on positivity and translation identities for
exponential determinants. We establish them first.

\begin{lemma}
\label{lem:exp-determinant-mtp}
For a strictly increasing list $x$ and $r>0$, put
\begin{align}
 E_x(z)&=\det[e^{x_i z_j/r}]_{i,j=1}^m,\\
 \mathcal W_m&=\{z_1<\cdots<z_m\}.
\end{align}
Then $E_x>0$ on $\mathcal W_m$, and
\begin{equation}\label{eq:exp-z-mixed}
 \partial_{z_i}\partial_{z_j}\log E_x(z)>0,\qquad i\ne j.
\end{equation}
Thus its extension by zero, $\mathbf1_{\mathcal W_m}E_x$, is
log-supermodular in the lattice sense. In addition, if
\begin{equation}
 A_i(z)=\partial_{x_i}\log E_x(z),
\end{equation}
then
\begin{align}
 \partial_{z_j}A_i(z)&>0,\label{eq:exp-score-monotone}\\
 A_i(z+t\mathbf 1)&=A_i(z)+t/r.\label{eq:exp-score-monotone-last}
\end{align}
In particular, each $A_i$ is coordinatewise increasing and grows
at most linearly.
\end{lemma}
\begin{proof}
We first establish strict positivity, including all confluent
determinants needed in the proof. For distinct ordered real nodes
$\xi_j$ with multiplicities $n_j$, consider
\begin{equation}
 z^\ell e^{\xi_j z/r},\qquad 0\le\ell<n_j,
\end{equation}
Any nonzero linear combination of these functions has at most
$\sum_jn_j-1$ real zeros, counted with multiplicity. To prove this,
divide by the first exponential and differentiate $n_1$ times.
This removes the first polynomial. For every remaining nonzero
polynomial, differentiation preserves its degree because its
exponent is nonzero. Induction and Rolle's theorem give the zero
bound, starting from the corresponding statement for a polynomial.

It follows that square evaluation matrices are nonsingular when
each repeated node carries consecutive derivatives starting with
order zero. The same conclusion holds for repeated source rows,
since differentiation in $\xi_j$ produces the displayed functions
with positive scaling factors. For distinct ordered lists, the
determinant sign is constant. Let all $z_j$ tend to zero and divide
by their positive Vandermonde product. The limit is the positive
Vandermonde determinant in $x_i/r$, divided by
$\prod_{\ell=0}^{m-1}\ell!$. Ordered divided differences extend
this positive sign to confluent lists, because the limit is
nonsingular. Now put
\begin{align}
 E&=[e^{x_i z_j/r}]_{i,j=1}^m,\\
 L&=E^{-1}\operatorname{diag}(x_1/r,\ldots,x_m/r)E.
\end{align}
Since only column $j$ depends on $z_j$, differentiation of the
logarithmic determinant gives, for $i\ne j$,
\begin{equation}
 \partial_{z_i}\partial_{z_j}\log\det E=-L_{ij}L_{ji}.
\end{equation}
By Cramer's rule, $L_{ij}$ is the determinant obtained by replacing
column $i$ by the derivative of column $j$, divided by $\det E$.
If $i<j$, move that derivative column to the position immediately
after the value column at $z_j$. This takes $j-i$ transpositions.
If $i>j$, it takes $i-j-1$ transpositions. The ordered confluent
determinant is positive in either case, so
\begin{equation}
 \operatorname{sgn}L_{ij}=
 \begin{cases}
 (-1)^{j-i},&i<j,\\
 (-1)^{i-j-1},&i>j,
 \end{cases}
\end{equation}
and $L_{ij}L_{ji}<0$, proving Eq.~\eqref{eq:exp-z-mixed}.

To pass from differential to lattice log-supermodularity, observe
that $\mathcal W_m$ is convex and closed under coordinatewise
minimum and maximum. Given $a,c\in\mathcal W_m$, set
$q=a\wedge c$, $u=(a-c)_+$, and $w=(c-a)_+$. The four corners
$q,q+u,q+w,q+u+w$ lie in the chamber, so their whole rectangle
does as well. Since $u$ and $w$ have disjoint supports,
$f=\log E_x$ satisfies
\begin{align}
 f(a\vee c)+f(a\wedge c)-f(a)-f(c)
 &=\int_0^1\!\int_0^1
 \sum_{i,j}u_iw_j f_{ij}(q+tu+sw)\dd t\,\dd s\\
 &\ge0.
\end{align}
Extension by zero preserves the lattice inequality because the
chamber is a sublattice.

The mixed source and integration-variable derivative is positive
by the determinant identity
\begin{equation}
 E_x^2\partial_{x_i}\partial_{z_j}\log E_x=D_-D_+>0,
\end{equation}
Here $D_-$ deletes row $i$ and column $j$. The determinant $D_+$
inserts the corresponding derivative row and column immediately
after their value slots. Both are positive by the confluent
positivity just proved. Finally, the identity
\begin{equation}
 E_x(z+t\mathbf1)=e^{t\sum_kx_k/r}E_x(z)
\end{equation}
gives Eq.~\eqref{eq:exp-score-monotone-last} after differentiation
in $x_i$. Differentiating that translation identity in $t$ gives
$\sum_j\partial_{z_j}A_i=1/r$. Together with
Eq.~\eqref{eq:exp-score-monotone}, this makes $A_i$ Lipschitz with
constant $1/r$ for the sup norm on the convex chamber. Its growth
is therefore at most linear.
\end{proof}

\begin{proof}[Proof of Proposition~\ref{prop:fisher-row-bound}]
Expand the determinant of $S$ and permute the integration
variables. This writes it as the integral, over the ordered
chamber, of the product of two Gaussian minors against
$\prod_jw_0(z_j)\dd z_j/F(z_j)$. The same formula holds for
complete confluent minors by differentiation, and their integrands
are positive. The determinant identity used in
Lemma~\ref{lem:exp-determinant-mtp}, with the indicated derivative
row and column inserted, therefore proves $W_{ij}>0$.

Factoring the Gaussian terms gives the more explicit formula
\begin{equation}\label{eq:fisher-andreief}
 D_S(x,y)=c_m
 e^{-(\sum_i x_i^2+\sum_j y_j^2)/2}
 \int_{\mathcal W_m}E_x(z)E_y(z)
 e^{-\sum_jV(z_j)}\,dz,
\end{equation}
where $c_m>0$ is independent of $x,y$.
The mixture identity $v''\ge-1$ implies
\begin{equation}\label{eq:fisher-strong-convexity}
 V''\ge1+2a_0=1/b=1/r^2.
\end{equation}
Normalize the integrand in Eq.~\eqref{eq:fisher-andreief} to a
probability density $p$, and let $Z$ have this density. Define
$T_1(z)=\sum_jz_j$ and $T_V(z)=\sum_jV'(z_j)$.
The $x_i$ derivative of $\log D_S$ is
$-x_i+\mathbb EA_i(Z)$. Translating every $y_j$ by $t$
multiplies $E_y(z)$ by $e^{tT_1(z)/r}$.
Differentiating this exponential tilt yields
\begin{equation}\label{eq:row-covariance}
 \sum_jW_{ij}=\frac1r\Cov(A_i(Z),T_1(Z)).
\end{equation}

A common translation of all integration variables evaluates the
covariance with $T_V$. The chamber is invariant in this direction.
Writing $\partial_{\mathbf1}$ for its directional derivative, we have
\begin{align}
 \partial_{\mathbf1}\log p(z)&=\frac1r\sum_j(x_j+y_j)-T_V(z),\\
 \partial_{\mathbf1} A_i(z)&=\frac1r.
\end{align}
Both $\partial_{\mathbf1}p$ and
$\partial_{\mathbf1}(A_ip)$ integrate to zero. There is no boundary
in the translation direction, and the Gaussian tails remove the
terms at infinity. For justification of the factor $V'$, the convex
function $v(z)+z^2/2$ is bounded below by the affine contribution
of any one atom. Maximizing the exponential in $K$ over the atom
location bounds it above by $C+z^2/(2r^2)$. Secants over distances
$1+|z|$ then give $|V'(z)|\le C(1+|z|)$. Expanding the two
vanishing integrals proves
\begin{equation}\label{eq:row-translation-covariance}
 \Cov(A_i(Z),T_V(Z))=\frac1r.
\end{equation}

We use positive association of increasing functions under the
log-supermodular density $p$. This is the FKG inequality
\cite{FKG1971}, whose short finite-grid proof we include.
Lemma~\ref{lem:exp-determinant-mtp} makes $p$ log-supermodular,
because its one-coordinate factors cancel in the lattice inequality.
Restrict first to strictly ordered tuples in a bounded finite grid.
In one dimension, the covariance of increasing functions is
nonnegative: average the product of their differences over two
independent copies. For induction, condition on the last coordinate.
For two values $t<u$, the ratio of the conditional mass at $t$ to
that at $u$ is decreasing in the remaining coordinates, by the
lattice inequality. Extend the ratio by zero outside the smaller
support. The induction hypothesis under the conditional law at
$u$ makes the covariance of an increasing function with this
decreasing ratio nonpositive. Its conditional mean is therefore
increasing in the last coordinate. This remains true when the
function itself also increases in that coordinate. Decomposing
covariance into the mean conditional covariance and the covariance
of conditional means completes the induction.

Refine the grid and then enlarge the box. Gaussian tails and
the linear growth of $A_i,T_1,T_V$ justify the limits and give
the continuous association inequality required here.

By Eq.~\eqref{eq:fisher-strong-convexity}, the function
$T_V-r^{-2}T_1$ is increasing, as is $A_i$.
Positive association and Eqs.~\eqref{eq:row-covariance}
and~\eqref{eq:row-translation-covariance} give
\begin{equation}
 0\le\Cov(A_i,T_V-r^{-2}T_1)
     =\frac1r\left(1-\sum_j W_{ij}\right).
\end{equation}
If $V''\le C_V$, apply the same argument to the increasing
function $C_VT_1-T_V$ to obtain the lower row bound
$\sum_jW_{ij}\ge1/(C_Vr^2)$. Symmetry gives the column bounds.

For complete confluent lists, first separate coinciding coordinates
into strictly increasing lists. Apply the normalized determinant
comparison to these lists and then take divided differences
within each block. The estimates are uniform in the separation.
The divided differences converge to derivative representers, and
the factors from each row and column block cancel in
\begin{equation}
 \log D_S(s,t)-\tfrac12\log D_S(s,s)
 -\tfrac12\log D_S(t,t).
\end{equation}
The limiting determinants are positive by strict confluent total
positivity, so the comparison inequalities survive the limit.
This treats arbitrary fixed multiplicities, including the central
triple row associated with a quartic terminal contact. It requires
no differentiation with respect to an unsplit repeated coordinate.
\end{proof}

\subsection{The terminal cofactor identity}
\label{sec:fisher-support-count}
Assume from now on that the optimizer is fully saturated. Keep
the Fisher kernel of Eq.~\eqref{eq:fisher-S-definition} and the
complete terminal critical-root list fixed when varying source
parameters in a determinant.

Write $\mu_i=\mu\{x_i\}$ and let
$\mathcal D_y=\partial_y-2a_0y$. Differentiation of $K$ gives

\begin{equation}
 \mathcal D_yK(y,z)=-r^{-1}\partial_zK(y,z).
\end{equation}
After summing against the source masses and integrating, this gives
\begin{equation}\label{eq:fisher-count-null}
\sum_i\mu_i\mathcal D_{x_i}S(x,x_i)
=-r^{-1}T(v')(x)=-r^{-2}h'(x).
\end{equation}
List the zeros of $h'$ as $z=(z_1,\ldots,z_{2N-1})$, with their
terminal multiplicities. Form the matrix whose rows are these
evaluations and whose columns are the value and covariant derivative
at each source. Eq.~\eqref{eq:fisher-count-null}, differentiated at
repeated rows, gives a null vector with zero value entries and
derivative entries $\mu_i$.

For a minor obtained by deleting a derivative column, subtracting
the covariant correction leaves its determinant unchanged.
The remaining columns form the complete confluent list $s^{(i)}$,
which contains $x_i$ once and every other source twice. Its
determinant is positive. Thus the matrix has full row rank, and
its signed cofactors determine the null vector. The deleted
derivative columns have the same cofactor sign, so
\begin{equation}\label{eq:fisher-count-cofactor}
\frac{D_S(z,s^{(i)})}{D_S(z,s^{(j)})}=\frac{\mu_i}{\mu_j}.
\end{equation}
Here $D_S$ denotes a complete confluent determinant when either
list has repetitions. In the RKHS $\mathcal H_S$, define the
derivative interpolation cost by
\begin{equation}\label{eq:fisher-cardinal-cost}
c_i=\min\{\|\gamma\|_{\mathcal H_S}^2:
\gamma(x_j)=0,\ \gamma'(x_j)=\delta_{ij}\text{ for all }j\}.
\end{equation}
Let $M_S$ be the Gram matrix of the value and ordinary derivative
representers, in that order at every source. Confluent positivity
makes it invertible. Orthogonal projection onto their span
preserves the interpolation constraints and cannot increase the
norm. The minimizing coefficients therefore solve the Gram system
with unit right side in the derivative slot at $x_i$.
Its squared norm is the corresponding diagonal entry of $M_S^{-1}$.
The cofactor formula gives
\begin{equation}
 c_i=\frac{D_S(s^{(i)},s^{(i)})}{\det M_S}.
\end{equation}
Define the normalized logarithmic determinant by
\begin{equation}
L_S(s,t)=\log D_S(s,t)-\tfrac12\log D_S(s,s)
-\tfrac12\log D_S(t,t),
\end{equation}
Combining the two cofactor formulas yields the exact identity
\begin{equation}\label{eq:fisher-count-L}
L_S(s^{(i)},z)-L_S(s^{(j)},z)
=\log\frac{\mu_i}{\mu_j}-\tfrac12\log\frac{c_i}{c_j}.
\end{equation}
For a triple central row, the same argument uses
Eq.~\eqref{eq:fisher-count-null} and its first two row derivatives.

\subsection{A bounded endpoint interpolation cost}
The feature representation of Eq.~\eqref{eq:fisher-S-definition}
implies
\begin{equation}\label{eq:fisher-count-rkhs}
\|Tf\|_{\mathcal H_S}^2\le\int f(z)^2F(z)w_0(z)\,dz
\end{equation}
whenever the integral is finite. We use the integral bound already
proved in Eq.~\eqref{eq:fisher-count-energy}.

Gaussian integration by parts gives
\begin{equation}
xTv(x)=T\{zv(z)/r-rv'(z)\}(x).
\end{equation}
Set $s_A=-h'(A)>0$ and define
\begin{equation}
\gamma_N(x)=-\frac{(1+x/A)h(x)}{2s_A}.
\end{equation}
This function is zero at every source. Its derivative is one at
$A$ and zero at every other source, including $-A$.
The integration-by-parts identity shows that it equals $Tk$ for
\begin{equation}
k(z)=-\frac{v(z)+\{zv(z)/r-rv'(z)\}/A}{2s_A}.
\end{equation}
Eqs.~\eqref{eq:fisher-count-rkhs} and~\eqref{eq:fisher-count-energy}
bound its squared norm by $C_Ms_A^{-2}$.
Proposition~\ref{prop:weighted-endpoint-product} bounds
$\mu_Ns_A$ below, so
\begin{equation}\label{eq:fisher-count-endpoint}
 \frac{c_N}{\mu_N^2}\le\frac{C_M}{(\mu_Ns_A)^2}\le C_M.
\end{equation}

\subsection{Complex evaluation and a local source count}
Proposition~\ref{prop:weighted-endpoint-product} bounds the mass
at each endpoint below by $c_M$. For $y\ge A$, we also have
\begin{equation}
K(y,A)=K(A,A)e^{-(y-A)^2/2+A(1/r-1)(y-A)}
\ge c_Me^{-(y-A)^2/2}.
\end{equation}
Combining the endpoint contribution with the interior lower bound
gives the global estimate
\begin{equation}\label{eq:fisher-count-F-lower}
F(y)\ge c_Me^{-\operatorname{dist}(y,[-A,A])^2/2}.
\end{equation}
For real $X$, put $D_X=\operatorname{dist}(X,[-A,A])$,
$a=(1+b)/(2b)$, and $m_X=2rX/(1+b)$. Then
\begin{equation}
K(X,y)^2w_0(y)=\frac{1}{2\pi r^2}
 e^{2\lambda X^2/(1+b)}e^{-a(y-m_X)^2}.
\end{equation}
Since $a\ge1$ and $|m_X|\le|X|$, we may use
\begin{equation}
\tfrac12\operatorname{dist}(y,[-A,A])^2
\le\tfrac34(y-m_X)^2+\tfrac32D_X^2.
\end{equation}
Substitute Eq.~\eqref{eq:fisher-count-F-lower} and integrate the
remaining Gaussian. The inequalities $X^2\le2A^2+2D_X^2$ and
$\lambda A^2\le M$ then give, for sufficiently large $A$,
\begin{equation}\label{eq:fisher-count-diagonal}
S(X,X)\le C_Me^{2\lambda X^2/(1+b)+(3/2)D_X^2}
\le C_Me^{3D_X^2}.
\end{equation}
For $z=X+\ii Y$, direct evaluation of the modulus gives
\begin{equation}
\int|K(z,y)|^2\frac{w_0(y)}{F(y)}\,dy=e^{Y^2}S(X,X).
\end{equation}
The feature map is therefore entire, locally in its Hilbert norm.
Every RKHS function extends holomorphically to the plane, with
\begin{equation}\label{eq:fisher-count-complex}
|\gamma(X+\ii Y)|^2\le
C_M\|\gamma\|_{\mathcal H_S}^2e^{Y^2+3D_X^2}.
\end{equation}

For an interval $J$, write
\begin{equation}\label{eq:local-count-notation}
 N(J)=\sum_{i=1}^{N}\mathbf1_J(x_i)
\end{equation}
for the number of mass points it contains. Let $\gamma_i$ be the
minimum-norm derivative interpolant at $x_i$. If $H\ge1$ and
$|z|\le2H$, Eq.~\eqref{eq:fisher-count-complex} yields
\begin{equation}
|\gamma_i(x_i+z)|\le C_M\sqrt{c_i}\,e^{C_MH^2}.
\end{equation}
The entire function $G_i(z)=\gamma_i(x_i+z)/z$ has $G_i(0)=1$.
At every other source it has a zero of order at least two.
Jensen's formula on the circle of radius $2H$ consequently gives
\begin{equation}
2\log2\,\{N([x_i-H,x_i+H])-1\}
\le\tfrac12\log c_i+C_MH^2+C_M-\log(2H).
\end{equation}
If a zero lies on the outer circle, use nearby radii and take the
limit. In particular,
\begin{equation}\label{eq:fisher-count-window}
N([x_i-H,x_i+H])\le C_M\{1+\log^+c_i+H^2\}.
\end{equation}
Only the complex evaluation bound was used, so translation
invariance of $S$ is unnecessary.

\subsection{Cost comparison from the terminal roots}
The terminal contact geometry, together with the exhausted zero
budget, places each critical root within a fixed number of source
gaps. One convenient bracket is
\begin{equation}\label{eq:fisher-count-root-bracket}
x_{\max(1,k-2)}\le z_\ell\le x_{\min(N,k+2)},
\quad \ell\in\{2k-1,2k\}\cap\{1,\ldots,2N-1\}.
\end{equation}
The bracket includes central multiplicities. For every list $s(u)$
on the segment from $s^{(i)}$ to $s^{(j)}$, it supplies bounds
$B_\ell$, independent of $u$, such that
\begin{equation}
|z_\ell-s_\ell(u)|\le B_\ell,\qquad 0\le u\le1.
\end{equation}
Each $B_\ell$ is a sum of a bounded number of neighboring source
gaps, and every gap occurs in a bounded number of these sums.
Using these fixed bounds allows us to average the mixed derivative
matrix without changing the displacement estimates.

The upper gap bound implies the tail estimate
\begin{equation}\label{eq:fisher-count-tail-gap}
\sum_{g_j>t}g_j^2\le C_Mt^{-2},\qquad t>0.
\end{equation}
Indeed, if $g_j>t$, Eq.~\eqref{eq:wf-gap} places that gap in the
two endpoint regions of depth at most $C_Mt^{-3}$. On the gap,
\begin{equation}
 g_j^2=\int_{x_j}^{x_{j+1}}g_j\,\dd x
 \le C_M\int_{x_j}^{x_{j+1}}(1+d(x))^{-1/3}\dd x.
\end{equation}
Integrating over those endpoint regions proves
Eq.~\eqref{eq:fisher-count-tail-gap}.

To apply Proposition~\ref{prop:fisher-row-bound}, first split
repeated sites using the same increasing perturbation in each
list. Write $s=s^{(i)}$, $t=s^{(j)}$,
$c(u)=t+u(s-t)$, and $f(s,t)=\log D_S(s,t)$.
Symmetry of $f$ gives
\begin{equation}
\partial_{s_k}L_S(s,z)=\partial_{s_k}f(s,z)-\partial_{s_k}f(s,s).
\end{equation}
Two applications of the fundamental theorem of calculus yield
\begin{equation}\label{eq:cofactor-path}\begin{aligned}
L_S(s,z)-L_S(t,z)
={}&\int_0^1\!\int_0^1\sum_{k,\ell}(s_k-t_k)
W_{k\ell}\bigl(c(u),c(u)+v(z-c(u))\bigr)\\
&\hspace{37mm}\cdot(z_\ell-c_\ell(u))\dd v\,\dd u.
\end{aligned}\end{equation}
All lists on these segments remain ordered. Put
\begin{equation}
 \alpha_k=|s_k^{(i)}-s_k^{(j)}|.
\end{equation}
Taking absolute values and inserting the fixed $B_\ell$ yields
\begin{equation}\label{eq:fisher-count-mean-value}
|L_S(s^{(i)},z)-L_S(s^{(j)},z)|
\le\sum_{k,\ell}\overline W_{k\ell}\alpha_k B_\ell,
\end{equation}
Here $\overline W$ is the average of $W$ over the square in
Eq.~\eqref{eq:cofactor-path}. Its entries are nonnegative, and its
row and column sums are at most one. The cofactor lists also satisfy
$\sum_k\alpha_k=|x_i-x_j|=:L$.

For passage to confluent lists, divide each distinct-list determinant
by the full Vandermonde product in each argument. Ordered divided
differences give a smooth, positive extension of this quotient.
The factors cancel in $L_S$ and have zero mixed derivatives
between the two arguments. Eq.~\eqref{eq:cofactor-path} therefore
passes to the limit even where the multiplicities change.

Choose a threshold $t>0$. Terms with $B_\ell\le t$ contribute at
most $tL$. For $\alpha_k\le t<B_\ell$, use
$\alpha_kB_\ell\le B_\ell^2$. If both factors exceed $t$, use
\begin{equation}
 \alpha_kB_\ell\le\alpha_k^2+B_\ell^2.
\end{equation}
The row and column bounds, the bounded overlap of the gap sums,
and Eq.~\eqref{eq:fisher-count-tail-gap} now give
\begin{equation}
\sum_{k,\ell}\overline W_{k\ell}\alpha_kB_\ell
\le C_M(tL+t^{-2}).
\end{equation}
For $L\ge1$, take $t=L^{-1/3}$ to obtain
\begin{equation}\label{eq:fisher-count-holder}
|L_S(s^{(i)},z)-L_S(s^{(j)},z)|\le C_M|x_i-x_j|^{2/3}.
\end{equation}
For $0<L<1$, the uniform bound on $B_\ell$ gives $C_ML$,
which is at most $C_ML^{2/3}$. The case $L=0$ is immediate.
Apply Eq.~\eqref{eq:fisher-count-holder} with $x_j$ equal to the
nearer endpoint of $[-A,A]$. If $d_i=A-|x_i|$, then
Eqs.~\eqref{eq:fisher-count-L} and~\eqref{eq:fisher-count-endpoint}
give
\begin{equation}
\log\frac{c_i}{\mu_i^2}\le C_M+C_Md_i^{2/3}.
\end{equation}
Since $\mu_i\le C_M$, it follows that
\begin{equation}\label{eq:fisher-count-ci}
\log c_i\le C_M(1+d_i)^{2/3}.
\end{equation}

\subsection{Stationarity from the value cofactors}
\label{sec:fisher-stationarity}
The derivative-column cofactors gave Eq.~\eqref{eq:fisher-count-L}.
The vanishing value-column cofactors give a different consequence:
stationarity with respect to the singleton source. In this
derivative the kernel $S$ and terminal-root list $z$ remain fixed.
Thus the proposition concerns a determinant parameter, rather
than a varying optimizer.

\begin{proposition}
\label{prop:fisher-singleton-stationarity}
At a fully saturated optimizer, let $s^{(i)}(t)$ consist of the
singleton $t$ and two copies of every source other than $x_i$.
Then
\begin{equation}\label{eq:fisher-singleton-stationarity}
\left.\frac{d}{\dd t}\log D_S(z,s^{(i)}(t))\right|_{t=x_i}
=2a_0x_i.
\end{equation}
The same formula holds with the complete confluent source and
terminal lists.
\end{proposition}
\begin{proof}
The matrix associated with Eq.~\eqref{eq:fisher-count-null} has
a null vector with zero value entries and derivative entries
$\mu_i$. Delete the value column at $x_i$. At every other source,
adding a multiple of the companion value column removes the
covariant correction. Only the covariant derivative column at
$x_i$ remains unpaired. The resulting determinant is
\begin{equation}
\left.(\partial_t-2a_0t)D_S(z,s^{(i)}(t))\right|_{t=x_i}.
\end{equation}
The corresponding entry of the null vector is zero, so this
determinant vanishes. Division by the positive minor
$D_S(z,s^{(i)}(x_i))$ proves
Eq.~\eqref{eq:fisher-singleton-stationarity}.
These column operations also apply to derivative rows at repeated
terminal zeros. Here the determinant is the original confluent
one, because the singleton varies in only one argument.
\end{proof}

\section{Proof of Proposition~\ref{prop:q-natural-separation}}\label{app:quadrature}
\label{sec:quadrature-natural}

\subsection{Curvature of the quadrature kernel}

\label{sec:weighted-quadrature-curvature}

We first construct the positive quadrature kernel and estimate its
curvature. These preliminary estimates require no saturation.
Throughout, $F=T\mu$, $v=\log F$, and $h=Tv$ are the aligned fields
of Appendix~\ref{app:gaussian-geometry}.

\begin{proposition}
\label{prop:weighted-quadrature-curvature}
Suppose $0\le\lambda A^2\le M$ and $A$ is sufficiently large in
terms of $M$. Define
\begin{align}
 M_A&=\frac b2+\frac{(1-b)^2A^2}{2b},\\
 \omega(y)&=\frac{\log F(y)}{F(y)-1}
\end{align}
using the continuous value $\omega=1$ where $F=1$. Then
\begin{equation}\label{eq:wqc-maximum}
 \sup_{y\in\mathbb R}\log F(y)\le M_A
 =\frac12+O_M(A^{-2}).
\end{equation}
Let
\begin{align}
 \Psi(v)&=-\log\int_0^1e^{tv}\dd t,\\
 \kappa_{\mathrm Q,A}&=2+\Psi'(M_A),\\
 \kappa_{\mathrm Q}&=4-(1-e^{-1/2})^{-1}>\frac43.
\end{align}
The positive weight $\omega$ satisfies
\begin{align}
 (\log\omega)''&\le2-\kappa_{\mathrm Q,A},\label{eq:wqc-curvature}\\
 \kappa_{\mathrm Q,A}&=\kappa_{\mathrm Q}+O_M(A^{-2}).\label{eq:wqc-curvature-last}
\end{align}
The symmetric kernel
\begin{equation}\label{eq:wqc-kernel}
 Q_A(x,t)=\int_{\mathbb R}K(x,y)K(t,y)
                    \omega(y)w_0(y)\dd y
\end{equation}
represents the contact function by the exact quadrature formula
\begin{equation}\label{eq:wqc-quadrature}
 h(x)=\int_{\mathbb R}Q_A(x,t)
                    \bigl(d\mu(t)-w_0(t)\dd t\bigr).
\end{equation}
Thus every row associated with a contact zero, including its
prescribed derivatives, has the same integral against $\mu$ and
$w_0(t)\dd t$. The kernel $Q_A$ is strictly totally positive,
also for complete confluent value and derivative lists.
\end{proposition}

\begin{proof}
The maximum estimate is Eq.~\eqref{eq:wf-max-upper}.
Under the exponential tilt of Lebesgue measure on $[0,1]$,
$-\Psi'$ is the mean of $t$ and $-\Psi''$ is its variance.
Hence $\Psi$ is decreasing and concave. Together with $v''\ge-1$,
this gives
\begin{equation}
 (\log\omega)''
 =\Psi''(v)(v')^2+\Psi'(v)v''
 \le-\Psi'(v)\le-\Psi'(M_A)=2-\kappa_{\mathrm Q,A}.
\end{equation}
Since $\Psi'(1/2)=2-(1-e^{-1/2})^{-1}$, the expansion of $M_A$
and smoothness of $\Psi'$ prove
Eq.~\eqref{eq:wqc-curvature-last}. The inequality
$\kappa_{\mathrm Q}>4/3$ follows from
$e^{1/2}>1+1/2+1/8>8/5$.

Now use $F-1=T(\mu-w_0\dd t)$ and $\log F=\omega(F-1)$ in
$h=T\log F$. Kernel symmetry and Fubini's theorem yield
Eq.~\eqref{eq:wqc-quadrature}. Gaussian tails and the polynomial
bound for $\log F$ justify this calculation and its differentiated
versions. For increasing lists $\boldsymbol u,\boldsymbol t$
of length $n$, Andreief's identity gives
\begin{equation}
 \det[Q_A(u_i,t_j)]_{i,j=1}^n
 =\int_{y_1<\cdots<y_n}
     \det[K(u_i,y_j)]_{i,j=1}^n
     \det[K(t_i,y_j)]_{i,j=1}^n
     \prod_{j=1}^n\omega(y_j)w_0(y_j)\,d\mathbf y>0.
\end{equation}
The exponential kernel is strictly totally positive, so each
Gaussian minor in the integrand is positive. Applying the same
identity with derivative rows proves the confluent assertion.

We next factor the determinants in a form that will be used for
both cardinal functions and the contact remainder. Define
\begin{equation}
 \Delta(\boldsymbol u)=\prod_{i<j}(u_j-u_i)
\end{equation}
and define the divided determinant by
\begin{equation}
 J_n(\boldsymbol u;\boldsymbol y)
   =\frac{\det[e^{u_i y_j/r}]_{i,j=1}^n}
          {\Delta(\boldsymbol u)}.
\end{equation}
For $y_1<\cdots<y_n$, integration of consecutive determinant
columns gives the recursion
\begin{equation}\label{eq:q-interlacing-recursion}
\begin{aligned}
 J_n(\boldsymbol u;\boldsymbol y)
 ={}&r^{-(n-1)}
 \int_{y_1}^{y_2}\cdots\int_{y_{n-1}}^{y_n}
 \exp\!\left\{\frac{u_n}{r}
       \left(\sum_{j=1}^n y_j-\sum_{j=1}^{n-1}z_j\right)\right\}\\
 &\hspace{22mm}\cdot
 J_{n-1}((u_1,\ldots,u_{n-1});\boldsymbol z)\,
 \dd z_1\cdots\dd z_{n-1},
\end{aligned}
\end{equation}
with initial case $J_1(u_1;y_1)=e^{u_1y_1/r}$.
To verify Eq.~\eqref{eq:q-interlacing-recursion}, first factor
$e^{u_n\sum_jy_j/r}$ from the determinant. Replace consecutive
columns by their differences and integrate
$e^{(u_i-u_n)z/r}$ over $[y_j,y_{j+1}]$.
The factor in row $i$ is $r/(u_i-u_n)$. The signs cancel, and
\begin{equation}
 \Delta(\boldsymbol u)
   =\Delta(u_1,\ldots,u_{n-1})\prod_{i<n}(u_n-u_i)
\end{equation}
leaves the stated prefactor $r^{-(n-1)}$.

Iterating Eq.~\eqref{eq:q-interlacing-recursion} represents $J_n$
as a positive Laplace transform in $\boldsymbol u$. The underlying
measure is Lebesgue measure on a bounded set of successive
interlacing lists, multiplied by positive powers of $r^{-1}$.
The exponent is linear in $\boldsymbol u$, while the integration
set is independent of it. The formula consequently extends to
coinciding source coordinates.

Apply this representation to the two exponential determinants in
Andreief's identity. The result is
\begin{equation}\label{eq:q-determinant-laplace}
 \det[Q_A(u_i,t_j)]_{i,j=1}^n
 =C_n e^{-(\|\boldsymbol u\|^2+\|\boldsymbol t\|^2)/2}
       \Delta(\boldsymbol u)\Delta(\boldsymbol t)
       \mathcal L_n(\boldsymbol u,\boldsymbol t),
\end{equation}
where $C_n=(2\pi r^2)^{-n}>0$ and
\begin{equation}
\begin{aligned}
 \mathcal L_n(\boldsymbol u,\boldsymbol t)
 ={}&\int_{y_1<\cdots<y_n}
       J_n(\boldsymbol u;\boldsymbol y)
       J_n(\boldsymbol t;\boldsymbol y)\\
 &\hspace{12mm}\cdot
       \prod_{j=1}^n\omega(y_j)e^{-(1+a_0)y_j^2}\,
       \dd\boldsymbol y
\end{aligned}
\end{equation}
is a positive Laplace transform jointly in its two source lists.
Gaussian tails give all real exponential moments. For confluence,
divide by the within-block Vandermonde factors before taking the
limit. The integration measure remains the same, and the residual
Vandermonde and factorial factors are positive. Thus the
representation also applies to every complete confluent list used
below.
\end{proof}

For later use, define the effective determinant constant
\begin{equation}\label{eq:quadrature-effective-curvature}
 \kappa_{\mathrm Q,A}^{\mathrm{eff}}
   =b(\kappa_{\mathrm Q,A}+2a_0)
   =\kappa_{\mathrm Q}+O_M(A^{-2})>\frac43.
\end{equation}
The curvature estimate in Eq.~\eqref{eq:wqc-curvature} gives
\begin{equation}
 \frac{\dd^2}{\dd y^2}
 \bigl((1+a_0)y^2-\log\omega(y)\bigr)
 \geq\kappa_{\mathrm Q,A}+2a_0.
\end{equation}
Proposition~\ref{prop:weighted-folded-determinant} applies this
lower bound to the folded kernel. The factor $b=r^2$ comes from
the source scaling $x/r$.

\subsection{Positive cardinal functions and local separation}
\label{sec:q-cardinal-separation}

Exact quadrature provides nonnegative cardinal functions with
known integrals. Factoring their zeros reduces the required local
estimates to inequalities for real exponential sums.

\begin{proposition}
\label{prop:q-natural-separation}
Fix $M<\infty$. At a sufficiently large fully saturated optimizer
with $0\le\lambda A^2\le M$, put $d_i=A-|x_i|$.
There exist $c,C>0$, depending only on $M$, such that
\begin{equation}\label{eq:q-natural-masses}
 c(1+d_i)^{-1/3}\leq\mu_i\leq C(1+d_i)^{-1/3},
 \qquad 1\leq i\leq N,
\end{equation}
and
\begin{equation}\label{eq:q-natural-gaps}
 c(1+d_i)^{-1/3}\leq x_{i+1}-x_i
                  \leq C(1+d_i)^{-1/3},
 \qquad 1\leq i<N.
\end{equation}
Both estimates remain valid with $d_{i+1}$ in place of $d_i$.
\end{proposition}

\begin{proof}
The proof combines the upper mass and gap estimates with the
interpolation-cost bound and exact quadrature. Keep
$b=1-2\lambda$, $r=\sqrt b$, $a_0=\lambda/b$, and
$w_0(t)=e^{-a_0t^2}$. We may assume $b\ge1/2$.

First, Eqs.~\eqref{eq:fisher-count-window}
and~\eqref{eq:fisher-count-ci} imply
\begin{equation}\label{eq:q-jensen-input}
 N([x_i-R,x_i+R])
 \leq C\bigl((1+d_i)^{2/3}+R^2\bigr),
 \qquad R>0.
\end{equation}
For $R<1$, use Eq.~\eqref{eq:fisher-count-window} with $H=1$ and
absorb its constant into $(1+d_i)^{2/3}$. To improve the count at
larger radii, set $u=(1+d_i+R)^{1/3}$ and partition
$[x_i-R,x_i+R]$ into at most $C(1+R/u)$ intervals of length at
most $u$. Choose a mass point $x_j$ in each nonempty interval.
Its depth is at most $d_i+R$, and the interval is contained in
$[x_j-u,x_j+u]$. Eq.~\eqref{eq:q-jensen-input} bounds its count
by $Cu^2$. Summing gives
\begin{equation}\label{eq:q-count-envelope}
 N([x_i-R,x_i+R])
 \leq C\bigl(R(1+d_i+R)^{1/3}+(1+d_i+R)^{2/3}\bigr).
\end{equation}

Full saturation now supplies the cardinal functions. The real
contact zeros of $h$ have total multiplicity $2N$, and each of
their value or derivative rows annihilates $\mu-w_0\dd t$
through $Q_A$. Delete the value row at $A$ and call the remaining
confluent list $\boldsymbol\zeta$, of length $m=2N-1$.
Every function in the span $\mathcal V$ of these rows satisfies
\begin{equation}\label{eq:q-exact-space}
 \int_{\mathbb R} f(t)w_0(t)\dd t
   =\sum_{j=1}^N\mu_j f(x_j),\qquad f\in\mathcal V.
\end{equation}

Fix $i$. Form the determinant with row list $\boldsymbol\zeta$
and with value and first-derivative columns at every $x_j$,
$j\ne i$, followed by a variable value column at $t$. Call it
$D_i(t)$. Moving the last column into order crosses only complete
double blocks. Strict confluent total positivity therefore gives
\begin{align}
 D_i(t)&>0,\qquad t\notin\{x_j:j\ne i\},\\
 D_i(x_j)&=D_i'(x_j)=0,\qquad j\ne i.
\end{align}
Define the cardinal function
\begin{equation}
 q_i(t)=\frac{D_i(t)}{D_i(x_i)}
\end{equation}
It is nonnegative on $\mathbb R$, belongs to $\mathcal V$, and
satisfies $q_i(x_j)=\delta_{ij}$. Its integral against $w_0$
equals $\mu_i$ by Eq.~\eqref{eq:q-exact-space}. Thus $f_i=q_iw_0$
has the data
\begin{align}
 f_i&\geq0,\label{eq:q-cardinal-data}\\
 \int_{\mathbb R}f_i(t)\,dt&=\mu_i,\\
 f_i(x_i)&=w_0(x_i),\\
 f_i(x_j)&=0,\qquad j\ne i.\label{eq:q-cardinal-data-last}
\end{align}

Apply Eq.~\eqref{eq:q-determinant-laplace} to separate the real
zeros of $D_i$ from its remaining positive factor. The double
columns contribute $\prod_{j\ne i}(t-x_j)^2$. Multiplication
by $w_0(t)$ gives
\begin{equation}\label{eq:q-cardinal-factor}
 f_i(t)=C_i e^{-t^2/(2b)}
              \prod_{j\ne i}(t-x_j)^2H_i(t),\qquad C_i>0,
\end{equation}
where $H_i$ is a positive Laplace transform. Its logarithmic
second derivative is a variance, so
\begin{equation}\label{eq:q-remainder-convex}
 (\log H_i)''\ge0.
\end{equation}

Put $q=(1+d_i)^{1/3}$. We need bounds for $f_i$ and its derivative
at every $x$ with $|x-x_i|\le C_0/q$. Choose the fixed $C_0$ large
enough that this interval contains both adjacent gaps, using
Eq.~\eqref{eq:wf-gap}. Let $R=Lq$, where $L>2C_0+2$ is fixed.
The count in Eq.~\eqref{eq:q-count-envelope}, after this bounded
shift of center, gives
\begin{align}
 N([x-2R,x+2R])&\leq CR^2,\label{eq:q-local-roots}\\
 \sum_{|x_j-x|>2R}\frac1{|x_j-x|^2}&\leq C.\label{eq:q-local-roots-last}
\end{align}
For the reciprocal-square estimate, integrate the counting bound
against $s^{-3}$. Up to scale $1+d_i$, use $C(sq+q^2)$.
Above that scale, use $C(s^{4/3}+s^{2/3})$. Starting at
$2R\asymp q$, both integrals are bounded uniformly.

Extract the polynomial formed by the nearby zeros:
\begin{equation}
 P(t)=\prod_{\substack{j\ne i\\|x_j-x|\leq2R}}(t-x_j)^2.
\end{equation}
On $[x-R,x+R]$, write $f_i=Pe^\psi$ with smooth $\psi$.
Eqs.~\eqref{eq:q-cardinal-factor}, \eqref{eq:q-remainder-convex},
\eqref{eq:q-local-roots}, and~\eqref{eq:q-local-roots-last} imply
\begin{align}
 \deg P&\leq CR^2,\label{eq:q-semiconvex-remainder}\\
 \psi''(t)&=-\frac1b
       -2\sum_{\substack{j\ne i\\|x_j-x|>2R}}\frac1{(t-x_j)^2}
       +(\log H_i)''(t)\geq-C_1.\label{eq:q-semiconvex-remainder-last}
\end{align}
The remaining real zeros therefore cause only a bounded loss in
the lower curvature estimate. We convert this estimate into a
comparison with an exponential times a polynomial. Set
\begin{align}
 L_1&=\lceil C_1R^2/2\rceil+1,\\
 S(u)&=(1-u^2/R^2)^{L_1}
\end{align}
and define
\begin{equation}
 G(u)=e^{\psi(x)+\psi'(x)u}P(x+u)S(u).
\end{equation}
Semiconvexity gives
\begin{equation}
 \psi(x+u)\geq\psi(x)+\psi'(x)u-C_1u^2/2
\end{equation}
and $0\le S(u)\le e^{-C_1u^2/2}$ for $|u|\le R$.
Consequently,
\begin{align}
 G(0)&=f_i(x),\label{eq:q-barrier}\\
 G'(0)&=f_i'(x),\\
 |G(u)|&\leq f_i(x+u),\qquad |u|\leq R.\label{eq:q-barrier-last}
\end{align}
The polynomial factor of $G$ has degree $O(R^2)$. Let $n$ be one
plus that degree. The pointwise $L^1$ and interior derivative
inequalities for real exponential sums
\cite[Theorems 2.2 and 2.3]{BorweinErdelyi2000} give
\begin{align}
 \sup_{|u|\leq R/2}|G(u)|
   &\leq\frac{Cn}{R}\int_{-R}^R|G(u)|\dd u,
       \label{eq:q-exp-l1}\\
 |G'(0)|
   &\leq\frac{Cn}{R}\sup_{|u|\leq R/2}|G(u)|
    \leq\frac{Cn^2}{R^2}\int_{-R}^R|G(u)|\dd u.
       \label{eq:q-exp-l1-last}
\end{align}
These inequalities include polynomial factors by confluence.
Indeed, approximate $u^ke^{\theta u}$ by
\begin{equation}
 e^{\theta u}\left(\frac{e^{\varepsilon u}-1}{\varepsilon}\right)^k
\end{equation}
and let $\varepsilon\to0$. For a polynomial of degree $n-1$,
this gives at most $n$ real exponentials and converges together
with the first derivative on $[-R,R]$. The constants are uniform
in the exponents. Since $n\le CR^2$ and $R=Lq$, the integral
and comparison properties of $f_i$ give
\begin{align}
 f_i(x)&\leq Cq\mu_i,\label{eq:q-local-cardinal-bounds}\\
 |f_i'(x)|&\leq Cq^2\mu_i,
 \qquad |x-x_i|\leq C_0/q.\label{eq:q-local-cardinal-bounds-last}
\end{align}

At $x=x_i$, Eq.~\eqref{eq:q-local-cardinal-bounds} and
$w_0(x_i)\ge e^{-2M}$ imply $\mu_i\ge c/q$.
The reverse bound is Eq.~\eqref{eq:wf-individual-mass}, proving
Eq.~\eqref{eq:q-natural-masses}.
For either neighbor $x_j$, the upper gap bound keeps the segment
from $x_i$ to $x_j$ inside $|x-x_i|\le C_0/q$.
The mean value theorem and
Eq.~\eqref{eq:q-local-cardinal-bounds-last} yield
\begin{equation}
 e^{-2M}\leq|f_i(x_i)-f_i(x_j)|
 \leq C|x_i-x_j|q^2\mu_i
 \leq C|x_i-x_j|q.
\end{equation}
This proves the lower gap bound. The upper bound is
Eq.~\eqref{eq:wf-gap}. Adding one to the adjacent depths makes
them comparable, which proves the alternate formulation.
\end{proof}

We will also use the interval count implied by the lower gap
bound. If $I\subset[-A,A]$ and $d(x)\le D$ on $I$, the mass
points in $I$ are separated by at least $c_M(1+D)^{-1/3}$. Hence
\begin{equation}\label{eq:natural-interval-count}
 N(I)\le 1+C_M|I|(1+D)^{1/3}.
\end{equation}
For $I=[-A,A]$, this gives $N(A,\eta)=O_M(A^{4/3})$.
For the two endpoint intervals of length $D$, it gives
\begin{equation}\label{eq:natural-endpoint-count}
 N([A-D,A])+N([-A,-A+D])\le C_M(1+D)^{4/3}.
\end{equation}

\subsection{Folded determinant estimates}
\label{sec:weighted-folded-determinant}

The next estimate combines a convex chamber representation with
the Brascamp--Lieb variance inequality.

\begin{proposition}
\label{prop:weighted-folded-determinant}
Let $Q=T M_\omega T$, where $\omega$ is positive and even, and suppose
\begin{align}
 (\log\omega)''&\leq2-\kappa_0,\\
 c_0&=\kappa_0+2a_0>0.
\end{align}
Assume the defining integrals and their parameter derivatives have
Gaussian tail bounds. Set $\kappa_{\mathrm{eff}}=bc_0$ and
$Q_+(x,t)=Q(x,t)+Q(x,-t)$. For two ordered lists of equal length,
define
\begin{equation}
 R_+(\boldsymbol x,\boldsymbol y)=
 \frac{\det Q_+(\boldsymbol x,\boldsymbol y)}
 {\sqrt{\det Q_+(\boldsymbol x,\boldsymbol x)
              \det Q_+(\boldsymbol y,\boldsymbol y)}}.
\end{equation}
If each list starts with zero and has strictly positive remaining
entries, then
\begin{equation}\label{eq:wfd-common-zero}
 1\geq R_+(\boldsymbol x,\boldsymbol y)
 \geq\exp\!\left(-\frac{\|\boldsymbol x-\boldsymbol y\|^2}
                         {2\kappa_{\mathrm{eff}}}\right).
\end{equation}
The bounds also hold for confluent positive blocks. The common
initial zero is always a single value slot.
\end{proposition}

\begin{proof}
We first prove the required estimate for a killed Gaussian kernel.
For $m\ge2$, let
\begin{equation}
 D_{\mathrm D}=\{u:|u_1|<u_2<\cdots<u_m\}.
\end{equation}
This is an open convex cone. Let $k_t^D(s,u)$ be the transition
density of Brownian motion killed on leaving it. We claim
\begin{align}
 \nabla_u^2\log k_t^D(s,u)&\preceq-t^{-1}I,\label{eq:wfd-killed-bounds}\\
 \|\nabla_s\nabla_u\log k_t^D(s,u)\|_{\mathrm{op}}
       &\leq t^{-1}.\label{eq:wfd-killed-bounds-last}
\end{align}
Symmetry gives the same separate Hessian estimate in $s$.

For a finite approximation, impose the cone constraint at the
$2^n-1$ interior dyadic times and denote the resulting density by
$k_{t,n}^D$. It is the free Gaussian density multiplied by a
Brownian-bridge probability. The centered bridge covariance is
independent of the endpoints, its mean is affine in them, and the
sampled cone constraints form a convex set. Pr\'ekopa's theorem
\cite{Prekopa1973} makes this probability jointly log-concave in
the endpoints. This proves the separate Hessian estimate at each
finite level.

For the mixed estimate, use induction on $n$. The free Gaussian
kernel, corresponding to $n=0$, satisfies the bound with equality.
At the next level,
\begin{equation}
 k_{t,n+1}^D(s,u)
   =\int_D k_{t/2,n}^D(s,z)k_{t/2,n}^D(z,u)\,dz.
\end{equation}
The normalized midpoint density has negative logarithmic Hessian
at least $(4/t)I$. A mixed directional derivative of the log
normalization is a covariance of endpoint scores. By induction,
their gradients in $z$ have norms at most $2\|h\|/t$ and
$2\|\ell\|/t$. The Brascamp--Lieb variance inequality and
Cauchy--Schwarz bound their covariance by
$\|h\|\|\ell\|/t$. On this convex domain, the variance inequality
follows from the usual form \cite{BrascampLieb1976} by convex
barrier approximation, which preserves the lower Hessian bound.
Gaussian tails permit unbounded cones and Lipschitz scores.

The dyadic constraints decrease to continuous survival. A bridge
that reaches one of the finitely many boundary hyperplanes
crosses it almost surely, so the limiting event agrees with
survival up to a null set. Thus $k_{t,n}^D\downarrow k_t^D$.
The separate concavity inequalities and the integrated mixed
four-point bounds pass to this positive limit. The reflection
formula makes the limiting kernel smooth inside the chamber.
Differentiating those limiting inequalities proves
Eqs.~\eqref{eq:wfd-killed-bounds} and~\eqref{eq:wfd-killed-bounds-last}.

At time one write
\begin{equation}
 k_1^D(s,u)=(2\pi)^{-m/2}
   e^{-(\|s\|^2+\|u\|^2)/2}\psi_D(s,u).
\end{equation}
For the type-$\mathrm D$ chamber, the reflection formula sums
over permutations and even sign changes. Taking half the sum of
the all-plus and all-minus products gives
\begin{equation}
 \psi_{\mathrm D}(s,u)
  =2^{m-1}\bigl(\det[\cosh(s_i u_j)]
                    +\det[\sinh(s_i u_j)]\bigr).
\end{equation}
When $s_1=0$, the sinh determinant and all its derivatives tangent
to that hyperplane vanish. The killed-kernel bounds therefore give
\begin{align}
 \nabla_u^2\log\det[\cosh(s_i u_j)]&\preceq0,\label{eq:wfd-cosh-bounds}\\
 \left\|\nabla_u\!\left(h\cdot\nabla_s
          \log\det[\cosh(s_i u_j)]\right)\right\|
        &\leq\|h\|,\qquad h_1=0.\label{eq:wfd-cosh-bounds-last}
\end{align}
The point with $s_1=0$ lies inside the type-$\mathrm D$ chamber
when the other coordinates are positive. For $m=1$, the
common-zero assertion is immediate.

Because $\omega$ is even, the folded kernel has a feature
representation using $\cosh(xu/r)$ for $u>0$. Andreief's identity
expresses its determinant, apart from positive factors depending
separately on the source lists, as
\begin{equation}\label{eq:wfd-partition}
\begin{aligned}
 Z(\boldsymbol x,\boldsymbol y)
  &=\int_{0<u_1<\cdots<u_m}
     \det[\cosh(x_i u_j/r)]\det[\cosh(y_i u_j/r)]
           e^{-\sum_j V(u_j)}\,d\boldsymbol u,\\
 V(u)&=(1+a_0)u^2-\log\omega(u).
\end{aligned}
\end{equation}
For $x_1=y_1=0$, both determinants are even in $u_1$.
Evenness of $V$ therefore allows the integral to be extended to
the convex type-$\mathrm D$ chamber, up to a constant factor.
Its normalized density has negative logarithmic Hessian at least
$c_0I$, by Eq.~\eqref{eq:wfd-cosh-bounds} and $V''\ge c_0$.

For source directions $h_1=\ell_1=0$, the mixed directional
derivative of $\log Z$ is the covariance of the two scores
\begin{equation}
 h\cdot\nabla_{\boldsymbol x}
          \log\det[\cosh(x_i u_j/r)].
\end{equation}
and
\begin{equation}
 \ell\cdot\nabla_{\boldsymbol y}
          \log\det[\cosh(y_i u_j/r)].
\end{equation}
Eq.~\eqref{eq:wfd-cosh-bounds-last} bounds their gradients in
$\boldsymbol u$ by $\|h\|/r$ and $\|\ell\|/r$.
Brascamp--Lieb and Cauchy--Schwarz now give
\begin{equation}\label{eq:wfd-mixed-bound}
 \left|h^\top\nabla_{\boldsymbol x}\nabla_{\boldsymbol y}
          \log Z\,\ell\right|
 \leq\frac{\|h\|\|\ell\|}{bc_0}
 =\frac{\|h\|\|\ell\|}{\kappa_{\mathrm{eff}}}.
\end{equation}
The assumed Gaussian tails justify differentiation, and the score
gradient bounds justify the variance estimate.

Let $\delta=\boldsymbol y-\boldsymbol x$ and define

\begin{equation}
 \boldsymbol x(s)=\boldsymbol x+s\delta.
\end{equation}

The segment stays in the chamber and preserves the initial zero.
The separate Gaussian factors cancel from $R_+$.
Symmetry and the mixed four-point identity yield
\begin{equation}
 \log R_+(\boldsymbol x,\boldsymbol y)
 =-\frac12\int_0^1\!\int_0^1
    \delta^\top\nabla_1\nabla_2\log Z
       (\boldsymbol x(s),\boldsymbol x(t))\delta\,\dd s\,\dd t.
\end{equation}
Eq.~\eqref{eq:wfd-mixed-bound} gives the lower bound in
Eq.~\eqref{eq:wfd-common-zero}. The upper bound follows from
Cauchy--Schwarz for the two exterior products of Gram vectors.

For confluent positive blocks, separate repeated coordinates,
take ordered divided differences, and then pass to the limit.
The Vandermonde factors cancel in the normalized ratio.
Linear independence of the even exponential polynomials makes
the limiting Gram determinants positive. The estimates therefore
extend to the stated confluent lists without ever moving the
initial zero.
\end{proof}

\subsection{The weighted exterior quadrature test}
\label{sec:weighted-q-exterior}

\begin{proposition}
\label{prop:weighted-q-exterior}
Suppose the optimizer is fully saturated,
$0\le\lambda A^2\le M$, and $A$ is sufficiently large in terms of
$M$. For a positive interior source $a$, put
\begin{equation}
 S_a=\sum_{a\leq x_j<A}(x_{j+1}-x_j)^2,
\end{equation}
and use the effective curvature constant of
Eq.~\eqref{eq:quadrature-effective-curvature}. Uniformly for $T\ge1$,
\begin{align}
 2\sum_{\substack{0<x_j<A\\x_j\ne a}}
  \log\coth\!\left(\frac{\pi|x_j-a|}{4T}\right)
 &\leq \frac{T^2}{2(1-\lambda)}
   +\frac{1}{\kappa_{\mathrm Q,A}^{\mathrm{eff}}}S_a
   +C_M\log(2+A)+C_M\log(1+T).
 \label{eq:weighted-q-coarse}
\end{align}
For $k=A^{1/3}$ and $T\asymp k$, the first term equals
$T^2/2+o(k^2)$.

\end{proposition}

\begin{proof}

Keep $Q=Q_A$, $b=1-2\lambda$, $r=\sqrt b$, and
$a_0=\lambda/b$. The feature vectors of $Q$ in $L^2(\dd y)$ are
\begin{align}
 v_x(y)&=K(x,y)\sqrt{\omega(y)w_0(y)},\\
 Q(x,t)&=\langle v_x,v_t\rangle.
\end{align}
Set
\begin{align}
 \sigma&=\frac{\lambda}{1-\lambda},\label{eq:wqe-gauge}\\
 \widetilde v_x&=e^{-\sigma x^2/2}v_x,\\
 \widetilde Q(x,t)&=e^{-\sigma(x^2+t^2)/2}Q(x,t).\label{eq:wqe-gauge-last}
\end{align}
This multiplicative change leaves normalized determinant ratios
unchanged, including confluent ratios. Within a derivative block
it is an invertible triangular basis change, whose determinant
cancels from the ratio.

The corresponding reference measure and source weights become
\begin{align}
 d\widetilde\rho(t)&=e^{\sigma t^2/2}w_0(t)\dd t,\\
 \widetilde\mu_j&=e^{\sigma x_j^2/2}\mu_j.
\end{align}
Indeed, the new discrepancy potential is
$e^{-\sigma x^2/2}h(x)$. The positive factor preserves every
contact multiplicity. Thus endpoint value rows and interior value
and derivative rows remain exact. On
$[-A-O(1),A+O(1)]$, the reference density is bounded above and
below by constants depending only on $M$, and
$\widetilde\mu_j\le C_M$.

Fold the features by setting

\begin{equation}
 \widetilde v_x^+=(\widetilde v_x+\widetilde v_{-x})/\sqrt2.
\end{equation}

The kernel $\widetilde Q_+$ has exact quadrature on $[0,\infty)$
with weights $\widetilde\mu_j$ at positive sources and
$\widetilde\mu_0/2$ at an occupied origin. Form $\mathcal R$
from every positive interior source twice and $A$ once.
Form $\mathcal C$ from every positive source other than $a$
twice, including $A$. Adjoin one zero to both lists.
The zero value row is exact in both parity cases by full
saturation. Its quadrature weight is zero when it is unoccupied.
The lists satisfy $|\mathcal R|=|\mathcal C|+1$.
With a variable last column, define
\begin{equation}
 D_a(t)=\det\bigl[
   \widetilde Q_+(\mathcal R,\mathcal C)
       \mid\widetilde Q_+(\mathcal R,t)\bigr].
\end{equation}
For $t>0$, ordering the last column crosses only double blocks.
Hence $D_a(t)$ is positive away from its retained zeros.
Expansion in that column and exact quadrature give
\begin{equation}\label{eq:wqe-cardinal-integral}
 \int_0^\infty D_a(t)\,d\widetilde\rho(t)
    =\widetilde\mu_a D_a(a).
\end{equation}

Let $P_{\mathcal C}(t)$ be the distance from
$\widetilde v_t^+$ to the span of the retained value and derivative
features. Schur complementation gives
\begin{equation}
 D_a(t)=C_{\mathcal R,\mathcal C}
    R_+(\mathcal R,\mathcal C(t))P_{\mathcal C}(t),
 \qquad C_{\mathcal R,\mathcal C}>0,
\end{equation}
where the normalized ratio $R_+$ is invariant under the
multiplicative change of kernel. For $t>A$, the squared distance
between the ordered lists is
\begin{equation}
 \|\mathcal R-\mathcal C(t)\|^2=2S_a+(t-A)^2.
\end{equation}

We next bound $P_{\mathcal C}$ below on a fixed exterior interval.
Choose $B>0$, depending only on $M$, so that
$h\le-1$ on $E=[A+B,A+B+1]$. This is possible by the uniform
Gaussian tail bound for $F$ and the formula
$h(x)=\mathbb E\log F(rx+rZ)$. Consider the even entire function
\begin{equation}
 V(x)=\frac{(x^2-A^2)h(x)}{(x-a)^2(x+a)^2}.
\end{equation}
The singularities are removable by the double contacts at
$a$ and $-a$. The function vanishes at all retained slots and
satisfies $|V(t)|\ge c_M(1+A)^{-3}$ on $E$.
To control its feature norm, use the multiplication identity
\begin{align}
 \mathcal B&=\frac yr-r\frac d{\dd y},\\
 xTq&=T\mathcal Bq.
\end{align}
It gives $(x^2-A^2)h=Tq_0$, where
$q_0=(\mathcal B^2-A^2)v$. The Gaussian posterior formulas and
the polynomial bounds for $v$ imply
$|q_0(y)|\le C_M(1+A)^{C_M}(1+|y|)^4$.
Whenever $Tq(c)=0$, define
\begin{equation}\label{eq:wqe-division}
 q_{\mathrm{new}}(y)
  =\frac1r\exp\!\left(\frac{(y-rc)^2}{2b}\right)
       \int_y^\infty
          \exp\!\left(-\frac{(u-rc)^2}{2b}\right)q(u)\dd u.
\end{equation}
The vanishing condition makes this equal to the negative left-tail
integral. Differentiation gives
$(\mathcal B-c)q_{\mathrm{new}}=q$, and integration by parts gives
$Tq_{\mathrm{new}}(x)=Tq(x)/(x-c)$.
Use the right-tail expression for $y\ge rc$ and the left-tail
expression for $y\le rc$. Gaussian tail estimates yield, for each
fixed integer $p\ge1$,
\begin{equation}
 |q(y)|\le C(1+A)^L(1+|y|)^p
 \quad\Longrightarrow\quad
 |q_{\mathrm{new}}(y)|
 \le C_p(1+A)^{L+p}(1+|y|)^{p-1},
\end{equation}
uniformly for $|c|\le A$ and $b\ge1/2$. Outside $|y|\le2A+2$,
the outgoing Gaussian tail contributes
$|y-rc|^{-1}=O(|y|^{-1})$. Inside that interval, fixed Gaussian
moments give the stated polynomial factor in $A$.
Starting with $p=4$, divide successively at $a,a,-a,-a$.
The resulting preimage satisfies $Tq_4=V$ and
\begin{equation}
 |q_4(y)|\le C_M(1+A)^{C_M}.
\end{equation}

The upper and lower bounds for $F$ also imply
\begin{equation}
 \int_{\mathbb R}\frac{w_0(y)}{\omega(y)}\dd y\leq C_M(1+A).
\end{equation}
Thus $q_4\sqrt{w_0/\omega}$ represents $V$ in the feature space
and has norm bounded by a polynomial in $1+A$.
Even symmetrization, followed by division by $\sqrt2$, represents
$e^{-\sigma x^2/2}V(x)$ against $\widetilde v_x^+$.
This vector is orthogonal to all retained slots. Its value on $E$
is bounded below by a reciprocal polynomial, because
$e^{-\sigma t^2/2}$ is bounded below there. Therefore,
\begin{equation}\label{eq:wqe-exterior-distance}
 P_{\mathcal C}(t)\geq c_M(1+A)^{-C_M},\qquad t\in E.
\end{equation}

Restrict the positive integral in
Eq.~\eqref{eq:wqe-cardinal-integral} to $E$.
Use Eq.~\eqref{eq:wfd-common-zero} on that interval and use
$R_+\le1$ and $\widetilde\mu_a\le C_M$ on the right side.
Together with the list distance, this gives
\begin{equation}\label{eq:wqe-real-residual}
 -\log P_{\mathcal C}(a)
 \leq\frac{1}{\kappa_{\mathrm Q,A}^{\mathrm{eff}}}S_a
       +C_M\log(2+A).
\end{equation}

To turn this real evaluation bound into a zero count, we use a
horizontal strip. The bounds on $F$ give
\begin{equation}
 \omega(y)\leq C_M\bigl(1+
       \operatorname{dist}(y,[-A/r,A/r])^2\bigr).
\end{equation}
Completion of the square in $Q(u,u)$ consequently gives, for
every $a\in[-A,A]$,
\begin{equation}
 e^{-\sigma u^2}Q(u,u)\leq C_M(1+|u-a|)^2,
 \qquad u\in\mathbb R.
\end{equation}
The exponent $\sigma$ was chosen to cancel this Gaussian growth.
For $z=u+\ii v$, the resulting complex feature bound is
\begin{equation}
 \|\widetilde v_z^+\|
 \leq C_M(1+|u-a|)
           \exp\!\left(\frac{v^2}{2(1-\lambda)}\right).
\end{equation}
Pair $\widetilde v_z^+$ holomorphically with the unit vector
parallel to its real residual at $a$, and call the result $G_a(z)$.
Then $G_a(a)=P_{\mathcal C}(a)$, and each other positive interior
source is a double zero. Divide by $1-\ii(z-a)/(2T)$.
The quotient is holomorphic on $|\Im z|<T$ and bounded there by
$C_M(1+T)e^{T^2/[2(1-\lambda)]}$.
The conformal map $z\mapsto\tanh(\pi(z-a)/(4T))$ sends this
strip to the disk and $a$ to zero. The Blaschke bound gives
\begin{equation}
 2\sum_{\substack{0<x_j<A\\x_j\ne a}}
  \log\coth\!\left(\frac{\pi|x_j-a|}{4T}\right)
 \leq\frac{T^2}{2(1-\lambda)}
       -\log P_{\mathcal C}(a)+C_M\log(1+T).
\end{equation}
Eq.~\eqref{eq:wqe-real-residual} now proves
Eq.~\eqref{eq:weighted-q-coarse}. If $T\asymp A^{1/3}$, then
$\lambda T^2=O_M(A^{-4/3})=o(A^{2/3})$, which proves the last
assertion.

\end{proof}

\section{Proof of Theorem~\ref{thm:polynomial-depth-leading}}\label{app:leading}
\label{sec:leading-profile}
\label{sec:weighted-central-orientation}

We write $F_A$ and $h_A$ for the aligned output and contact fields
when taking limits. Fix $\epsilon_0>0$ and a sequence of fully
saturated optimizers with $0\le\eta\le M$. Choose depths
$A^{\epsilon_0}\le D_A\le A$ and set
\begin{align}
 k&=D_A^{1/3},\\
 d_A(x)&=\frac{A-x}{D_A},\\
 L_A&=\frac A{D_A}\longrightarrow L\in[1,\infty].
\end{align}
The last limit is obtained after passage to a subsequence.
The limiting depth domain and distance to its nearer endpoint are
\begin{align}
 \mathcal I_L&=\begin{cases}(0,2L),&L<\infty,\\
                              (0,\infty),&L=\infty,\end{cases}\\
 \tau_L(d)&=\begin{cases}\min(d,2L-d),&L<\infty,\\
                              d,&L=\infty.\end{cases}
\end{align}
The polynomial lower bound for $D_A$ implies
\begin{equation}\label{eq:polynomial-depth-log-small}
 \log A=o(k^2).
\end{equation}
Thus polynomial factors in $A$ have zero logarithmic rate at speed
$k^2$. A Gaussian tail across a fixed positive depth buffer has
size $\operatorname{poly}(A)e^{-cD_A^2}$ and is negligible at that
speed. The proposed rate function is
\begin{equation}\label{eq:polynomial-depth-profile}
 B_L(d)=\bigl(c_*\tau_L(d)\bigr)^{2/3}.
\end{equation}

\begin{theorem}[Leading spacing at polynomial depth]
\label{thm:polynomial-depth-leading}
For the sequence and coordinates above, let $J$ be a bounded
open interval with closure contained in $\mathcal I_L$. Then
\begin{equation}\label{eq:polynomial-depth-energy-rate}
 -\frac1{k^2}\log
     \int_{d_A(x)\in J}|F_A(x)-1|^2\dd x
       \longrightarrow\inf_{d\in J} B_L(d).
\end{equation}
On every compact subinterval of $\mathcal I_L$, and for every
$\varepsilon>0$, the estimates
\begin{align}
 |F_A(x)-1|&\le e^{-(B_L(d_A(x))/2-\varepsilon)k^2},\\
 |h_A(x)|&\le e^{-(B_L(d_A(x))-\varepsilon)k^2}
\end{align}
hold uniformly for all sufficiently large $A$.
If a complete gap has length $g_A$ and midpoint $z_A$ with
$d_A(z_A)\to d_0\in\mathcal I_L$, then
\begin{equation}\label{eq:polynomial-depth-gap}
 \limsup_A k g_A\le \frac{2\pi}{\sqrt{B_L(d_0)}}.
\end{equation}
For mass points $a_A=x_{i_A}$ with $d_A(a_A)\to d_0$, one has
\begin{equation}\label{eq:polynomial-depth-cost}
 \lim_{A\to\infty}k^{-2}\log c_{i_A}=B_L(d_0).
\end{equation}
For arbitrary centers $z_A$ with $d_A(z_A)\to d_0$, one has
\begin{equation}\label{eq:polynomial-depth-mesoscopic}
 \frac1{k^2}\sum_i\delta_{(x_i-z_A)/k}
       \ \Longrightarrow\ \frac{\sqrt{B_L(d_0)}}{2\pi}\dd s
 \quad\hbox{locally on }\mathbb R.
\end{equation}
On the coordinate scale $(x-z_A)/k$, the piecewise frequency
$2\pi/(kg_i)$ and its reciprocal converge in $L^1$ on every
fixed bounded interval to $\sqrt{B_L(d_0)}$ and its reciprocal.
\end{theorem}

We first extract a local energy rate and identify it from the
contact conditions. This determines the upper bound for each
gap. We then obtain a matching lower bound for the contact
potential, convert it to an interpolation-cost estimate, and use
that estimate to determine the limiting local count.

\subsection{The weighted heat operator and Gaussian localization}
Keep $b=1-2\lambda$, $r=\sqrt b$, $a_0=\lambda/b$, and
$w_0=e^{-a_0x^2}$. Put $\varrho=\sqrt{w_0}$.
Multiplication by $\varrho$ is an isometry from the reversible
weighted space to ordinary $L^2$. The conjugated operator is
\begin{align}
 \mathcal T&=\varrho T\varrho^{-1}
 =r^{-1/2}e^{-c_1x^2}\mathsf P_r e^{-c_1x^2},\label{eq:wco-unitary}\\
 c_1&=\frac{(1-r)^2}{4r^2}.\label{eq:wco-unitary-last}
\end{align}
Here $\mathsf P_t$ denotes heat convolution of variance $t$. Its square is
\begin{align}
 \mathcal T^2&=b^{-1/2}e^{-c_2x^2}\mathsf P_{1+b}e^{-c_2x^2},\label{eq:wco-square}\\
 c_2&=\frac{(1-b)^2}{4b(1+b)}.\label{eq:wco-square-last}
\end{align}
Both identities follow by completing the square in their kernels.
Since $\lambda A^2\le M$, we have $c_1,c_2=O_M(A^{-4})$.
Define
\begin{align}
 \dd\widetilde\nu&=\varrho^{-1}\dd\mu-\varrho\,\dd x,\\
 \widetilde\delta&=\varrho(F-1)=\mathcal T\widetilde\nu,\\
 \widetilde v&=\varrho\log F,\\
 \widetilde h&=\varrho h=\mathcal T\widetilde v.
\end{align}
The transformed fields retain the nonlinear relation

\begin{equation}
 \widetilde v=\varrho\log(1+\widetilde\delta/\varrho).
\end{equation}

Because $\varrho>0$, the contact conditions become
$\widetilde h\ge0$ on $[-A,A]$ and
$\widetilde h(x_i)=0$.

\begin{lemma}
\label{lem:leading-gaussian-window}
For a signed measure $\sigma$ of at most polynomial growth, set
\begin{equation}
 \mathfrak D_R\sigma(X,\xi)
  =\int e^{-(y-X)^2/(2R^2)}e^{-\ii\xi(y-X)}\,d\sigma(y).
\end{equation}
For $t,R>0$,
\begin{equation}\label{eq:leading-window-heat}
 \mathfrak D_R(\mathsf P_t\sigma)(X,\xi)
 =\frac R{\sqrt{R^2+t}}
 e^{-tR^2\xi^2/[2(R^2+t)]}
 \mathfrak D_{\sqrt{R^2+t}}\sigma
       \left(X,\frac{R^2\xi}{R^2+t}\right).
\end{equation}

\end{lemma}
\begin{proof}
A Gaussian window and its convolution are integrable against
every polynomial tail, so Fubini's theorem applies.
Integration in $y$ of the product of $\phi_t(y-s)$ with the
window and its oscillatory factor gives
\begin{equation}
 \frac R{\sqrt{R^2+t}}
 e^{-tR^2\xi^2/[2(R^2+t)]}
 e^{-(s-X)^2/[2(R^2+t)]}
 e^{-\ii R^2\xi(s-X)/(R^2+t)},
\end{equation}
and integration against $\sigma$ proves the identity.
\end{proof}

\subsection{The decay rate of the squared deviation}
\label{sec:intrinsic-energy}

Put $\delta_A=F_A-1$. In what follows, constants are uniform for
$0\le\eta\le M$ and for depth in a fixed compact subinterval.

\subsubsection{Construction of the rate function}
For Borel $J\subset\mathcal I_L$, define the local energy
\begin{equation}
 \mathcal E_A(J)=\int_{d_A(x)\in J}|\delta_A(x)|^2\dd x.
\end{equation}
Choose a countable interval basis with compact closures in
$\mathcal I_L$. By diagonal extraction, pass to a subsequence
on which $-k^{-2}\log\mathcal E_A(J)$ has an extended-real
limit for every basis interval. Define
\begin{equation}\label{eq:ie-rate-definition}
 B(d)=\sup_{J\ni d}\lim_A -k^{-2}\log\mathcal E_A(J),
\end{equation}
where $J$ ranges over that basis. The function $B$ is lower
semicontinuous and satisfies
\begin{align}
 \liminf_A k^{-2}\log\mathcal E_A(O)&\ge-\inf_O B
       &&\text{for open }O\subset\mathcal I_L,\label{eq:ie-open}\\
 \limsup_A k^{-2}\log\mathcal E_A(C)&\le-\inf_C B
       &&\text{for compact }C\subset\mathcal I_L.\label{eq:ie-closed}
\end{align}
For the open-set bound, choose a basis interval contained in $O$
and containing a point where $B$ is close to its infimum.
For the compact-set bound, fix $a<\inf_C B$. A finite collection
of basis intervals with limiting rates greater than $a$ covers
$C$. Sum their energies and let $a\uparrow\inf_C B$.
The same finite-cover argument gives the corresponding Laplace
bounds for continuous weights on compact depth intervals.
When $L<\infty$, reflection maps $d$ to $2L_A-d$.
Comparison with slightly enlarged reflected intervals, followed
by shrinking them, gives $B(2L-d)=B(d)$.

Our first objective is the two-sided bound
\begin{equation}\label{eq:ie-rate-comparability}
 c_M\tau_L(d)^{2/3}\le B(d)\le C_M\tau_L(d)^{2/3},
 \qquad d\in\mathcal I_L.
\end{equation}
The lower bound follows from Eq.~\eqref{eq:wf-interior-derivatives},
because physical depth divided by $D_A$ converges locally uniformly
to $\tau_L$. For the upper bound, we first show how the local
energy constrains an individual gap. The same argument will
provide its sharp constant.

\subsection{An upper gap bound from the energy rate}
Fix $d\in\mathcal I_L$ and a finite number $0<a<B(d)$.
The definition of $B$ supplies a basis interval $J\ni d$ on which,
eventually,
\begin{equation}\label{eq:ie-local-square}
 \mathcal E_A(J)\le e^{-ak^2}.
\end{equation}
Consider any sequence of complete gaps with midpoint depths
tending to $d$. We will prove
$\limsup_Akg_A\le2\pi/\sqrt a$.
First write the Gaussian output as
\begin{align}
 F_A-1&=\mathsf P_1\sigma_A,\\
 \sigma_A&=\sum_i\frac{\mu_i}{r}e^{a_0x_i^2}\delta_{x_i/r}-\dd x.
\end{align}
The total variation of $\sigma_A$ on unit intervals is uniformly
bounded. Fix a large $R>1$ and put $R_-^2=R^2-1$.
Solving Eq.~\eqref{eq:leading-window-heat} for the source window gives
\begin{equation}\label{eq:ie-source-window-bound}
 \mathfrak D_R\sigma_A(X,\xi)
 =\frac R{R_-}e^{R^2\xi^2/(2R_-^2)}
 \mathfrak D_{R_-}\delta_A
            \left(X,\frac{R^2\xi}{R_-^2}\right).
\end{equation}
Restrict $d_A(X)$ to a smaller neighborhood of $d$ with closure
in $J$. On $d_A(y)\in J$, Cauchy--Schwarz and
Eq.~\eqref{eq:ie-local-square} bound the window integral by
$C_Re^{-ak^2/2}$. On the complement, $|y-X|\ge cD_A$.
The global bound for $\delta_A$ and the Gaussian tail give
\begin{equation}
 \sup_{\zeta\in\R}|\mathfrak D_{R_-}\delta_A(X,\zeta)|
   \le C_R\bigl(e^{-ak^2/2}+e^{-c_R D_A^2}\bigr).
\end{equation}
For $0<\beta<\sqrt a$, choose $R$ so large that
$\beta^2R^2/R_-^2<a$. Since $D_A=k^3$,
Eq.~\eqref{eq:ie-source-window-bound} then implies
\begin{equation}
 |\mathfrak D_R\sigma_A(X,\xi)|\le e^{-c_\beta k^2},
 \qquad |\xi|\le\beta k.
\end{equation}

Suppose, to obtain a contradiction, that
$\limsup_Akg_A>2\pi/\sqrt a$. Choose $\beta<\sqrt a$ and
$\ell>\pi$ with $\beta kg_A>2\ell$ along a further subsequence.
Let $X$ be the midpoint of the dilated gap of length $g_A/r$.
Its distance from the original midpoint is $O_M(A^{-1})$, so
the window bound still applies. Use the cosine test of
Eq.~\eqref{eq:cosine-gap} with a Gaussian weight:
\begin{equation}
 f(y)=e^{-(y-X)^2/(2R^2)}P_\ell(\beta k(y-X)).
\end{equation}
The frequency representation of $P_\ell$ and the window bound
give $|\int f\dd\sigma_A|\le C_\ell e^{-c_\beta k^2}$.
On the other hand, $f$ is nonpositive at every atom.
Dominated convergence and Eq.~\eqref{eq:cosine-positive} give
\begin{equation}
 \int_\R f(y)\dd y
 =\frac{1}{\beta k}\left(\int_\R P_\ell+o(1)\right)\ge c/k.
\end{equation}
Thus $\int f\dd\sigma_A\le-c/k$, a contradiction.

To bound $B(d)$ from above, select a gap containing $A-D_Ad$.
If that point is an atom, choose either adjacent gap.
Eq.~\eqref{eq:q-natural-gaps} bounds its length, so the depths
of its endpoints also tend to $d$. Its lower gap bound, combined
with the estimate just proved, yields
\begin{equation}
 c_M\tau_L(d)^{-1/3}\le\liminf_A k g_A
 \le\limsup_A k g_A\le\frac{2\pi}{\sqrt a}.
\end{equation}
Since this holds for every finite $0<a<B(d)$, it proves the
upper bound in Eq.~\eqref{eq:ie-rate-comparability} and, in
particular, finiteness of $B$. Put $q(d)=\sqrt{B(d)}$ and let
$a\uparrow B(d)$. For every gap sequence, including gaps
crossing the origin, we have
\begin{equation}\label{eq:ie-sharp-upper-gap}
 d_A(\operatorname{midpoint}(g_A))\longrightarrow d
 \quad\Longrightarrow\quad
 \limsup_A k g_A\le\frac{2\pi}{q(d)}.
\end{equation}

The local energy also gives the pointwise estimate needed for the
next heat evolution. Fix $m\ge1$ and choose a polynomial $K_m$
of degree less than $m$ such that
\begin{equation}
 \int_{-1}^1 K_m(t)p(t)\dd t=p(0),\qquad \deg p<m.
\end{equation}
The positive-definite Gram matrix of monomials on $[-1,1]$
ensures existence. The Gaussian mixture and the unit-interval
mass bound imply $\|\delta_A^{(m)}\|_\infty\le C_{M,m}$.
For $d_A(x)$ in the smaller neighborhood and $0<h\le1$, apply
the reproducing identity to the Taylor polynomial of
$\delta_A(x+ht)$. Taylor's remainder gives
\begin{align}
 |\delta_A(x)|&\le\left|\int_{-1}^1 K_m(t)\delta_A(x+ht)\dd t\right|
                   +C_{M,m}h^m,\\
 &\le C_{M,m}\bigl(h^{-1/2}e^{-ak^2/2}+h^m\bigr).
\end{align}
The last inequality uses Cauchy--Schwarz and
$[x-h,x+h]\subset d_A^{-1}(J)$ for large $A$.
Taking $h=e^{-ak^2/(2m+1)}$ gives decay exponent
$am/(2m+1)$. First choose $a$ close to $B(d)$, then choose $m$
large. For every $\epsilon>0$, this gives a neighborhood $J'\ni d$
such that
\begin{equation}\label{eq:ie-pointwise}
 |\delta_A(x)|\le e^{-(B(d)/2-\epsilon)k^2},
 \qquad d_A(x)\in J',
\end{equation}
for all sufficiently large $A$ in the extracted subsequence.

\subsection{The terminal decay rate}
The exact representation
\begin{equation}
 h_A(x)=\mathsf P_1\bigl[(\log F_A)(r\,\cdot)\bigr](x)
\end{equation}
makes $h_A$ entire. Every interior mass point is a zero of order
at least two, and the complex heat kernel gives
\begin{equation}
 |h_A(x+\ii y)|\le e^{y^2/2}
       \mathsf P_1\bigl[|\log F_A(r\,\cdot)|\bigr](x).
\end{equation}
Fix $d\in\mathcal I_L$ and any sequence with $d_A(x_A)\to d$.
Write $B_0=B(d)$ and $q_0=\sqrt{B_0}$.
Shrink the neighborhood from Eq.~\eqref{eq:ie-pointwise} so
that its boundary remains a distance comparable to $D_A$ from
the centers. For fixed $R>1$, localize by
\begin{equation}
 f_A(z)=e^{-(z-x_A)^2/(2R^2)}h_A(z).
\end{equation}
On the lines $\operatorname{Im}z=\pm T$, with $T=tk$, the
complex heat bound gives
\begin{equation}
 \sup_{x\in\mathbb R}|f_A(x\pm\ii T)|
 \le \exp\!\left[-(B_0/2-\varepsilon)k^2
             +\frac{1+R^{-2}}2T^2+o(k^2)\right].
\end{equation}
Inside the smaller depth neighborhood, use
Eq.~\eqref{eq:ie-pointwise} in the heat integral and bound its
remaining part by $\operatorname{poly}(A)e^{-cD_A^2}$.
Outside the neighborhood, the real Gaussian localization gives
$e^{-c_RD_A^2}$, while the polynomial factors are negligible by
Eq.~\eqref{eq:polynomial-depth-log-small}. Its vertical cost is
exactly $e^{T^2/(2R^2)}$.

To quantify the contribution of the zeros, set $G_H(0)=+\infty$
and, for $H>0$, define
\begin{equation}\label{eq:strip-log-kernel}
 G_H(t)=\log\coth\frac{\pi |t|}{4H},\qquad t\ne0.
\end{equation}
There is nothing to prove if $h_A(x_A)=0$. Otherwise divide
$f_A$ by the squared strip factors
$\tanh(\pi(z-x_j)/(4T))$ for the occupied sources in the smaller
depth neighborhood. The quotient is holomorphic in the strip,
has the same boundary modulus, and tends to zero at both real
ends. The maximum principle gives
\begin{equation}
 \log|h_A(x_A)|
 \le -(B_0/2-\varepsilon)k^2+\frac{1+R^{-2}}2T^2
       -2\sum_j G_1\!\left(\frac{x_j-x_A}{T}\right)+o(k^2),
\end{equation}
where the sum includes those sources. Apply the sharp upper gap
bound to bounded compactly supported step functions below $G_1$.
It gives
\begin{equation}
 \liminf_A\frac2{k^2}\sum_jG_1\!\left(\frac{x_j-x_A}{tk}\right)
 \ge tq_0.
\end{equation}
Indeed, an interval of length $b$ in the coordinate
$(x-x_A)/(tk)$ contains at least
$(btq_0/(2\pi)-o(1))k^2$ mass points.
Approximation by the step functions proves the claim because
\begin{equation}\label{eq:strip-log-integral}
 \int_\R G_1(s)\dd s
  =\frac8\pi\sum_{n=0}^\infty\frac1{(2n+1)^2}=\pi .
\end{equation}
The integral follows by expanding $\log\coth t$ into positive
exponentials and integrating termwise. In the strip estimate,
take $t=q_0$, then let $R\to\infty$ and reduce the exponent slack.
The argument applies to every sequence of centers tending to
depth $d$. A contradiction argument therefore makes the result
uniform in a sufficiently small fixed neighborhood of $d$:
\begin{equation}\label{eq:ie-terminal-decay}
 |h_A(x)|\le e^{-(B(d)-\epsilon)k^2}.
\end{equation}
Only occupied double zeros entered the argument, so the extra
central contact does not change the conclusion.

The linearized terminal field has the same decay exponent.
In the self-adjoint notation of Eq.~\eqref{eq:wco-unitary},
\begin{equation}
 \mathcal L_A=\mathcal T^2\widetilde\nu
     =\widetilde h+\mathcal T(\widetilde\delta-\widetilde v).
\end{equation}
Locally, $\widetilde\delta-\widetilde v=O_M(\widetilde\delta^2)$.
Eq.~\eqref{eq:ie-pointwise} and Gaussian tail bounds therefore
give decay exponent $B(d)$ for $\mathcal L_A$ as well.

\subsection{Determining the slope from heat evolution}
We now use the contact value and derivative to determine a local
autocorrelation. The heat norm is almost affine on the logarithmic
scale. Its curvature controls the error in the differential
equation satisfied by that autocorrelation.

\begin{lemma}\label{lem:ie-odd-slope}
If a real $C^2$ function $\psi$ touches $B$ from below at
$d_0\in\mathcal I_L$, including $d_0=L$ when $L<\infty$, then
\begin{equation}
 \sqrt{B(d_0)}\,\psi'(d_0)\in\pi(2\mathbb Z+1).
\end{equation}
\end{lemma}
\begin{proof}
Set $B_0=B(d_0)$, $m=\psi'(d_0)$, and $x_*=A-k^3d_0$.
Choose a closed interval $J\Subset\mathcal I_L$ with $d_0$ in
its interior. For $0<\varepsilon<1$, take $\kappa$ sufficiently
large that
\begin{equation}
 V(d)=-m(d-d_0)+\tfrac12\kappa(d-d_0)^2
\end{equation}
makes $V+B$ attain its unique minimum $B_0$ on $J$ at $d_0$,
and also satisfies
\begin{align}
 \inf_{\R}V&=-m^2/(2\kappa)\ge-\varepsilon,\\
 \inf_J(V+2B)&\ge 2B_0-\varepsilon,\\
 \inf_{\R\setminus J} V&>2B_0+1.
\end{align}
To justify the choice, the lower touching condition and Taylor's
formula give $B(d)\ge B_0+m(d-d_0)-C(d-d_0)^2$ near $d_0$.
Increasing $\kappa$ makes the minimum strict there and bounds
$V+2B$ below by $2B_0-O(\kappa^{-1})$. Away from $d_0$, the
nonnegativity of $B$ and the quadratic term give the other bounds.

The localization weight $w(x)=e^{-k^2V(d_A(x))}$ is Gaussian:
\begin{align}
 w(x)&=w_* e^{-(x-x_c)^2/(2R^2)},\label{eq:ie-gaussian-center}\\
 w_*&=e^{m^2k^2/(2\kappa)},\\
 R^2&=k^4/\kappa,\\
 x_c&=x_*-mk^3/\kappa.
\end{align}
Keep $\kappa$ fixed while $A\to\infty$. For every fixed
polynomial degree $n$, the choice of $V$ gives
\begin{equation}\label{eq:scaled-weight-tail}
 \int_{d_A(x)\notin J} w(x)(1+|x|)^n
       \bigl(\dd x+\dd|\widetilde\nu|(x)\bigr)
      \le e^{-(2B_0+1/2)k^2}.
\end{equation}
Indeed, the lower bound on $V$ outside $J$ still holds outside
a slightly smaller interval. Its quadratic growth controls the
sum over unit intervals, and polynomial factors are absorbed by
Eq.~\eqref{eq:polynomial-depth-log-small}. The same proof applies
after convolution with a Gaussian of bounded variance. It also
bounds the exterior tail of a convolution of $w\dd|\widetilde\nu|$:
points in the smaller interval are a distance at least $ck^3$
from the complement of $J$.

We next express both relevant heat times as ordinary convolution.
Set
\begin{align}
 \tau&=(1+b)/2,\\
 \zeta&=r/\tau,\\
 \sigma(\dd x)&=e^{-c_2x^2}\widetilde\nu(\dd x).
\end{align}
Eqs.~\eqref{eq:wco-unitary} and~\eqref{eq:wco-square} imply
\begin{align}
 \mathsf P_\tau\sigma(x)&=\frac r{\sqrt\tau}\widetilde\delta(\zeta x),
         \label{eq:ie-mid-heat}\\
 \mathsf P_{2\tau}\sigma(x)&=r e^{c_2x^2}\mathcal L_A(x).
         \label{eq:ie-final-heat}
\end{align}
The first identity follows by comparing Gaussian kernels using
\begin{align}
 \frac1\tau+2(c_2-c_1)&=\frac1r,\\
 \zeta^2\left(\frac1r+2c_1\right)&=\frac1\tau.
\end{align}
Since $1-\zeta=O_M(A^{-4})$, the dilation changes $w$ by a
relative $o(1)$ on $J$. The open and compact bounds for the
energy, together with the unique minimum of $V+B$, give
\begin{align}
 E_A:=\int w\widetilde\delta^2\dd x
   &=e^{-(B_0+o(1))k^2},\label{eq:ie-weighted-rate}\\
 \int w|\mathsf P_\tau\sigma|^2\dd x&=(1+o(1))E_A.
\end{align}
For the second relation, substitute Eq.~\eqref{eq:ie-mid-heat}
and use $r^2/(\tau\zeta)=r\to1$.
For every fixed $a>0$, restricting either integral to
$|d_A(x)-d_0|\ge a$ gives $o(E_A)$. The factor $\varrho$ is
bounded above and below on the input interval and does not change
these conclusions. At time $2\tau$, a finite cover of $J$ by the
local terminal estimates gives
\begin{equation}\label{eq:ie-final-weight}
 \int w|\mathsf P_{2\tau}\sigma|^2\dd x
    \le e^{-(2B_0-\varepsilon+o(1))k^2}.
\end{equation}
On $J$, the exponent is at least $V(d)+2B(d)$ up to arbitrarily
small loss, while $c_2x^2=o(1)$. Outside $J$, use
Eq.~\eqref{eq:scaled-weight-tail} and the uniform unit-interval
bound for $|\sigma|$.

\subsubsection{Interpolation between the two heat times}
Define $g_t=\mathsf P_t(\sqrt w\,\sigma)$. For
$v\in\{\tau,2\tau\}$ and $j\in\{-1,1\}$, put
\begin{align}
 \beta_j(v)&=\left(1-\frac{jv}{2R^2}\right)^{-1},\\
 y_j(v,x)&=x_c+\beta_j(v)(x-x_c).
\end{align}
Completion of the square gives
\begin{equation}\label{eq:ie-weighted-heat}
 \mathsf P_v(w^{(1-j)/2}\sigma)(x)
  =\sqrt{\beta_j(v)}\,w_*^{-j/2}
    e^{j\beta_j(v)(x-x_c)^2/(4R^2)}
    g_{v\beta_j(v)}(y_j(v,x)).
\end{equation}
For $j=1$, changing variables to $y=y_1(v,x)$ yields
\begin{equation}
 \|g_{v\beta_1(v)}\|_2^2
 =\int w(x)e^{-(\beta_1(v)-1)(x-x_c)^2/(2R^2)}
                       |\mathsf P_v\sigma(x)|^2\dd x.
\end{equation}
The additional exponential is at most one and is
$1+O_\kappa(k^{-2})$ on $J$. Set
$t_\pm=\tau\beta_{\pm1}(\tau)$ and
$T=2\tau\beta_1(2\tau)$. For $g=g_{t_+}$, it follows that
\begin{align}
 \|g\|_2^2&=(1+o(1))E_A,\label{eq:ie-g-norm}\\
 \int_{|d_A(y)-d_0|\ge a}|g(y)|^2\dd y&=o(E_A),\qquad a>0.
\end{align}
Here $y_1(\tau,x)-x=O_\kappa(k^{-1})$ on $J$, so the change of
variables preserves concentration at $d_0$.

Apply Eqs.~\eqref{eq:heat-log-slope} and~\eqref{eq:ie-log-curvature}
to $H(t)=\log\|g_t\|_2^2$. Eq.~\eqref{eq:ie-g-norm} ensures
that this logarithm is defined. The total variation of
$\sqrt w\,\sigma$ is at most $CR\sqrt{w_*}$ by the
unit-interval bound. Convolution at time $k^{-2}$, together with
Eqs.~\eqref{eq:ie-final-weight} and~\eqref{eq:ie-g-norm}, gives
\begin{align}
 H(k^{-2})&\le(\varepsilon+o(1))k^2,\\
 H(t_+)&=(-B_0+o(1))k^2,\\
 H(T)&\le(-2B_0+\varepsilon+o(1))k^2.
\end{align}
For $t_+-2k^{-2}\le s\le t_+$, convexity and monotonicity imply
\begin{equation}
 \frac{H(t_+)-H(k^{-2})}{s-k^{-2}}
 \le H'(s)\le\frac{H(T)-H(t_+)}{T-t_+}.
\end{equation}
Since $t_+\to1$ and $T\to2$, this bounds
$|H'(s)/k^2+B_0|$ by $\varepsilon+o(1)$ throughout the interval.
Integration of Eq.~\eqref{eq:ie-log-curvature} over its first
half produces a time $s$ there with
$H''(s)\le(2\varepsilon+o(1))k^4$.
Integrating the slope bound also gives
$\|g_s\|_2\le C\|g\|_2$, with $C$ independent of $\varepsilon$.
Apply the $L^2$ contraction $\mathsf P_{t-s}$ to
$g_s''+B_0k^2g_s$. We obtain
\begin{equation}\label{eq:ie-oscillator}
 \|g_t''+B_0k^2 g_t\|_2
 \le (C\sqrt{\varepsilon}+o(1))k^2\|g\|_2,\qquad s\le t\le t_+.
\end{equation}
In particular, $\|g'\|_2\le Ck\|g\|_2$ and
$\|g_t''\|_2\le Ck^2\|g\|_2$ on this time interval.
Since $t_+-t_-=O_\kappa(k^{-4})$, integration of the heat
equation gives $\|g_{t_-}-g\|_2=o(\|g\|_2)$.

\subsubsection{The value and derivative at the contacts}
Consider the normalized autocorrelation
\begin{equation}
 C_A(z)=\frac{\int g(y)g(y+z/k)\dd y}{\|g\|_2^2}
\end{equation}
It satisfies $C_A(0)=1$ and $C_A'(0)=0$.
Cauchy--Schwarz and Eq.~\eqref{eq:ie-oscillator} give
\begin{equation}
 |C_A''(z)+B_0 C_A(z)|\le C\sqrt{\varepsilon}+o(1).
\end{equation}
Solving the corresponding inhomogeneous second-order equation
with these initial data gives
\begin{align}
 C_A(m)&=\cos(m\sqrt{B_0})+O(\sqrt\varepsilon)+o(1),
            \label{eq:ie-correlation-value}\\
 C_A'(m)&=-\sqrt{B_0}\sin(m\sqrt{B_0})+O(\sqrt\varepsilon)+o(1).
 \label{eq:ie-correlation-slope}
\end{align}
The error follows by integration against
$\sin(\sqrt{B_0}(z-t))/\sqrt{B_0}$. Its constant depends only
on $B_0$ and $m$.

For $j=0,1$, introduce the contact integrals and use the semigroup
identity to write
\begin{align}
 I_j&=\frac{1}{rk^j}\int w(x)\partial_x^j\mathsf P_{2\tau}\sigma(x)
                                                    \,\sigma(\dd x)\\
    &=\frac{1}{rk^j}\int \mathsf P_\tau(w\sigma)(x)
                          \,\partial_x^j\mathsf P_\tau\sigma(x)\dd x .
\end{align}
We will show that
\begin{equation}\label{eq:ie-heat-correlation}
 I_j/E_A=C_A^{(j)}(m)+o(1).
\end{equation}
Eq.~\eqref{eq:scaled-weight-tail} makes the exterior of $J$
contribute $o(E_A)$. On $J$, abbreviate
$\beta_{\pm1}(\tau)$ by $\beta_{\pm1}$.
Insert both signs of Eq.~\eqref{eq:ie-weighted-heat} and change
variables to $y=y_{-1}(\tau,x)$. The product of the Gaussian
prefactors, the Jacobian, and $1/r$ is $1+o(1)$ uniformly there:
$\beta_1-\beta_{-1}=O_\kappa(k^{-4})$ and
$|x-x_c|=O_\kappa(k^3)$. For $j=1$, differentiating the
prefactor gives a relative $O_\kappa(k^{-1})$ term, and the
argument derivative is $1+o(1)$. The preceding $L^2$ estimates
allow replacement of $g_{t_-}$ by $g$. Thus
\begin{align}
 I_j&=k^{-j}\int g(y)g^{(j)}(\Phi(y))\dd y+o(E_A),\\
 \Phi(y)&=x_c+\frac{\beta_1(\tau)}{\beta_{-1}(\tau)}(y-x_c).
\end{align}
Concentration from Eq.~\eqref{eq:ie-g-norm} permits extension
to the whole line, since $\Phi'\to1$.
Eq.~\eqref{eq:ie-gaussian-center} gives
\begin{equation}
 k(\Phi(y)-y)=\tau\beta_1(\tau)\{m-\kappa(d_A(y)-d_0)\}.
\end{equation}
On $|d_A(y)-d_0|\le a$, replacing $\Phi(y)$ by $y+m/k$
costs at most $(C_\kappa a+o(1))E_A$.
To see this, integrate $g^{(j+1)}$ between the two arguments
and use $\|g^{(j+1)}\|_2\le Ck^{j+1}\|g\|_2$.
Every intermediate affine map has derivative at least $1/2$.
The complementary region contributes $o(E_A)$ by concentration.
Letting $a\downarrow0$ proves Eq.~\eqref{eq:ie-heat-correlation}.

The exact terminal heat identity also gives
\begin{align}
 I_0&=\int w\mathcal L_A\,\dd\widetilde\nu,\\
 I_1&=k^{-1}\int w(\mathcal L_A'+2c_2x\mathcal L_A)\,\dd\widetilde\nu.
\end{align}
In both integrals, replacing $\mathcal L_A$ by $\widetilde h$
costs $o(E_A)$. Indeed,
\begin{equation}
 \mathcal L_A-\widetilde h
   =\mathcal T(\widetilde\delta-\widetilde v).
\end{equation}
For the symmetric kernel $G$ of $\mathcal T$ and $d_A(y)\in J$,
\begin{align}
 \mathcal T(w\widetilde\nu)(y)
   &=w(y)\{\widetilde\delta(y)+O_\kappa(k^{-1})\},\\
 \int w(x)|(\partial_x+2c_2x)G(x,y)|\,\dd|\widetilde\nu|(x)
   &\le C_\kappa w(y).
\end{align}
To justify these estimates, $|(\log w)'(y)|\le C_\kappa/k$ on
$J$, and the quadratic expression for $\log w$ gives
\begin{equation}
 \left|\frac{w(x)}{w(y)}-1\right|\le
 \left(\frac{C_\kappa|x-y|}{k}+\frac{|x-y|^2}{2R^2}\right)
       e^{C_\kappa|x-y|/k}.
\end{equation}
Summing Gaussian moments over unit intervals proves the two
kernel estimates. On $J$, the nonlinear remainder is at most
$C|\widetilde\delta|^2$ and
$\sup_J|\widetilde\delta|=o(1)$. Fubini's theorem then gives
the claimed $o(E_A)$ errors. The convolution tail estimate after
Eq.~\eqref{eq:scaled-weight-tail} treats the complement.

At every interior atom, both $\widetilde h$ and its derivative
vanish. The reference part of $\widetilde\nu$ is
$-\varrho\dd x$. Substitution, followed by integration by parts
in $I_1$, therefore gives
\begin{align}
 I_0&=-\int w w_0 h_A\dd x+o(E_A),\label{eq:ie-reference-contact}\\
 I_1&=k^{-1}\int\bigl((w\varrho)'-2c_2xw\varrho\bigr)
                                      \widetilde h\dd x+o(E_A).
\end{align}
The endpoint terms and the exterior integrals are negligible by
Eq.~\eqref{eq:scaled-weight-tail}. On $J$, the first integrand
before its minus sign is nonnegative. The second integrand,
including its factor $k^{-1}$, is bounded in absolute value by
$C_\kappa k^{-2}$ times the first.
Since Eq.~\eqref{eq:ie-heat-correlation} gives $|I_0|=O(E_A)$,
we obtain $\limsup I_0/E_A\le0$ and $I_1/E_A\to0$.
Use Eqs.~\eqref{eq:ie-correlation-value},
\eqref{eq:ie-correlation-slope}, and~\eqref{eq:ie-heat-correlation},
then let $\varepsilon\downarrow0$. The result is
\begin{align}
 \cos(m\sqrt{B_0})&\le0,\\
 \sin(m\sqrt{B_0})&=0.
\end{align}
Because $B_0>0$, these conditions make $m\sqrt{B_0}$ an odd
multiple of $\pi$.
\end{proof}

\begin{lemma}
\label{lem:discrete-slope-concavity}
\label{prop:central-orientation-abstract}
Let $J$ be an open interval and let $S:J\to\mathbb R$ be finite,
lower semicontinuous, and locally bounded. Let
$\mathcal D\subset\mathbb R$ be closed with empty interior.
Suppose every $C^2$ function touching $S$ from below at an
interior point has slope in $\mathcal D$ there. Then $S$ is
concave and $S'\in\mathcal D$ almost everywhere.
\end{lemma}
\begin{proof}
If $S$ is not concave, there exist $a<c<b$ such that $S(c)$ lies
strictly below the chord joining $(a,S(a))$ and $(b,S(b))$.
Perturb the chord's slope slightly to a number outside
$\mathcal D$, which is possible because $\mathcal D$ has empty
interior. For a sufficiently small perturbation, $S$ minus the
resulting affine function still attains an interior minimum on
$[a,b]$. Shift the affine function vertically to that minimum.
It is a lower touching test with slope outside $\mathcal D$,
contradicting the hypothesis. Thus $S$ is concave, hence
continuous and differentiable almost everywhere.

At a differentiability point $x_0$, write $m=S'(x_0)$.
For any $\varepsilon>0$, choose $r>0$ so that
$[x_0-r,x_0+r]\subset J$ and
\begin{equation}
 |S(x_0+t)-S(x_0)-mt|\le\varepsilon|t|,\qquad |t|\le r.
\end{equation}
The function $S(x_0+t)-mt+(2\varepsilon/r)t^2$ has larger
values at both endpoints than at zero. It therefore attains its
minimum at some $t_\varepsilon\in(-r,r)$.
The corresponding lower quadratic test has slope
$m-4\varepsilon t_\varepsilon/r\in\mathcal D$.
This slope differs from $m$ by at most $4\varepsilon$.
Closedness of $\mathcal D$ and $\varepsilon\downarrow0$ give
$m\in\mathcal D$.
\end{proof}

\subsection{Identification of the rate function}
Set $S=(2/3)B^{3/2}$. A lower touching test for $S$ can be
composed locally with the inverse of this increasing function
to obtain a lower test for $B$. Lemma~\ref{lem:ie-odd-slope}
therefore restricts the test slope for $S$ to
$\pi(2\mathbb Z+1)$. Lemma~\ref{lem:discrete-slope-concavity}
makes $S$ concave with derivative in this set almost everywhere.
When $L<\infty$, symmetry makes $S$ nondecreasing on $(0,L)$.
When $L=\infty$, a negative derivative would make $S$ eventually
negative by concavity, contradicting
Eq.~\eqref{eq:ie-rate-comparability}. Hence $S'\ge\pi$ almost
everywhere on $(0,L)$, or on the whole half-line if $L=\infty$.
Concavity also implies continuity of $B$.

Fix $0<d<L$ and choose a source $a$ with $d_A(a)\to d$.
Apply Proposition~\ref{prop:weighted-q-exterior}, which holds
in both parity cases. Its gap sum $S_a$ runs from $a$ to $A$,
whereas its logarithmic sum includes positive interior sources
on both sides of $a$. The logarithmic error is negligible by
Eq.~\eqref{eq:polynomial-depth-log-small}.
For fixed $t>0$, put $T=tk$. Since $0<d<L$, both $a/T$ and
$(A-a)/T$ tend to infinity. Thus each fixed bounded interval in
$(x-a)/T$ lies in the positive half of the source interval.
On that interval, Eq.~\eqref{eq:ie-sharp-upper-gap} bounds the
mesh by $(2\pi/\sqrt{B(d)}+o(1))/(tk^2)$.
First truncate the logarithmic kernel at a fixed height, so that
omitting $a$ costs only $O(k^{-2})$ after normalization.
Then enlarge the interval and remove the truncation.
Eq.~\eqref{eq:strip-log-integral} gives the lower limit
$t\sqrt{B(d)}$ for the normalized logarithmic sum.
Since $\lambda\to0$, it follows that
\begin{equation}
 t\sqrt{B(d)}\le\frac{t^2}{2}
   +\frac{1}{\kappa_{\mathrm Q}}\limsup_A k^{-2}S_a.
\end{equation}
The identity $D_A=k^3$ writes $k^{-2}S_a$ as the integral of
the piecewise constant gap length $kg$ in normalized depth.
Away from zero, continuity of $B$ and finite covers make the
sharp upper gap estimate uniform. Near zero, the integrable
bound $kg\le Cd^{-1/3}$ follows from Eq.~\eqref{eq:wf-gap}.
Consequently,
\begin{equation}
 \limsup_A k^{-2}S_a
 \le\int_0^d\frac{2\pi}{\sqrt{B(u)}}\dd u.
\end{equation}
Optimize the preceding quadratic inequality in $t$ to obtain
\begin{equation}\label{eq:ie-coarse-B}
 \frac{B(d)}2\le\frac{2\pi}{\kappa_{\mathrm Q}}
                         \int_0^d B(u)^{-1/2}\dd u.
\end{equation}
By Eq.~\eqref{eq:ie-rate-comparability}, $S(0+)=0$.
The same estimate and concavity give a finite positive initial
slope $m_0=\lim_{d\downarrow0}S(d)/d$.
Substituting $B(d)\sim(3m_0d/2)^{2/3}$ into
Eq.~\eqref{eq:ie-coarse-B} yields
$m_0\le4\pi/\kappa_{\mathrm Q}<3\pi$.
Concavity makes $S'$ nonincreasing. Since its positive values
are odd multiples of $\pi$, it must equal $\pi$ almost everywhere
on $(0,L)$. Symmetry determines the other half when $L<\infty$.
Thus
\begin{align}
 S(d)&=\pi\tau_L(d),\label{eq:ie-universal-profile}\\
 B(d)&=\left(\frac{3\pi}{2}\tau_L(d)\right)^{2/3}.
       \label{eq:ie-universal-profile-last}
\end{align}
Every subsequential rate is therefore the function $B_L$ of
Eq.~\eqref{eq:polynomial-depth-profile}.

\subsection{A matching lower bound on the terminal potential}
\begin{lemma}
\label{lem:ie-loud-terminal}
Fix $d_0\in\mathcal I_L$ and $\epsilon>0$.
Every sufficiently small fixed neighborhood of $d_0$ contains,
for all sufficiently large $A$ in the extracted subsequence,
a point $y_A$ satisfying
\begin{equation}
 h_A(y_A)\ge\exp[-(B(d_0)+\epsilon)k^2].
\end{equation}
The point may be chosen between consecutive occupied contacts in
a closed depth interval avoiding $L$ when $L<\infty$.
\end{lemma}
\begin{proof}
First suppose $d_0\ne L$ if $L<\infty$.
Choose $J\Subset\mathcal I_L$ containing $d_0$ in its interior
and, in the finite case, avoiding $L$. Put $B_0=B(d_0)$.
The identified profile gives
$B'(d_0)\sqrt{B_0}\in\{-\pi,\pi\}$.
In the proof of Lemma~\ref{lem:ie-odd-slope}, choose the lower
test to equal $B$ near $d_0$ and take $m=B'(d_0)$.
Eqs.~\eqref{eq:ie-correlation-value}
and~\eqref{eq:ie-heat-correlation} then give
\begin{equation}
 I_0/E_A=-1+O(\sqrt{\varepsilon})+o(1).
\end{equation}
Take $\varepsilon<\epsilon/2$ sufficiently small, and then choose
the fixed $\kappa$ in Eq.~\eqref{eq:ie-gaussian-center}.
Eqs.~\eqref{eq:ie-reference-contact}
and~\eqref{eq:scaled-weight-tail} imply
\begin{equation}
 \int_{d_A(x)\in J} w(x)w_0(x)h_A(x)\dd x\ge E_A/2
\end{equation}
for all sufficiently large $A$. Since $h_A\ge0$ on this interval
and $ww_0\le e^{\varepsilon k^2}$,
Eq.~\eqref{eq:ie-weighted-rate} gives
\begin{equation}
 \max_{d_A(x)\in J}h_A(x)
 \ge\frac{E_A}{2D_A|J|e^{\varepsilon k^2}}
 =e^{-(B_0+\varepsilon+o(1))k^2}.
\end{equation}
A positive point cannot be a contact, so it lies between two
consecutive occupied contacts. The interval $J$ may be chosen
inside any prescribed sufficiently small neighborhood, proving
the assertion away from the center. For a neighborhood of $L$,
choose an off-center point inside it and apply the result there.
Continuity of $B$ absorbs the rate difference into $\epsilon$.
\end{proof}

\subsection{Curvature at an occupied contact}
\label{sec:terminal-curvature-anchor}

\begin{lemma}
\label{lem:terminal-lobe-curvature}
Fix a compact depth interval in $\mathcal I_L$, avoiding $L$ if
$L<\infty$. At a fully saturated optimizer, let $a<b$ be
consecutive occupied contacts in this region. Set $g=b-a$ and
$k=D_A^{1/3}$. Then
\begin{equation}\label{eq:terminal-lobe-curvature}
 \max_{a\le x\le b}h(x)
 \le C g^2\max\{h''(a),h''(b)\}.
\end{equation}
Consequently, one endpoint has curvature at least
$ck^2\max_{[a,b]}h$.
\end{lemma}
\begin{proof}
We first separate the contact zeros from a factor with convex
logarithm. Write $Q=Q_A$, let $\boldsymbol z$ be the complete
contact list, and let $\boldsymbol s$ contain a value and a
first-derivative slot at each source. Strict confluent total
positivity gives $\det\mathbf M>0$ for
$\mathbf M=Q(\boldsymbol z,\boldsymbol s)$. Define its Schur remainder by
\begin{align}
 \mathcal R(x,t)
 &=Q(x,t)-Q(x,\boldsymbol s)\mathbf M^{-1}Q(\boldsymbol z,t)\\
 &=\frac{\det Q(\boldsymbol z+[x],\boldsymbol s+[t])}
         {\det\mathbf M}.
\end{align}
Let $\boldsymbol c$ have entry $\mu_i$ in each value slot and
zero in each derivative slot. Eq.~\eqref{eq:wqc-quadrature}, including its derivatives at
the contact zeros, gives
\begin{equation}
 \int_\R Q(\boldsymbol z,t)w_0(t)\dd t=\mathbf M\boldsymbol c.
\end{equation}
Integrating the remainder and using the definition of $h$ yields
\begin{equation}
 \int_\R\mathcal R(x,t)w_0(t)\dd t
 =\int_\R Q(x,t)w_0(t)\dd t-\sum_i\mu_iQ(x,x_i)=-h(x).
\end{equation}
Eq.~\eqref{eq:q-determinant-laplace} supplies the factorization
\begin{equation}
 \mathcal R(x,t)=C e^{-(x^2+t^2)/2}
       \prod_\ell(x-z_\ell)\prod_i(t-x_i)^2H(x,t),
\end{equation}
where $C>0$ and $H$ is a positive joint Laplace transform.
The variable row and column occur last, so the displayed
polynomials include their ordering signs. Integration in $t$
therefore gives
\begin{equation}
 h(x)=C e^{-x^2/2}P_h(x)H_h(x),
\end{equation}
with the contact polynomial
\begin{equation}
 P_h(x)=-\prod_\ell(x-z_\ell)
\end{equation}
and
\begin{equation}
 H_h(x)=\int_\R
   \exp\!\left(-\frac{t^2}{2(1-2\lambda)}\right)
   \prod_i(t-x_i)^2H(x,t)\dd t.
\end{equation}
Tonelli's theorem represents $H_h$ as a positive Laplace transform.
For $a<x<b$, the remainder integral is absolutely convergent
and $P_h(x)>0$, so $H_h(x)$ is finite and positive.
Exponential moments at nearby real arguments justify two
differentiations on this interval. The variance formula then
gives $(\log H_h)''\ge0$.

Because the depth interval avoids the center,
$a$ and $b$ are ordinary double contacts, with no extra contact
between them. Factor these two zeros as
\begin{equation}
 h(x)=(x-a)^2(b-x)^2R(x),\qquad R>0,\qquad a\le x\le b.
\end{equation}
Logarithmic differentiation of the remaining factors yields
\begin{equation}
 (\log R)''(x)
 \ge -1-\sum_{z\ne a,b}\frac{m_z}{(x-z)^2}.
\end{equation}
The integer $m_z$ is the multiplicity of a remaining contact.
In a fixed depth neighborhood, Eq.~\eqref{eq:q-natural-gaps}
separates sources by at least $c/k$. Sources at distance at
most $c_0D_A$ from the gap therefore contribute at most
$Ck^2\sum_{j\ge1}j^{-2}$. For $t\ge c_0D_A$, every source
within distance $2t$ of $x\in[a,b]$ has depth at most
$C(D_A+t)$. The lower gap bound consequently gives
\begin{equation}
 N([x-2t,x-t])+N([x+t,x+2t])
 \le C\{1+t(D_A+t)^{1/3}\}.
\end{equation}
Summing over dyadic annuli bounds the distant contribution by
\begin{equation}
 C D_A^{-2}+C\int_{c_0D_A}^{\infty}
       \frac{(D_A+t)^{1/3}}{t^2}\,\dd t
 \le C D_A^{-2/3}.
\end{equation}
All contact multiplicities are at most four. An unsupported
central contact is at distance at least $cD_A$ from the gap.
These observations give, uniformly for $a\le x\le b$,
\begin{equation}
 \sum_{z\ne a,b}\frac{m_z}{(x-z)^2}\le Ck^2.
\end{equation}
Therefore,
\begin{equation}
 (\log R)''\ge-Ck^2\quad\hbox{on }[a,b].
\end{equation}
Apply convexity to $\log R+Ck^2x^2/2$. For $0\le t\le1$, this gives
\begin{equation}
 \log R(a+tg)
 \le (1-t)\log R(a)+t\log R(b)
      +\tfrac12Ck^2g^2t(1-t).
\end{equation}
Since $g\asymp k^{-1}$, the quadratic correction is bounded.
Hence $R(x)\le C\max\{R(a),R(b)\}$ on the gap. Finally,
\begin{align}
 h''(a)&=2g^2R(a),\\
 h''(b)&=2g^2R(b),\\
 (x-a)^2(b-x)^2&\le g^4/16.
\end{align}
Combining these three identities with the bound on $R$ proves
Eq.~\eqref{eq:terminal-lobe-curvature}.
\end{proof}

\begin{lemma}
\label{lem:gaussian-division}
Let $\mathcal H_1=\mathsf P_1L^2(\mathbb R)$ with
$\|\mathsf P_1u\|_{\mathcal H_1}=\|u\|_2$.
If $f\in\mathcal H_1$ vanishes at $a$, then its removable
quotient belongs to $\mathcal H_1$ and obeys
\begin{equation}\label{eq:gaussian-division}
 \left\|\frac{f(x)}{x-a}\right\|_{\mathcal H_1}
 \le\sqrt{\pi/2}\,\|f\|_{\mathcal H_1}.
\end{equation}
For every $f\in\mathcal H_1$, the weighted setting also gives
\begin{equation}\label{eq:gaussian-fisher-embedding}
 \|f\|_{\mathcal H_S}^2\le C_M\|f\|_{\mathcal H_1}^2.
\end{equation}
\end{lemma}
\begin{proof}
Translation is an isometry, so it suffices to take $a=0$.
Write $f=\mathsf P_1u$. The condition $f(0)=0$ is
$\int e^{-y^2/2}u(y)\dd y=0$. Thus Eq.~\eqref{eq:wqe-division}
with $r=1$ defines
\begin{equation}
 u_1(y)=e^{y^2/2}\int_y^\infty e^{-t^2/2}u(t)\dd t.
\end{equation}
For $y\ge0$, substitute $t=y+s$ to obtain
\begin{equation}
 |u_1(y)|\le\int_0^\infty e^{-s^2/2}|u(y+s)|\dd s.
\end{equation}
For $y\le0$, use the equal negative left-tail expression.
The integral inequality for the $L^2$ norm on each half-line gives
\begin{equation}
 \|u_1\|_2\le\left(\int_0^\infty e^{-s^2/2}\dd s\right)\|u\|_2
             =\sqrt{\pi/2}\,\|u\|_2.
\end{equation}
The integral defining $u_1$ is locally absolutely continuous and
satisfies $yu_1-u_1'=u$. Gaussian integration by parts, justified
by the $L^2$ estimates, gives $x\mathsf P_1u_1=f$.
Thus $\mathsf P_1u_1$ is the removable quotient $f/x$, proving
Eq.~\eqref{eq:gaussian-division}.

For the embedding, again write $f=\mathsf P_1u$ and use
\begin{equation}
 T\bigl(u(\cdot/r)\bigr)(x)=\E u(x+Z)=f(x)
\end{equation}
The Fisher feature representation then yields
\begin{equation}
 \|f\|_{\mathcal H_S}^2
 \le\int |u(z/r)|^2F(z)w_0(z)\,dz
 =r\int |u(y)|^2F(ry)w_0(ry)\dd y
 \le C_M\|u\|_2^2.
\end{equation}
The final bound uses the global upper bound for $F$ and $w_0\le1$.
Since $\|u\|_2=\|f\|_{\mathcal H_1}$, it proves
Eq.~\eqref{eq:gaussian-fisher-embedding}.
\end{proof}

To apply the division lemma, we next construct a localized
terminal function that retains every contact zero and has a small
$L^2$ heat preimage.

\subsection{Localization preserving the contact zeros}
\label{sec:zero-preserving-localization}

\begin{lemma}
\label{lem:global-log-strip}
There exist $R_0,C>0$, depending only on an upper bound for
$\lambda A^2$, such that $F$ has no zeros in
$|\operatorname{Im}z|<R_0$. The branch of its logarithm that is
real on $\mathbb R$ satisfies
\begin{equation}
 |\log F(x+\ii y)|\le C\bigl(1+\operatorname{dist}(x,[-A/r,A/r])^2\bigr),
 \qquad |y|\le R_0/2.
\end{equation}
On the real axis, $v=\log F$ satisfies
\begin{equation}
 -1\le v''(x)\le C_M,\qquad x\in\mathbb R.
\end{equation}
In particular, $v_r(x)=v(rx)$ is analytic with uniform polynomial
growth in a fixed strip, and $h=\mathsf P_1v_r$.
\end{lemma}
\begin{proof}
Completion of the square writes $F$ as a positive variance-one
mixture with centers $c_i=x_i/r$ and coefficients
$\mu_i e^{a_0x_i^2}/r$. The coefficients have uniformly bounded
mass on unit intervals, because $a_0A^2$ is bounded and $\mu$
has that property. The endpoint coefficients are bounded below
by Proposition~\ref{prop:weighted-endpoint-product}.
The lower bound for $F$ extends from $[-A,A]$ to the center hull
$J=[-A/r,A/r]$ by the uniform derivative bound and its
$O_M(A^{-1})$ enlargement.

Let $\zeta$ be the projection of a real $x$ onto $J$, and denote
the posterior mixture expectation at $x$ by $\mathbb E_x$.
The unit-interval mass bounds imply
\begin{equation}\label{eq:global-posterior-moments}
 \mathbb E_x|c_i-\zeta|^j\le C_{M,j},\qquad j\in\{1,2\}.
\end{equation}
For $x\in J$, divide the Gaussian-weighted moment sums by the
lower bound for $F$. For $x=A/r+t$, divide by the endpoint
contribution instead. A center at distance $s\ge0$ inside that
endpoint has relative Gaussian factor
$e^{-ts-s^2/2}\le e^{-s^2/2}$. Summing over unit intervals
therefore gives the same moment bounds. Reflection treats the
left exterior. The identity
$v''(x)=\operatorname{Var}_x(c_i)-1$ proves the second-derivative
estimate. For real $y$, we also have
\begin{equation}
 F(x+\ii y)=F(x)e^{y^2/2+\ii y(\zeta-x)}
                 \mathbb E_x e^{\ii y(c_i-\zeta)}.
\end{equation}
The final expectation differs from one by at most $C|y|$.
Choose $R_0$ so that it stays in the disk of radius $1/2$ about
one. This proves zero-freeness. Taking the continuous logarithm,
the bounded logarithm on this disk and the real quadratic bound
for $v$ give the asserted complex growth. Finally,
$Tv(x)=\mathbb E v(rx+rZ)=\mathsf P_1v_r(x)$.
\end{proof}

\begin{proposition}
\label{prop:localized-interpolation-cost}
Fix $\epsilon_0,\delta>0$, choose $A^{\epsilon_0}\le D_A\le A$,
and put $k=D_A^{1/3}$. Let $a=x_i$ be an ordinary occupied
contact satisfying $2\delta D_A\le A-|a|$.
Suppose $B$ lies in a fixed bounded nonnegative interval and,
for some $\varepsilon>0$,
\begin{align}
 \sup_{|x-a|\le2\delta D_A}|v_r(x)|
   &\le e^{-(B/2-\varepsilon)k^2},
       \label{eq:localized-input-rate}\\
 h''(a)&\ge e^{-(B+\varepsilon)k^2}.
       \label{eq:localized-curvature-rate}
\end{align}
Then its Fisher derivative-interpolation cost satisfies
\begin{equation}\label{eq:localized-cost-bound}
 \log c_i\le (B+C\varepsilon+o(1))k^2.
\end{equation}
The coefficient of $\varepsilon$ depends only on the fixed bound
for $B$. The term $o(1)$ may also depend on
$\epsilon_0,\delta$, and $\varepsilon$.
\end{proposition}
\begin{proof}
We construct an entire multiplier equal to one at $a$.
Multiplication preserves the contact zeros, while the construction
allows direct control of the heat preimage.

Choose a fixed strip height $R>0$ allowed by
Lemma~\ref{lem:global-log-strip}. For
$|s-a|\le3\delta D_A/2$, apply the maximum principle on
$0\le\operatorname{Im}z\le R$ to
$e^{-(z-s)^2}v_r(z)$. On the real axis its modulus is at most
$e^{-(B/2-\varepsilon)k^2}$ for large $A$:
Eq.~\eqref{eq:localized-input-rate} treats the local interval,
and the Gaussian factor treats its complement. On the upper
boundary the bound is $C(1+A)^2$.
The logarithmic modulus at $s+\ii y$ is bounded by the affine
interpolation of these boundary logarithms. Decay at both real
ends justifies the unbounded-strip maximum principle.
Reflection gives the lower strip. Since $\log A=o(k^2)$,
we may choose a fixed $0<t_0<R/4$ small enough that
\begin{equation}\label{eq:localized-complex-rate}
 \sup_{\substack{|s-a|\le3\delta D_A/2\\ |y|\le 3t_0}}
 |v_r(s+\ii y)|\le e^{-(B/2-2\varepsilon)k^2}.
\end{equation}
Cauchy's formula gives the same exponential bound, up to a fixed
factor, for the first two derivatives on
$|s-a|\le\delta D_A$ and $|y|\le2t_0$.

Let $n=\lceil k^2\rceil$ and define the probability density
\begin{equation}
 p_n(t)=c_n(1-t^2/t_0^2)^n,\qquad -t_0\le t\le t_0,
\end{equation}
extended by zero outside this interval. Integration over
$|t|\le t_0/(2\sqrt n)$ shows that $c_n\le C\sqrt n/t_0$.
Set
\begin{align}
 W_n(x)&=\int_{-t_0}^{t_0}p_n(t)e^{\ii tx}\dd t,\\
 U(t,y)&=e^{t^2/2+\ii t(y-a)}v_r(y-\ii t),\\
 u_n(y)&=\int_{-t_0}^{t_0}p_n(t)U(t,y)\dd t .
\end{align}
Direct differentiation gives
$\partial_tU=\ii(y-a-\partial_y)U$. Gaussian integration by parts
therefore yields
\begin{equation}
 \partial_t(\mathsf P_1U(t,\cdot))(x)
   =\ii(x-a)(\mathsf P_1U(t,\cdot))(x).
\end{equation}
The strip bounds justify differentiation and remove the boundary
terms. At $t=0$, the heat integral equals $h(x)$.
Solving this scalar equation and integrating against $p_n$ gives
\begin{align}
 \mathsf P_1u_n(x)&=W_n(x-a)h(x),\\
 W_n(0)&=1.
\end{align}

For $|y-a|\le\delta D_A$, Eq.~\eqref{eq:localized-complex-rate}
bounds $|u_n^{(j)}(y)|$ by
$Ce^{-(B/2-2\varepsilon)k^2}$, for $j=0,1,2$.
For the tails, write
$\partial_y^jU(t,y)=e^{\ii t(y-a)}G_j(t,y)$.
For complex $|t|\le2t_0$, the strip estimate and Cauchy's
formula give $|G_j(t,y)|\le C(1+A+|y|)^2$.
On this disk the polynomial defining $p_n$ is at most $c_n5^n$.
Cauchy's estimate on circles of radius $t_0$ therefore bounds
the $n$th derivative of $p_nG_j$ on $[-t_0,t_0]$ by
$C(1+A+|y|)^2c_n5^n n!t_0^{-n}$.
Because $p_n$ has zeros of order $n$ at the endpoints,
$n$ integrations by parts have no boundary terms and give
\begin{equation}
 |u_n^{(j)}(y)|
 \le C\sqrt n(1+A+|y|)^2
     \left(\frac{5n}{t_0|y-a|}\right)^n,\qquad |y-a|\ge\delta D_A.
\end{equation}
Since $D_A=k^3$, the squared tail integral remains at most
$\exp[-ck^2\log k+O(\log A)]$ after multiplication by
$1+y^4$. Combining the local and exterior estimates gives
\begin{equation}\label{eq:localized-preimage-norms}
 \|y^\ell u_n^{(j)}\|_2^2
 \le \exp[-(B-4\varepsilon-o(1))k^2],\qquad 0\le j,\ell\le 2 .
\end{equation}

Raise the two simple endpoint zeros to order two by setting
\begin{equation}
 H_n(x)=\frac{A^2-x^2}{A^2-a^2}W_n(x-a)h(x).
\end{equation}
For $\mathsf B=y-\partial_y$, Gaussian integration by parts gives
$x\mathsf P_1u=\mathsf P_1\mathsf Bu$ and its second iterate.
Thus
\begin{align}
 H_n&=\mathsf P_1\widetilde u_n,\\
 \widetilde u_n&=\frac{A^2-\mathsf B^2}{A^2-a^2}u_n,\\
 \mathsf B^2u&=(y^2-1)u-2yu'+u''.
\end{align}
The depth assumption implies
\begin{equation}
 \frac{A^2}{A^2-a^2}\le\frac{A}{2\delta D_A}.
\end{equation}
This factor grows at most polynomially in $A$.
Eq.~\eqref{eq:localized-preimage-norms} therefore gives the same
exponential bound for $\|H_n\|_{\mathcal H_1}^2$.
The function $H_n$ has a double zero at every occupied source,
and $H_n''(a)=h''(a)$. Hence
\begin{equation}
 \gamma_i(x)=\frac{2H_n(x)}{(x-a)h''(a)}
\end{equation}
satisfies $\gamma_i(x_j)=0$ at all sources and
$\gamma_i'(x_j)=\mathbf1_{\{j=i\}}$.
The division estimate and Fisher embedding in
Lemma~\ref{lem:gaussian-division}, followed by
Eq.~\eqref{eq:localized-curvature-rate}, give
\begin{equation}
 c_i\le\|\gamma_i\|_{\mathcal H_S}^2
 \le \exp[(B+C\varepsilon+o(1))k^2],
\end{equation}
which proves Eq.~\eqref{eq:localized-cost-bound}.
\end{proof}

\subsection{Local counts from interpolation costs}
\label{sec:sharp-fisher-count}
The strip kernel $G_H$ of Eq.~\eqref{eq:strip-log-kernel} also
quantifies the cost of interpolation zeros. The exponential part
of the next estimate determines the local count. Its factor
$H^3$ will also be used in Appendix~\ref{app:hardy-comparison}.

\begin{lemma}\label{lem:sharp-fisher-strip}
Let $a=x_i$ be a mass point and let $H\to\infty$ with
$A-|a|\ge H(\log A)^2$. Then
\begin{equation}\label{eq:sharp-fisher-strip}
 c_i\ge c H^3\exp\left\{-H^2+4\sum_{j\ne i}G_H(a-x_j)\right\}.
\end{equation}
The constant is uniform in the indicated mass points and heights.
\end{lemma}
\begin{proof}
Let $g$ be the minimum-norm derivative interpolant at $a$.
The Fisher feature representation gives
\begin{align}
 g(z)&=\int K(z,y)\sqrt{\frac{w_0(y)}{F(y)}}\,u(y)\dd y,\\
 \|u\|_2^2&=c_i.
\end{align}
Indeed, $g$ lies in the span of the value and derivative kernels.
Their Gram inner products agree with those of their feature
representatives, which gives the equality of norms.

Put $L=H(\log A)^2$. If $|x-a|\le3L/4$, then $x/r\in[-A,A]$
for large $A$, because $|x/r-x|=O_M(A^{-1})$.
Completion of the square gives
$K(x,y)=r^{-1}e^{a_0x^2}\phi(y-x/r)$.
Eq.~\eqref{eq:fisher-count-F-lower} therefore yields
\begin{equation}
 |K(x+\ii t,y)|\sqrt{\frac{w_0(y)}{F(y)}}
 \le C e^{t^2/2} e^{-(y-x/r)^2/4}.
\end{equation}
Cauchy--Schwarz with this Gaussian weight, followed by integration
in $x$, gives
\begin{equation}\label{eq:strip-horizontal}
 \int_{|x-a|\le3L/4}|g(x+\ii t)|^2\dd x\le C e^{t^2}c_i .
\end{equation}

Both one-variable Gaussian integrals are uniformly bounded.
On the rectangle $|\operatorname{Re}z-a|\le3L/4$,
$|\operatorname{Im}z|\le H$, divide $g$ by
\begin{align}
 B(z)&=b_i(z)\prod_{\substack{j\ne i\\|x_j-a|\le L/2}} b_j(z)^2,\\
 b_j(z)&=\tanh\frac{\pi(z-x_j)}{4H}.
\end{align}
The interpolation zeros make the quotient holomorphic.
Every factor has modulus one on the horizontal sides.
On each vertical side its modulus is at least
$1-Ce^{-\pi L/(8H)}$. Since
Eq.~\eqref{eq:natural-interval-count} gives $N=O(A^{4/3})$,
the reciprocal product is bounded uniformly there.

Apply the Cauchy integral formula to $g/B$ at $a$.
On the horizontal sides, Eq.~\eqref{eq:strip-horizontal} and
$\int_\R(x^2+H^2)^{-1}\dd x=\pi/H$ give a bound
$Ce^{H^2/2}\sqrt{c_i/H}$. On the vertical sides, the distance
to $a$ is at least $3L/4$. Eq.~\eqref{eq:fisher-count-complex}
then bounds each contribution by
 
\begin{equation}
 \frac{C\sqrt{c_i}}{L}\int_{-H}^H e^{t^2/2}\dd t
 \le\frac{C\sqrt{c_i}}{LH}e^{H^2/2},
\end{equation}
where $H^2-t^2\ge H(H-|t|)$ was used.
Since $g'(a)=1$, the value of the quotient at $a$ gives
\begin{equation}
 \frac{4H}{\pi}\exp\left(2\sum_{\substack{j\ne i\\|x_j-a|\le L/2}}
             G_H(a-x_j)\right)
 =\frac1{|B'(a)|}\le C e^{H^2/2}\sqrt{c_i/H}.
\end{equation}
The omitted zeros contribute
$O(Ne^{-\pi L/(4H)})=o(1)$ to the logarithmic sum.
Squaring and rearranging proves Eq.~\eqref{eq:sharp-fisher-strip}.
\end{proof}

\subsection{Completion of the proof of Theorem~\ref{thm:polynomial-depth-leading}}
\label{sec:polynomial-depth-leading}
Eq.~\eqref{eq:ie-universal-profile-last} identifies the rate
with $B_L$. Its continuity and the open-set and compact-set
bounds in Eqs.~\eqref{eq:ie-open} and~\eqref{eq:ie-closed} prove
Eq.~\eqref{eq:polynomial-depth-energy-rate}. Every subsequence
admits an extraction with this same rate, so the conclusion holds
on the original sequence. Finite covers of compact depth intervals
turn Eqs.~\eqref{eq:ie-pointwise}, \eqref{eq:ie-terminal-decay},
and~\eqref{eq:ie-sharp-upper-gap} into the asserted uniform
pointwise and gap estimates. We now prove the cost and counting
statements.

Fix $d_0\in\mathcal I_L$ and a target mass point $a_A$ with
limiting depth $d_0$. Lemma~\ref{lem:ie-loud-terminal} supplies,
in any fixed neighborhood of $d_0$, a gap whose maximum of $h_A$
is at least
\begin{equation}
 \exp[-(B_L(d_0)+\varepsilon)k^2].
\end{equation}
When $L<\infty$, choose that gap in a fixed closed interval
avoiding the center. Its length is $O(k^{-1})$, so
Lemma~\ref{lem:terminal-lobe-curvature} gives an adjacent contact
with curvature at least a constant times $k^2$ times this maximum.

Apply Proposition~\ref{prop:localized-interpolation-cost} at the
selected contact. Choose the gap within $\delta D_A$ of $a_A$,
where $\delta>0$ is fixed and small, and keep its
$2\delta D_A$ buffer in a slightly larger depth neighborhood.
There $|\log F|\le C_M|F-1|$ and $r=1+O_M(A^{-2})$.
The pointwise estimate therefore bounds $v_r(x)=v(rx)$ as
required. Continuity of $B_L$ absorbs its variation over the
buffer into the exponent slack. The curvature estimate supplies
the second hypothesis. Hence the selected contact has cost
exponent at most $B_L(d_0)$ with arbitrarily small slack.

For any two occupied contacts, the cofactor identity and
Eq.~\eqref{eq:fisher-count-holder} imply
\begin{equation}\label{eq:normalized-cost-transfer}
 \left|\log\frac{c_i}{\mu_i^2}
       -\log\frac{c_j}{\mu_j^2}\right|
 \le C_M|x_i-x_j|^{2/3}.
\end{equation}
Eq.~\eqref{eq:q-natural-masses} gives
$|\log\mu_i|=O_M(\log A)$. The selected contact is at distance
at most $2\delta D_A$ from $a_A$ for large $A$.
Eq.~\eqref{eq:normalized-cost-transfer} therefore increases the
logarithmic cost bound by at most
\begin{equation}
 C_M\delta^{2/3}k^2+O_M(\log A).
\end{equation}
Divide by $k^2$ and apply Eq.~\eqref{eq:polynomial-depth-log-small}.
Take the upper limit, then let $\delta$ and the exponent slack
tend to zero. This proves the upper bound in
Eq.~\eqref{eq:polynomial-depth-cost}.

It remains to show that the upper gap bound is attained on average.
For a center $z_A$ of limiting depth $d_0$, let $a_A$ be its
nearest mass point and put $q_0=\sqrt{B_L(d_0)}$.
Use the coordinate $s=(x-a_A)/k$, put $s_j=(x_j-a_A)/k$, and define
\begin{equation}
 Q_A(s)=\frac{2\pi}{k g_j},\qquad s_j\le s<s_{j+1}.
\end{equation}
On each fixed bounded interval, all gap midpoints have limiting
depth $d_0$. Eq.~\eqref{eq:polynomial-depth-gap} therefore gives
$Q_A\ge q_0-o(1)$ uniformly. Also
$A-|a_A|\asymp D_A=k^3$, so
$q_0k(\log A)^2=o(A-|a_A|)$.
Apply Lemma~\ref{lem:sharp-fisher-strip} with $H=q_0k$ and use
the cost bound just proved. With $G=G_{q_0}$, this yields
\begin{equation}\label{eq:local-count-kernel-bound}
 \limsup_{A\to\infty}\frac1{k^2}
   \sum_{s_j\ne0}G(s_j)\le\frac{q_0^2}{2}.
\end{equation}
The constant frequency $q_0$ attains this bound, because
\begin{equation}
 \frac{q_0}{2\pi}\int_\R G(s)\dd s=\frac{q_0^2}{2}.
\end{equation}
by scaling Eq.~\eqref{eq:strip-log-integral}.

For a direct comparison with the piecewise frequency, truncate
$G$ at height $R$ and set it to zero outside $[-R,R]$.
Call the resulting function $G^{[R]}$, with $G^{[R]}(0)=R$.
Every rescaled gap has measure $1/k^2$ under
$Q_A(s)\dd s/(2\pi)$. Replacing $G^{[R]}$ by its value at the
left endpoint of a gap costs at most its oscillation there,
multiplied by $1/k^2$. The sum of these oscillations is bounded
by its total variation, namely $2R$. Hence
\begin{equation}
 \left|\frac1{2\pi}\int G^{[R]} Q_A\dd s
       -\frac1{k^2}\sum_j G^{[R]}(s_j)\right|\le\frac{2R}{k^2}.
\end{equation}
For fixed $R$, the central sample adds only $R/k^2$ to the sum
in Eq.~\eqref{eq:local-count-kernel-bound}.
Together with $Q_A\ge q_0-o(1)$, this comparison gives
\begin{equation}
 \liminf_{A\to\infty}\frac1{k^2}\sum_{s_j\ne0}G(s_j)
 \ge\frac{q_0}{2\pi}\int_\R G^{[R]}(s)\dd s.
\end{equation}
Letting $R\to\infty$ makes the right side $q_0^2/2$.
The lower strip estimate in Eq.~\eqref{eq:sharp-fisher-strip},
with $H=q_0k$, now yields
\begin{equation}
 \liminf_{A\to\infty}\frac{\log c_{i_A}}{k^2}
 \ge-q_0^2+4\frac{q_0^2}{2}=B_L(d_0).
\end{equation}
Here $i_A$ indexes the anchor $a_A$. Taking the center to be
any prescribed mass point proves the reverse bound in
Eq.~\eqref{eq:polynomial-depth-cost}.

We use the same comparison to finish the counting argument.
The uniform lower bound for $Q_A$ makes the negative part of
$Q_A-q_0$ have vanishing integral on $[-R,R]$.
Subtracting the constant-frequency contribution gives
\begin{equation}
 \limsup_{A\to\infty}\int G^{[R]}|Q_A-q_0|\dd s
 \le q_0\int_\R(G-G^{[R]})\dd s.
\end{equation}
On a fixed bounded interval $I$, $G^{[R]}$ is bounded below by a
positive constant for all sufficiently large $R$.
The right side tends to zero as $R\to\infty$, proving
$Q_A\to q_0$ in $L^1(I)$. Since $Q_A\ge q_0/2$ eventually,
the reciprocals converge in $L^1(I)$ as well.

The number of nodes in $I$, divided by $k^2$, differs from
$\int_IQ_A\dd s/(2\pi)$ by at most $2/k^2$, accounting for
the two possible partial cells. This proves convergence of the
counting measures on intervals, and then on continuous compactly
supported tests by step-function approximation.
Finally, Eq.~\eqref{eq:wf-gap} gives $|a_A-z_A|=O(k^{-1})$.
The resulting $O(k^{-2})$ translation of the rescaled coordinate
preserves both conclusions, using the estimates on a slightly
larger fixed interval. This proves
Eq.~\eqref{eq:polynomial-depth-mesoscopic} and completes the theorem.

\begin{corollary}
\label{cor:uniform-polynomial-depth}
Write $D(x)=A-|x|$. Fix $\epsilon_0>0$ and $\varepsilon>0$.
Uniformly over fully saturated optimizers and points satisfying
$A^{\epsilon_0}\le D(x)\le A$,
\begin{align}
 |F_A(x)-1|&\le
    \exp[-(c_*^{2/3}/2-\varepsilon)D(x)^{2/3}],\\
 |h_A(x)|&\le
    \exp[-(c_*^{2/3}-\varepsilon)D(x)^{2/3}]
\end{align}
for all sufficiently large $A$. The first bound also holds for
the physical tilted output $\mathcal F_A(x)$.
For occupied contacts in this region,
\begin{equation}
 \left|\log c_i-c_*^{2/3}D(x_i)^{2/3}\right|
 \le\varepsilon D(x_i)^{2/3},
\end{equation}
and for complete gaps with midpoint $z_i$ in the region,
\begin{equation}
 D(z_i)^{1/3}g_i\le \frac{2\pi}{c_*^{1/3}}+\varepsilon.
\end{equation}
For any sequence of centers $z_A$ in the same region, set
$k_A=D(z_A)^{1/3}$. Then
\begin{equation}
 \frac{1}{k_A^2}\sum_i\delta_{(x_i-z_A)/k_A}
       \ \Longrightarrow\ \frac{c_*^{1/3}}{2\pi}\dd s,
\end{equation}
The normalized local frequency and its reciprocal have the
corresponding $L^1$ limits on every fixed bounded interval.
\end{corollary}
\begin{proof}
If an assertion failed, choose a violating sequence and reflect
about zero when necessary. Set $D_A=D(z_A)$ and extract a
subsequence on which $A/D_A$ has a finite or infinite limit.
Theorem~\ref{thm:polynomial-depth-leading} applies at $d=1$,
where $B_L(1)=c_*^{2/3}$ for every $L\ge1$, and gives a
contradiction. For the physical output, use
$\mathcal F_A(x)=F_A(rx)$ and
$A-|rx|=D(x)+O_M(A^{-1})$.
The relative change in $D(x)^{2/3}$ tends to zero uniformly
on $D(x)\ge A^{\epsilon_0}$. A reduction of the fixed exponent
slack proves the same bound for the physical field.
\end{proof}

\section{Regularity of the Interpolation Costs}\label{app:costs}
\label{sec:paper-cost-moduli}

We now prove that the normalized interpolation costs vary on the
scale required to define a local frequency. The proof uses the
mixed Hessian of the logarithmic Fisher determinant. Its row and
column sums are uniformly bounded, while its order-two positivity
controls how much a row can concentrate near either end of the
source list. The source count then converts this rank estimate into
a bound in terms of physical depth.

Throughout this appendix the optimizer is fully saturated and
$0\le\lambda A^2\le M$, where $M$ is fixed. All derivatives with
respect to interpolation sites keep the Fisher kernel fixed.
Set $b=1-2\lambda$, $r=\sqrt b$ and $a_0=\lambda/b$, and recall
\begin{align}
 S(s,t)&=\int K_\lambda(s,z)K_\lambda(t,z)
                     \frac{e^{-a_0z^2}}{F(z)}\dd z,\\
 V(z)&=(1+a_0)z^2+\log F(z).
\end{align}
Lemma~\ref{lem:global-log-strip} implies uniform bounds
$0<c_0\le V''\le C_0$. For two strictly ordered lists of the same
length, define
\begin{align}
 D_S(s,t)&=\det[S(s_i,t_j)],\\
 W_{ij}(s,t)&=\partial_{s_i}\partial_{t_j}\log D_S(s,t).
\end{align}
At repeated sites we first divide by the Vandermonde factor within
each coalescing block and then take the complete confluent limit.
Each factor depends on only one list, so this normalization leaves
the mixed derivatives unchanged.

For the costs in Eq.~\eqref{eq:fisher-cardinal-cost}, write
$E_i=\log(c_i/\mu_i^2)$. The two estimates to be proved are
\begin{align}
 |E_i-E_j|&\le C\int_{\min(x_i,x_j)}^{\max(x_i,x_j)}
          (1+A-|x|)^{-1/3}\dd x\label{eq:paper-cost-force-summary},\\
 |(\log\rho_i)'(x_i)-4a_0x_i|&\le C(1+A-|x_i|)^{-1/3}.
\end{align}
Here $\rho_i(t)$ is the squared distance of the value feature at
$t$ from the span of the value and derivative features at all
sources other than $x_i$. The first estimate controls the costs
themselves. The second controls the derivative of a minimum-norm
value interpolant.

\subsection{Order-two positivity and confluence}
\label{sec:push5-tp2-audit}

\begin{proposition}
\label{prop:push5-block-tp2}
Let $S$ be smooth and suppose that every ordered complete confluent
minor of $S$ is strictly positive. For distinct ordered lists $s,t$
of equal length, define the matrix $\mathbf W=(W_{ij})$ by
\begin{equation}
 W_{ij}=\partial_{s_i}\partial_{t_j}
                  \log\det[S(s_i,t_j)].
\end{equation}
Then $\mathbf W$ has strictly positive entries and strictly positive ordered
$2$ by $2$ minors. When complete confluent blocks in the two lists
are split independently, the labelled entries have limits. The
limiting matrix is TP2 with nonnegative entries and minors.
\end{proposition}
\begin{proof}
Let $\mathbf G=(G_{ij})$ with $G_{ij}=S(s_i,t_j)$, and let
$\mathbf U$, $\mathbf V$, and $\mathbf T$ have entries
\begin{align}
 U_{ij}&=\partial_sS(s_i,t_j),\\
 V_{ij}&=\partial_tS(s_i,t_j),\\
 T_{ij}&=\partial_s\partial_tS(s_i,t_j).
\end{align}
With $\mathbf A=\mathbf G^{-\mathsf T}$, define
\begin{equation}
 \mathbf R=\mathbf T-\mathbf U\mathbf G^{-1}\mathbf V.
\end{equation}
Differentiating the logarithmic determinant once in each list gives
\begin{equation}\label{eq:push5-block-Schur-Hessian}
 W_{ij}=A_{ij}R_{ij}.
\end{equation}
For ordered subsets $I,J$ of $\{1,\ldots,m\}$ with the same size,
equal to one or two, let $I^c,J^c$ denote their complements.
A colon in a matrix subscript retains all indices in that position.
Jacobi's identity and the Schur complement formula give
\begin{align}
 \det\mathbf A_{I,J}
 &=(-1)^{\sum_{i\in I}i+\sum_{j\in J}j}\frac{\det\mathbf G_{I^c,J^c}}{\det\mathbf G},\\
 \det\mathbf R_{I,J}
 &=\frac{\det\begin{pmatrix}\mathbf G&\mathbf V_{:,J}\\\mathbf U_{I,:}&\mathbf T_{I,J}\end{pmatrix}}
         {\det\mathbf G}.
\end{align}
The complementary minor in the first identity is positive.
In the second identity, move each appended derivative row and
column next to its value row or column. The resulting determinant
is a positive complete confluent minor, and the combined sign of
these permutations is $(-1)^{\sum_{i\in I}i+\sum_{j\in J}j}$. It follows that
the matrices with entries $(-1)^{i+j}A_{ij}$ and
$(-1)^{i+j}R_{ij}$ have positive entries and positive ordered
minors of size two. Eq.~\eqref{eq:push5-block-Schur-Hessian}
expresses $\mathbf W$ as their entrywise product. Multiplying
the two order-two inequalities therefore proves the assertion
for distinct sites.

The determinant divided by the separate within-block Vandermonde
factors has a smooth positive extension at coalescing sites. This
extension is symmetric in the labelled coordinates of each block.
Its logarithm has the same mixed row--column derivatives as the
original determinant. Thus, if a row block has $r_\alpha$ entries
and a column block has $c_\beta$ entries, symmetry gives
\begin{equation}\label{eq:push5-raw-confluent-limit}
 W_{ij}\longrightarrow
   \frac{\mathcal W_{\alpha\beta}}{r_\alpha c_\beta},
 \qquad i\in\alpha,\quad j\in\beta,
\end{equation}
where $\mathcal W_{\alpha\beta}$ differentiates with respect to the
two block locations. The labelled limits therefore exist, and the
nonnegative TP2 inequalities pass to them by continuity. Finite
sums against bounded coordinate displacements pass to the same
limits.
\end{proof}

The mixed Hessian is also unchanged by the normalizations used
elsewhere in the manuscript. Divided derivatives introduce only
site-independent factorials. Complete monic covariant-derivative
blocks are obtained by triangular transformations of determinant
one. Positive row and column gauges add to the logarithmic
determinant a function of each list separately.

\subsection{Rank weights and the cost modulus}
\label{sec:push5-rank-weighted-locality}

\begin{lemma}
\label{lem:push5-rank-weight}
Let $\mathbf W=(W_{ij})$ be a nonnegative TP2 matrix of size $m$ by $m$. Suppose its
row sums $r_i$ and column sums satisfy
\begin{align}
 0<c&\le r_i\le C,\\
 \sum_iW_{ij}&\le C.
\end{align}
Set $d_i=\min\{i,m+1-i\}$. For each $0<\gamma<1$,
\begin{equation}\label{eq:push5-rank-weight}
 \sum_j W_{ij}d_j^{-\gamma}\le C_{c,C,\gamma}d_i^{-\gamma}.
\end{equation}
\end{lemma}
\begin{proof}
Normalize each row to the probability vector $p_{ij}=W_{ij}/r_i$.
The TP2 inequalities imply that these probability vectors increase
in stochastic order. If
$\tau_i^-(n)=\sum_{j\le n}p_{ij}$, every row $k\le i$ has left-tail
probability at least $\tau_i^-(n)$. The lower row bound and upper
column bound consequently imply
\begin{equation}
 ci\tau_i^-(n)\le\sum_{k\le i}\sum_{j\le n}W_{kj}\le Cn.
\end{equation}
The corresponding right-tail argument gives
\begin{equation}
 c(m+1-i)\sum_{j\ge m+1-n}p_{ij}\le Cn.
\end{equation}
If $J$ has distribution $p_i$ and $D=d_J$, the union of these two
tail events therefore satisfies
\begin{equation}\label{eq:push5-rank-tail}
 \mathbb P_i(D\le t)\le
 \min\{1,C_1t/d_i\},\qquad t\ge1.
\end{equation}
Using the integral representation of a negative power, we obtain
\begin{align}
 \mathbb E_i D^{-\gamma}
 &=\gamma\int_1^\infty t^{-\gamma-1}\mathbb P_i(D\le t)\dd t,\\
 &\le C_1\gamma d_i^{-1}\int_1^{d_i}t^{-\gamma}\dd t+d_i^{-\gamma},\\
 &\le C_{c,C,\gamma}d_i^{-\gamma}.
\end{align}
The last bound uses $\gamma<1$. Multiplication by $r_i\le C$
proves Eq.~\eqref{eq:push5-rank-weight}.
\end{proof}

To apply the lemma, put $D(x)=A-|x|$. The natural gap estimate and
the endpoint count imply
\begin{equation}\label{eq:push5-rank-depth}
 c(1+D(x_j))^{4/3}
 \le \min\{j,N+1-j\}
 \le C(1+D(x_j))^{4/3}.
\end{equation}
The upper bound is precisely the endpoint count estimate. For the
lower bound, the natural upper bound on a source gap $I$ gives
\begin{equation}
 \int_I(1+D(x))^{1/3}\dd x\le C.
\end{equation}
The depth varies by a uniformly bounded amount on $I$, so the
constant is uniform. Sum from a source to either endpoint and use
\begin{equation}
 \int_0^D(1+t)^{1/3}\dd t\asymp(1+D)^{4/3}-1.
\end{equation}
Counting the endpoint atom absorbs the additive constant. Taking
the smaller of the two endpoint ranks proves the lower bound in
Eq.~\eqref{eq:push5-rank-depth}.

A source cofactor list contains one singleton and two copies of
every other source. Terminal contact interlacing places each
coordinate of the terminal list between source indices at a
uniformly bounded distance from the corresponding cofactor index.
The same brackets hold for every coordinatewise interpolation of
these lists. More precisely, coordinate $\ell$ lies between source
indices $\lfloor\ell/2\rfloor-C_0$ and
$\lfloor\ell/2\rfloor+C_0$, clipped to the source range.
The bounded gaps and Eq.~\eqref{eq:push5-rank-depth} therefore give
\begin{equation}\label{eq:push5-interpolated-rank-depth}
 d_\ell\asymp(1+D(s_\ell))^{4/3}
\end{equation}
for every row site on every cofactor comparison path. The constants
are independent of the anchor and the interpolation parameters.
Fixed changes of index do not affect this comparison because
$d_\ell\ge1$.

Let $B_j$ be the sum of a fixed number of neighboring source gaps
that bounds the terminal/source displacement in column $j$.
The upper gap bound and upper endpoint count yield
\begin{equation}\label{eq:push5-B-rank}
 B_j\le C d_j^{-1/4}.
\end{equation}
Indeed, the gaps in this sum have source indices within a fixed
distance of $\lfloor j/2\rfloor$. Their endpoint ranks are
comparable to $d_j$ except for a bounded number of endpoint
indices, where the uniform gap bound suffices.

Proposition~\ref{prop:fisher-row-bound}, the bounds on $V''$, and
$r\to1$ give uniform upper and positive lower bounds for the row
and column sums of $W$. Apply Lemma~\ref{lem:push5-rank-weight}
with $\gamma=1/4$, using
Proposition~\ref{prop:push5-block-tp2} and
Eqs.~\eqref{eq:push5-interpolated-rank-depth} and~\eqref{eq:push5-B-rank}.
We obtain
\begin{equation}\label{eq:push5-all-depth-beta-locality}
 \sum_jW_{ij}B_j\le C d_i^{-1/4}
       \le C(1+D(s_i))^{-1/3}.
\end{equation}
For repeated sites, split each block independently, with one-sided
splits at the endpoints, and then use
Eq.~\eqref{eq:push5-raw-confluent-limit}. The TP2 inequalities and
row and column bounds pass to this limit. The block sizes are
uniformly bounded, so the rank comparisons remain valid. Thus
Eq.~\eqref{eq:push5-all-depth-beta-locality} holds uniformly on the
entire comparison path.

We apply this estimate to the exact cofactor identity from
Appendix~\ref{app:gaussian-geometry}. Let $s^{(i)}$ contain $x_i$
once and every other source twice, and let $z$ contain the $2N-1$
zeros of $h'$ with multiplicity. Eqs.~\eqref{eq:fisher-count-L}
and~\eqref{eq:cofactor-path} imply
\begin{align}
 E_i-E_j&=-2\bigl(L_S(s^{(i)},z)-L_S(s^{(j)},z)\bigr),\\
 |E_i-E_j|&\le 2\int_0^1\!\int_0^1\sum_{k,\ell}
 |s_k^{(i)}-s_k^{(j)}|W_{k\ell}(u,v)B_\ell\dd v\dd u.
\end{align}
Here $W(u,v)$ is evaluated along the path in
Eq.~\eqref{eq:cofactor-path}. Bound the sum over $\ell$ by
Eq.~\eqref{eq:push5-all-depth-beta-locality}. Changing the deleted
duplicate from $x_j$ to $x_i$ moves one coordinate across each
intervening source gap, while all remaining coordinates stay fixed.
The intervals traversed by these moving coordinates partition the
interval between $x_i$ and $x_j$. Changing variables separately in
their path integrals gives
\begin{equation}\label{eq:push5-cost-weighted-Lipschitz}
 |E_i-E_j|\le C\int_{\min(x_i,x_j)}^{\max(x_i,x_j)}
                    (1+D(x))^{-1/3}\dd x.
\end{equation}
Since $D$ is concave on $[-A,A]$, this also implies
\begin{equation}
 |E_i-E_j|\le
 \frac{C|x_i-x_j|}{(1+\min\{D(x_i),D(x_j)\})^{1/3}}.
\end{equation}
The depths at the two ends of a source gap differ by a bounded
amount. Hence the piecewise affine interpolation $E_A$ satisfies
$|E_A'(x)|\le C(1+D(x))^{-1/3}$ almost everywhere. In particular,
its oscillation is bounded on every interval of length
$O(D^{1/3})$ whose depths are comparable to $D$.

The same row estimate proves the second assertion. Hold the Fisher
kernel fixed and apply
Proposition~\ref{prop:fisher-singleton-stationarity} to the cross
determinant with singleton $x_i$. Its derivative in that singleton
is $2a_0x_i$. Replacing the terminal list by the source cofactor
list changes this derivative by the integral of a mixed-Hessian
row against the corresponding coordinate displacements. The
absolute change is bounded by
Eq.~\eqref{eq:push5-all-depth-beta-locality}. In the self determinant,
moving both singleton arguments doubles the one-list derivative.
The Gram determinant for the other sources is independent of the
singleton. The determinant formula for the squared distance
$\rho_i$ therefore yields
\begin{equation}\label{eq:push5-power-function-stationarity}
 \left|(\log\rho_i)'(x_i)-4a_0x_i\right|
       \le C(1+D(x_i))^{-1/3}.
\end{equation}

\section{Proof of Proposition~\ref{prop:push8-phase-norm-native-deficit}}\label{app:hardy-comparison}
\label{sec:push8-conditional-Hardy-upper}
\label{sec:push8-quadratic-log-cost}

The first correction requires a comparison between the logarithmic
interpolation cost and the strip potential generated by the other
mass points. We prove this comparison by constructing two analytic
functions with double zeros at those points. Their values at the
anchor distinguish the derivative interpolation problem from the
value interpolation problem. A Gaussian Fourier cutoff places
them in the Fisher space, and the cost modulus from
Appendix~\ref{app:costs} controls the correction of their interpolation
data. Throughout this appendix the optimizer is fully saturated and
$0\le\lambda A^2\le M$.

\subsection{A reference frequency from the interpolation costs}

Let $E$ denote the piecewise affine interpolation of
$E_i=\log(c_i/\mu_i^2)$, and put $q_0(x)=(c_*D(x))^{1/3}$.
Uniformly at polynomial depth,
\begin{equation}\label{eq:paper-cost-leading-calibration}
 E(x)/q_0(x)^2\longrightarrow1.
\end{equation}
At a mass point, this follows from the cost estimate in
Corollary~\ref{cor:uniform-polynomial-depth} and
Eq.~\eqref{eq:q-natural-masses}, which gives
$|\log\mu_i|=O(\log q_0(x_i))$. The upper gap bound in
Eq.~\eqref{eq:q-natural-gaps} extends the same limit to the
affine interpolation, using the corollary with a slightly
smaller fixed depth exponent near the ends of the region.

For sufficiently large $A$, define the positive function $Q$ in
the polynomial-depth region by
\begin{equation}\label{eq:push8-cost-carrier-inversion}
 Q(x)^2=E(x)+\log D(x).
\end{equation}
Eq.~\eqref{eq:paper-cost-leading-calibration} gives $Q/q_0\to1$.
Consequently $\log D=3\log Q+O(1)$, and the mass estimate at
$a=x_i$ gives $\log\mu_i=-\log Q(a)+O(1)$. Substitution in
Eq.~\eqref{eq:push8-cost-carrier-inversion} yields
\begin{equation}\label{eq:cost-at-reference}
 \log c_i=Q(a)^2-5\log Q(a)+O(1).
\end{equation}
The logarithmic correction in the definition of $Q$ preserves the
variation estimate. Indeed,
Eq.~\eqref{eq:push5-cost-weighted-Lipschitz} bounds $|E'|$ by
$CD^{-1/3}$, and $2QQ'=E'+D'/D$ almost everywhere. Thus
\begin{align}
 Q&\asymp D^{1/3},\label{eq:reference-frequency-size}\\
 |Q'|&\le C Q^{-2}.\label{eq:push8-cost-carrier-independent-modulus}
\end{align}

Fix a mass point $a=x_i$ at polynomial depth, set $q=Q(a)$, and
choose $R=C_*q\log(2+q)$ with $C_*$ sufficiently large and fixed.
Since $D(a)\asymp q^3$ and the depth grows at least as a fixed
positive power of $A$, the condition
$D(a)\ge q(\log A)^2$ in Lemma~\ref{lem:sharp-fisher-strip}
holds for large $A$. The same is true at the nearby nodes below.
For every node $x_j$ with $|x_j-a|\le2R$, write $q_j=Q(x_j)$ and
\begin{equation}
 \psi_j(s)=\Theta_A(x_j+q_js)-\Theta_A(x_j)-q_j^2s.
\end{equation}
Fix a sufficiently large $L_0$. We assume for the next proposition
that a nonnegative number $M_q=o(q^2)$ satisfies
\begin{equation}\label{eq:push8-cost-carrier-Lp-bound}
 \inf_{b\in\R}\|\psi_j-b\|_{L^2(-L_0,L_0)}\le M_q
\end{equation}
at all these nodes. Define, for $H>0$,
\begin{align}
 \mathcal P_i(H)&=4\sum_{j\ne i}G_H(x_i-x_j),\label{eq:strip-node-potential}\\
 \mathcal S_i(H)&=\frac{\pi}{H}\sum_{j\ne i}
          \operatorname{csch}\frac{\pi(x_i-x_j)}{2H}.
          \label{eq:strip-node-force}
\end{align}
The second expression is the logarithmic derivative at $x_i$ of
the product of the squared strip factors associated with the other
nodes.

\begin{proposition}\label{prop:push8-phase-norm-native-deficit}
Under Eq.~\eqref{eq:push8-cost-carrier-Lp-bound},
\begin{equation}\label{eq:push8-phase-norm-cost-error}
 \left|\log c_i+q^2-3\log q-\mathcal P_i(q)\right|
          \le C(1+M_q^2/q^2).
\end{equation}
If $M_q$ is bounded, then
\begin{equation}\label{eq:push8-force-Hardy-calibration}
 |\mathcal S_i(q)|\le C/q.
\end{equation}
\end{proposition}
\begin{proof}
Eq.~\eqref{eq:sharp-fisher-strip} supplies the lower bound on
$\log c_i$. For the upper bound, we construct an approximate
derivative interpolant and correct its values and derivatives at
all nodes. We first bound the norm of this correction. The same
construction for a value interpolant will then prove
Eq.~\eqref{eq:push8-force-Hardy-calibration}.

\subsubsection{Correction of the interpolation data}
Let $v_j$ minimize the Fisher norm subject to value one at $x_j$
and zero value and derivative at every other source, with the
derivative at $x_j$ unconstrained. If $p_j$ is the orthogonal
projection of the value feature at $x_j$ onto the complement of
the other-source features, then $v_j$ is represented by
$p_j/\rho_j(x_j)$. Differentiating the squared projection norm
therefore gives
\begin{equation}\label{eq:value-minimizer-slope}
 v_j'(x_j)=\frac12(\log\rho_j)'(x_j)
       =O((1+D(x_j))^{-1/3}).
\end{equation}
Here Eq.~\eqref{eq:push5-power-function-stationarity} was used,
together with $a_0|x_j|=O(A^{-1})$.

In the cofactor list with a singleton at $x_j$, let $k$ denote
that singleton. In Eq.~\eqref{eq:push5-block-Schur-Hessian},
$A_{kk}=\|v_j\|_{\mathcal H_S}^2$. The entry $R_{kk}$ is the
squared distance of the derivative feature from the span of the
cofactor list, so $R_{kk}=1/c_j$. The upper row bound and its
confluent limit in Proposition~\ref{prop:fisher-row-bound} and
Eq.~\eqref{eq:push5-raw-confluent-limit} give
\begin{equation}
 \|v_j\|_{\mathcal H_S}^2=c_jW_{kk}\le c_j.
\end{equation}
Subtracting $v_j'(x_j)$ times the minimum-norm derivative
interpolant produces a value interpolant with derivative zero at
$x_j$. Its norm is at most $C\sqrt{c_j}$ by
Eq.~\eqref{eq:value-minimizer-slope}. Linear combinations of these
value interpolants and the derivative interpolants correct errors
$e_{j,0},e_{j,1}$ with total norm at most
\begin{equation}\label{eq:push8-correction-norm}
 C\sum_j(|e_{j,0}|+|e_{j,1}|)\sqrt{c_j}.
\end{equation}
For later use, the cost modulus also implies
\begin{equation}\label{eq:push8-relative-actual-cost}
 \sqrt{c_j/c_i}\le Cq\exp(C|x_j-a|^{2/3}).
\end{equation}
Indeed, the integral in Eq.~\eqref{eq:push5-cost-weighted-Lipschitz}
over an interval of length $\ell$ is bounded by $C\ell^{2/3}$,
as follows by integrating the depth weight from the two endpoints.
The remaining mass ratio satisfies $\mu_j/\mu_i\le Cq$.

\subsubsection{Two functions with the required zeros}
Write $D_*=D(a)$, translate the anchor to zero, and retain the
notation for the translated nodes and functions. The translated
kernel is $S(a+s,a+t)$. Eq.~\eqref{eq:gaussian-fisher-embedding}
has the same constant after translation because the ordinary heat
norm is translation invariant. With $P=\mathcal P_i(q)$, define
\begin{align}
 b_j(z)&=\tanh\frac{\pi(z-x_j)}{4q},\\
 B(z)&=\prod_{j\ne i}\left(\frac{b_j(z)}{b_j(0)}\right)^2,\\
 L(z)&=\exp\{1-\cosh(z/(5q))\},\\
 h_{\rm v}(z)&=L(z)B(z),\\
 h_{\rm d}(z)&=(z/q)h_{\rm v}(z).
\end{align}
Both functions are real on the real axis and have double zeros at
every node other than zero. Since $L(0)=1$ and $L'(0)=0$, their
value and derivative at zero are $(1,\mathcal S_i(q))$ and
$(0,1/q)$, respectively. For $|y|\le3q/2$,
\begin{equation}\label{eq:trial-decay}
 |L(x+\ii y)|\le C\exp\{-c\cosh(x/(5q))\}.
\end{equation}

We next control the product $B$. Uniformly for $|x|\le R/2$,
Corollary~\ref{cor:uniform-polynomial-depth} and
Eq.~\eqref{eq:paper-cost-leading-calibration} imply the local weak
convergence
\begin{equation}\label{eq:hardy-leading-count-limit}
 \nu_{q,x}:=q^{-2}\sum_j\delta_{(x_j-x)/q}
       \Longrightarrow \frac1{2\pi}\dd t.
\end{equation}
The uniformity follows because the depths of these centers differ
from $D_*$ by $O(R)=o(D_*)$. The interval count in
Eq.~\eqref{eq:natural-interval-count} also gives
\begin{equation}\label{eq:strip-unit-count}
 N([t,t+1])\le C(q+|t|^{1/3}+1),\qquad t\in\R,
\end{equation}
where $N$ counts translated nodes. Their depths on this interval
are at most $D_*+|t|+1$. Summing over the unit intervals in
$[x+nq,x+(n+1)q]$ consequently gives, for every fixed $C_0$,
\begin{equation}\label{eq:hardy-count-tail-envelope}
 \nu_{q,x}([n,n+1])\le C(1+|n|^{1/3}),\qquad n\in\mathbb Z,
\end{equation}
uniformly for $|x|\le C_0q\log(2+q)$.

Apply Eq.~\eqref{eq:hardy-leading-count-limit} to bounded spatial
and height truncations of $G_1$, and then increase the truncations.
This yields
\begin{equation}
 4\sum_{j\ne i}G_q(x-x_j)\ge2q^2-o(q^2),\qquad |x|\le R/2.
\end{equation}
At $x=0$, Eqs.~\eqref{eq:sharp-fisher-strip}
and~\eqref{eq:cost-at-reference} give the matching upper bound.
Moreover, away from the zeros of $B$,
\begin{equation}
 \log|B(x)|=P/2-2\sum_{j\ne i}G_q(x-x_j).
\end{equation}
Thus
\begin{align}
 P&=2q^2+o(q^2),\label{eq:strip-product-leading}\\
 \sup_{|x|\le R/2}|B(x)|&\le e^{o(q^2)}.\label{eq:strip-product-size}
\end{align}
On the full real line $|B(x)|\le e^{P/2}$. On the two boundary
lines, each unnormalized strip factor has modulus one, so
$|B(x+\ii q)|=|B(x-\ii q)|=e^{P/2}$. Combining these facts with
Eq.~\eqref{eq:trial-decay} gives, for either trial function $h$,
\begin{align}
 \|h\|_2^2&\le e^{o(q^2)},\label{eq:trial-real-boundary}\\
 \|h(\cdot+\ii q)\|_2^2+\|h(\cdot-\ii q)\|_2^2
     &\le Cqe^P.\label{eq:trial-boundaries}
\end{align}
For the first bound, choose $C_*$ large enough that the decay of
$L$ outside $[-R/2,R/2]$ absorbs the global bound on $B$.

\subsubsection{An estimate on horizontal lines}
The Gaussian approximation requires control of the frequencies
carried by the boundary values of $h$. We obtain it from the
logarithmic derivative of $B$. For
$z=qs+\ii(q+v)$, $|v|\le c_0q$ and a fixed $0<c_0<1/4$, put
\begin{equation}
 K_z(t)=\frac{\pi}{q}\operatorname{csch}\frac{\pi(z-t)}{2q}.
\end{equation}
Then $B'(z)/B(z)=\sum_{j\ne i}K_z(x_j)$. Integration against
constant density $q/(2\pi)$ gives $-\ii q$. At $v=0$ this follows
by integrating $-\ii$ times a hyperbolic secant. The integral is
independent of $v$, since its derivative in $v$ is a constant
multiple of the integral of a $t$-derivative. We will prove
\begin{equation}\label{eq:push8-cost-carrier-smooth-boundary}
 \left|\frac{B'(z)}{B(z)}+\ii q\right|
 \le\frac Cq(1+M_q+|s|),\qquad |qs|\le R/2.
\end{equation}

The kernel and its derivative satisfy
\begin{equation}
 |K_z(t)|+q|\partial_tK_z(t)|
       \le Cq^{-1}e^{-c|s-t/q|}.
\end{equation}
Choose a smooth cutoff supported on $|t|\le R$, equal to one on
$|t|\le3R/4$, with derivative bounded by $C/R$. The tails removed
from the sum and constant-density integral are
$O(qe^{-cR/q})=O(q^{-1})$ by
Eq.~\eqref{eq:hardy-count-tail-envelope}, after increasing $C_*$.
The cumulative node count differs from $\Theta_A/(2\pi)$ by a
constant and a uniformly bounded function. Integration by parts
therefore replaces the counting measure by
$\Theta_A'(t)\dd t/(2\pi)$ with error $O(q^{-1})$. Omitting the
anchor has the same error bound.

To replace this phase density by $Q/(2\pi)$, define
\begin{equation}
 \chi(u)=\Theta_A(qu)-\Theta_A(0)-\int_0^{qu}Q(t)\dd t.
\end{equation}
For any interval $[u_0-1,u_0+1]$ meeting $[-R/q,R/q]$, take the
node nearest to $qu_0$. Eq.~\eqref{eq:push8-cost-carrier-Lp-bound}
applies there, and $q_j/q\to1$ uniformly. Replacing the integral
of $Q$ by its linear approximation at that node changes the
function by $O(1)$ on the interval, by
Eq.~\eqref{eq:push8-cost-carrier-independent-modulus}. Hence $\chi$
has $L^2$ distance at most $C(1+M_q)$ from a constant on each such
interval. Constants chosen on intervals with centers one unit
apart differ by at most $C(1+M_q)$, as follows by restricting to
their overlap. Subtracting the constant $b_s$ for the interval
centered at $s$ therefore bounds the remaining $L^2$ norm near
$s+n$ by $C(1+M_q)(1+|n|)$.

Let $\widetilde K_z$ be the kernel multiplied by the cutoff.
Integration by parts and the preceding local bounds give
\begin{equation}
 \frac1{2\pi}\left|\int_\R\widetilde K_z'(t)
          \bigl(\chi(t/q)-b_s\bigr)\dd t\right|
 \le\frac{C(1+M_q)}q\sum_{n\in\mathbb Z}(1+|n|)e^{-c|n|}.
\end{equation}
Only intervals meeting the cutoff are needed in this sum.
Finally, Eq.~\eqref{eq:push8-cost-carrier-independent-modulus}
gives $|Q(qu)-q|\le C|u|/q$ on the same range. Replacing $Q$ by
$q$ in the integral costs at most $C(1+|s|)/q$. These estimates
prove Eq.~\eqref{eq:push8-cost-carrier-smooth-boundary}.

Integrate Eq.~\eqref{eq:push8-cost-carrier-smooth-boundary}
vertically from height $q$ to height $q-v$. The constant term
$-\ii q$ contributes $e^{-qv}$ to the modulus. The decay of $L$
absorbs the additional factors depending on $s$, including the
factor from $h_{\rm d}$. For $|x|>R/2$, summation of the kernel
bound over intervals of length $q$, using
Eq.~\eqref{eq:strip-unit-count}, gives
$|B'/B|\le C(q+|x|^{1/3}+1)$. On this region the decay of $L$
absorbs the possible growth $\exp(Cq^2+Cq|x|^{1/3})$.
Consequently, for both trial functions,
\begin{equation}\label{eq:shifted-line-estimate}
 e^{2qv}\|h(\cdot+\ii(q-v))\|_2^2
 \le Cqe^P\exp\left(C(1+M_q)|v|/q\right),
 \qquad |v|\le c_0q.
\end{equation}

Write $h_y(x)=h(x+\ii y)$. Differentiation in $y$ and integration by
parts in $x$ yield
\begin{equation}
 \partial_y\widehat{h_y}(\xi)=-\xi\widehat{h_y}(\xi).
\end{equation}
Solving this differential equation gives
\begin{equation}\label{eq:line-ode}
 \widehat{h_y}(\xi)=e^{-y\xi}\widehat h(\xi).
\end{equation}
The functions have no poles on the lines used, their products
contain finitely many factors, and $L$ and its derivative decay
faster than every exponential. These facts justify both operations.
The identity
\begin{equation}
 e^{qv}\widehat{h_{q-v}}(\xi)
       =e^{v(\xi+q)}\widehat{h_q}(\xi)
\end{equation}
and Eq.~\eqref{eq:shifted-line-estimate} at $v=\pm c_0q$ give
exponential Fourier moments centered at $-q$ on the upper line.
Reflection, using $h_{-q}=\overline{h_q}$, gives
\begin{equation}\label{eq:paper-carrier-moment}
 \int_\R e^{2c_0q|\xi-q|}|\widehat{h_{-q}}(\xi)|^2\dd\xi
 \le Cqe^{P+C(1+M_q)}.
\end{equation}

\subsubsection{Approximation by a Gaussian convolution}
Choose $0<\epsilon<c_0/4$, put $\xi_0=(1+\epsilon)q$, and fix
$0<v_0<\min(\epsilon,1/8)$. Define the smooth Fourier cutoff
and the approximating function by
\begin{align}
 m(\xi)&=\int_{-\xi_0}^{\xi_0}\phi_{v_0}(\xi-t)\dd t,\\
 \widehat f(\xi)&=m(\xi)\widehat h(\xi).
\end{align}
For $|\xi|>\xi_0$, the Gaussian tail gives
$m(\xi)\le e^{-(|\xi|-\xi_0)^2/(2v_0)}$. Therefore
$\widehat u=e^{\xi^2/2}\widehat f$ belongs to $L^2$ and
$f=\mathsf P_1u$. We claim the sharper estimate
\begin{equation}\label{eq:trial-preimage}
 \|u\|_2^2\le Cq\exp\{P-q^2+C(1+M_q)^2/q^2\}.
\end{equation}

Since $h$ is real, it suffices to integrate over $\xi\ge0$.
Eqs.~\eqref{eq:strip-product-leading} and~\eqref{eq:trial-real-boundary}
give the low-frequency estimate
\begin{equation}
 \int_0^{(1-\epsilon)q}|\widehat u(\xi)|^2\dd\xi
 \le e^{(1-\epsilon)^2q^2+o(q^2)}=o(e^{P-q^2}).
\end{equation}
For the remaining frequencies, Eq.~\eqref{eq:line-ode} gives
\begin{equation}
 |\widehat u(\xi)|^2=e^{-q^2}e^{(\xi-q)^2}m(\xi)^2
                         |\widehat{h_{-q}}(\xi)|^2.
\end{equation}
If $\xi\ge(1+2\epsilon)q$, the Gaussian bound on $m$ implies
$e^{(\xi-q)^2}m(\xi)^2\le1$. In the intervening region put
$w=|\xi-q|\le2\epsilon q$. For
$w\le B_0(1+M_q)/q$, bound $e^{w^2}$ by its maximum and use
Eq.~\eqref{eq:trial-boundaries}. On the rest of this region,
\begin{equation}
 e^{w^2}\le e^{-c_0B_0(1+M_q)}e^{2c_0qw}.
\end{equation}
Choosing the fixed constant $B_0$ sufficiently large allows
Eq.~\eqref{eq:paper-carrier-moment} to absorb the first factor.
This proves Eq.~\eqref{eq:trial-preimage}. The embedding in
Eq.~\eqref{eq:gaussian-fisher-embedding} gives the same upper
bound, up to a constant, for $\|f\|_{\mathcal H_S}^2$.

\subsubsection{Restoring the interpolation data}
Set $e=h-f$. Split $1-m$ into its positive and negative Gaussian
tails. Eq.~\eqref{eq:line-ode} then gives
\begin{equation}
 e=K_+*h_{-q}+K_-*h_q,
\end{equation}
where $K_-(x)=K_+(-x)$ and direct integration yields
\begin{align}
 K_+(x)&=\frac1{2\pi}\int_{\xi_0}^\infty\int_\R
         e^{-(q-\ii x)\xi}\phi_{v_0}(\xi-t)\dd\xi\dd t\notag\\
 &=\frac{\exp\{v_0(q-\ii x)^2/2-\xi_0(q-\ii x)\}}{2\pi(q-\ii x)}.
\end{align}
Since $v_0<\epsilon$, this formula and its derivative imply
\begin{equation}
 |K_+(x)|+|K_+'(x)|
       \le Cq^Ce^{-(1+\epsilon/2)q^2-cx^2}.
\end{equation}
For each fixed $\omega>0$, the boundary modulus of $B$ and
Eq.~\eqref{eq:trial-decay} give
\begin{equation}
 \sup_x e^{\omega|x|^{2/3}}|h_{\pm q}(x)|
       \le e^{P/2+o(q^2)}.
\end{equation}
On $|x|\le q^2$, the weight contributes at most
$e^{\omega q^{4/3}}$. Beyond that interval, the decay of $L$
absorbs it. The weight is submultiplicative, because
$|x+y|^{2/3}\le|x|^{2/3}+|y|^{2/3}$. Its weighted integrals
against $K_\pm$ and $K_\pm'$ are at most
$C_\omega q^Ce^{-(1+\epsilon/2)q^2}$. Convolution and
$P/2=q^2+o(q^2)$ therefore yield
\begin{equation}
 \sup_x e^{\omega|x|^{2/3}}\bigl(|e(x)|+|e'(x)|\bigr)
       \le e^{-cq^2}.
\end{equation}
Choose $\omega$ larger than the growth constant in
Eq.~\eqref{eq:push8-relative-actual-cost}. Summing the resulting
decaying errors with Eq.~\eqref{eq:strip-unit-count}, the
correction norm in Eq.~\eqref{eq:push8-correction-norm} is at most
$e^{-cq^2}\sqrt{c_i}$, after decreasing $c$.

For $h=h_{\rm d}$, the corrected function has value zero and
derivative $1/q$ at the anchor, and double zeros at every other
source. The definition of $c_i$ gives
\begin{equation}
 \sqrt{c_i}/q\le\|f\|_{\mathcal H_S}+e^{-cq^2}\sqrt{c_i}.
\end{equation}
Absorb the last term and apply Eq.~\eqref{eq:trial-preimage}.
The resulting upper bound, together with
Eq.~\eqref{eq:sharp-fisher-strip}, proves
Eq.~\eqref{eq:push8-phase-norm-cost-error}.

When $M_q$ is bounded, apply the construction to $h_{\rm v}$.
Eqs.~\eqref{eq:trial-preimage} and~\eqref{eq:sharp-fisher-strip}
show that the corrected function $f_0$ has norm at most
$C\sqrt{c_i}/q$. Its value and derivative at zero are
$1$ and $\mathcal S_i(q)$. The minimum-norm value interpolant
$v_i$ is orthogonal to every function with zero value at the
anchor and double zeros at all other sources. Hence
$v_i$ is orthogonal to $f_0-v_i$, and
\begin{equation}
 \sqrt{c_i}\,|\mathcal S_i(q)-v_i'(0)|
 \le\|f_0-v_i\|_{\mathcal H_S}
 \le\|f_0\|_{\mathcal H_S}.
\end{equation}
Finally Eq.~\eqref{eq:value-minimizer-slope} gives
$|v_i'(0)|\le C/q$. This proves
Eq.~\eqref{eq:push8-force-Hardy-calibration}.
\end{proof}

\section{Proof of Theorem~\ref{thm:paper-phase-entry}}\label{app:phase}\label{sec:paper-phase-entry}

The cost comparison in Eq.~\eqref{eq:push8-phase-norm-cost-error}
controls the strip potential at the mass points. We first express
this potential as a convolution of the derivative of the polygonal
counting phase, with uniformly bounded quadrature error. A local
inverse estimate and the cost comparison then give a bounded
mean-square phase oscillation. Finally the strip derivative
estimate controls differences between successive node
displacements and gives the required phase regularity. We retain
the fully saturated setting and the fixed bound
$0\le\lambda A^2\le M$.

\subsection{The logarithmic potential in the physical coordinate}

Let $G_1$ be the kernel in Eq.~\eqref{eq:strip-log-kernel} and set
$G=2G_1/\pi$, so $\int_\R G=2$. For $q\ge1$, put $h=q^{-2}$.
Consider an increasing doubly infinite mesh with $s_0=0$ and
\begin{equation}\label{eq:physical-mesh}
 ch\le h_j:=s_{j+1}-s_j\le Ch.
\end{equation}
Assume the mesh has spacing $2\pi h$ outside a finite interval.
Define $\psi$ by affine interpolation of the nodal values
\begin{equation}\label{eq:physical-phase}
 \psi(s_j)=2\pi j-q^2s_j.
\end{equation}
The function $\psi$ is constant on each exterior half-line, and
$|\psi'|\le Cq^2$ almost everywhere. Since $G$ has a logarithmic
singularity at zero and exponential decay at infinity,
\begin{equation}\label{eq:physical-transform}
 (\mathsf T\psi)(s)=\int_\R G(s-t)\psi'(t)\dd t
\end{equation}
is absolutely convergent for every $s$.

\begin{lemma}\label{lem:physical-log-quadrature}
Set $P_i=4\sum_{j\ne i}G_1(s_i-s_j)$. Uniformly over meshes
satisfying Eq.~\eqref{eq:physical-mesh},
\begin{equation}\label{eq:physical-log-quadrature}
 P_i=2q^2-8\log q+(\mathsf T\psi)(s_i)+O(1).
\end{equation}
\end{lemma}
\begin{proof}
On each cell $(s_j,s_{j+1})$, define $\rho_h=h_j^{-1}$.
Then $2\pi\rho_h=q^2+\psi'$. On a cell not adjacent to $s_i$,
the difference between the average of the two endpoint values of
$G_1(s_i-t)$ and its mean integral is bounded by
$Ch_j^2\sup|G_1''(s_i-t)|$. Since
$|G_1''(u)|\le C|u|^{-2}$ and all cell lengths are comparable to
$h$, the sum of these errors is at most
$C\sum_{r\ge1}r^{-2}$.

The two adjacent cells account for the omitted singular sample at
$s_i$. For either of their lengths $h_k$, where $k=i-1$ or $i$,
the contribution to the difference is
\begin{equation}
 \frac12G_1(h_k)-\frac1{h_k}\int_0^{h_k}G_1(t)\dd t
       =\frac12\log h_k+O(1).
\end{equation}
This follows from
$G_1(t)=-\log t+\log(4/\pi)+O(t^2)$ near zero. As $h_k\asymp h$,
summing the cell contributions and multiplying by four yields
\begin{equation}\label{eq:physical-renormalized-cell-sum}
 P_i=4\int_\R G_1(s_i-t)\rho_h(t)\dd t+4\log h+O(1).
\end{equation}
All sums and integrals converge by exponential decay. Substitution
of $2\pi\rho_h=q^2+\psi'$ gives
\begin{equation}
 4\int_\R G_1(s-t)\rho_h(t)\dd t
        =2q^2+(\mathsf T\psi)(s),
\end{equation}
using $\int_\R G_1=\pi$. Combining this identity with
Eq.~\eqref{eq:physical-renormalized-cell-sum} and
$4\log h=-8\log q$ proves the assertion.
\end{proof}

\subsection{A local mean-square estimate for the phase}

The potential determines the phase only up to an additive
constant. The following estimate recovers precisely that part of
the phase from the sampled potential. Its analytic input is the
Fourier decay of $G$.

\begin{lemma}\label{lem:physical-local-inverse}
For a mesh satisfying Eq.~\eqref{eq:physical-mesh}, choose
$\omega(s)=e^{-\gamma|s|}$ with $\gamma>0$ sufficiently small.
For every fixed $L>0$,
\begin{equation}\label{eq:physical-local-inverse}
 \inf_b\|\psi-b\|_{L^2(-L,L)}
 \le C_L\left(1+
    \left[h\sum_j\omega(s_j)^2|P_j-2q^2+8\log q|^2\right]^{1/2}\right).
\end{equation}
\end{lemma}
\begin{proof}
With $\kappa=\frac\pi2$, expansion of the logarithm in
$G=2G_1/\pi$ gives
\begin{equation}
 G(s)=\frac4\pi\sum_{m\ge0}
        \frac{e^{-(2m+1)\kappa|s|}}{2m+1}.
\end{equation}
The series converges in $L^1$, so termwise Fourier transformation
is justified and yields
\begin{equation}
 \widehat G(\xi)=\frac{8\kappa}{\pi}
      \sum_{m\ge0}\frac1{(2m+1)^2\kappa^2+\xi^2}
      \asymp(1+|\xi|)^{-1}.
\end{equation}
For the upper bound, split the sum at $m$ of order $1+|\xi|$.
For the lower bound, retain the first $\lfloor1+|\xi|\rfloor$
terms. Plancherel's identity therefore gives
\begin{align}
 \|v\|_2&\le C\|G*(v+v')\|_2,
       \qquad v\in H^1(\R),\label{eq:phase-L2-low}\\
 \|(G*f)'\|_2&\le C\|f\|_2,
       \qquad f\in L^2(\R).
       \label{eq:phase-L2-high}
\end{align}

To localize the first estimate, set $f=\omega\psi'$ and define
\begin{equation}
 v(s)=\int_{-\infty}^s e^{t-s}f(t)\dd t.
\end{equation}
Then $v\in H^1(\R)$ and $v+v'=f$. Write
\begin{align}
 U(s)&=\omega(s)(\mathsf T\psi)(s)
       =(G*f)(s)+\int_\R B(s,t)f(t)\dd t,\\
 B(s,t)&=G(s-t)\left(\frac{\omega(s)}{\omega(t)}-1\right).
\end{align}
The kernel $B$ extends continuously by zero at $s=t$. Its
absolute value and the absolute values of its first derivatives
are bounded almost everywhere by a constant multiple of the following
function of $y=s-t$:
\begin{equation}
 \gamma e^{\gamma|y|}
       \bigl((1+|y|)G(y)+|yG'(y)|\bigr).
\end{equation}
This majorant has integral $O(\gamma)$ for sufficiently small
$\gamma$. Its behavior near zero follows from the logarithmic
singularity of $G$, and its tail is integrable by exponential
decay. In the integral involving $B$, substitute $f=v+v'$ and
integrate by parts in $t$. The resulting operator has norm at
most $C\gamma$ on $v$. Alternatively, differentiating the original
integral in $s$ bounds its derivative by $C\gamma\|f\|_2$.
Eqs.~\eqref{eq:phase-L2-low} and~\eqref{eq:phase-L2-high}, after
absorption of $C\gamma\|v\|_2$, give
\begin{align}
 \|v\|_2&\le C\|U\|_2,\\
 \|U'\|_2&\le C\|f\|_2\le C/h.
\end{align}
For the last inequality, use $|\psi'|\le C/h$ and
$\omega\in L^2(\R)$.

On $[-L,L]$, the derivative of $\psi-v/\omega$ is
$(1+\omega'/\omega)v/\omega$. Integrating this identity from
zero and subtracting the resulting constant bounds
$\inf_b\|\psi-b\|_{L^2(-L,L)}$ by $C_L\|v\|_2$.
It remains to estimate $U$ from its sampled values. On each cell,
write $U$ as its left endpoint value plus the integral of $U'$.
Cauchy--Schwarz and Eq.~\eqref{eq:physical-mesh} give
\begin{equation}
 \|U\|_2^2\le Ch\sum_j|U(s_j)|^2+Ch^2\|U'\|_2^2.
\end{equation}
The derivative term is bounded. By
Eq.~\eqref{eq:physical-log-quadrature}, each sample differs from
$\omega(s_j)(P_j-2q^2+8\log q)$ by $O(\omega(s_j))$, and
$h\sum_j\omega(s_j)^2$ is uniformly bounded. This proves
Eq.~\eqref{eq:physical-local-inverse}.
\end{proof}

\subsection{The phase bound from the interpolation costs}

\begin{theorem}[Mean-square phase oscillation]
\label{thm:paper-Lp-phase-entry}
Fix $\epsilon>0$ and $L>0$. For every mass point $a$ of a fully
saturated optimizer with $D(a)\ge2A^\epsilon$, put $q=Q(a)$. Then
\begin{equation}
 \inf_b\|\Theta_A(a+qs)-\Theta_A(a)-q^2s-b\|_{L^2(-L,L)}
 \le C_{L,\epsilon}.
\end{equation}
\end{theorem}
\begin{proof}
Enlarge $L$ if needed so that $L\ge L_0$ from
Eq.~\eqref{eq:push8-cost-carrier-Lp-bound}, and denote the
left-hand side by $M(a)$. The leading counting law first gives
the weaker uniform estimate
\begin{equation}\label{eq:phase-subquadratic}
 M(a)=o(q^2),\qquad D(a)\ge A^{\epsilon/2}.
\end{equation}
Indeed, the $L^1$ frequency convergence in
Corollary~\ref{cor:uniform-polynomial-depth} and the calibration
in Eq.~\eqref{eq:paper-cost-leading-calibration} give
\begin{equation}
 \int_{-L}^L
 \left|\frac{q_A(a+qs)}q-1\right|\dd s=o(1)
\end{equation}
uniformly at the stated depths. Integrating the derivative of
$\Theta_A(a+qs)-\Theta_A(a)-q^2s$ from $s=0$ therefore yields
\begin{equation}
 M(a)\le\sqrt{2L}\,q^2
     \int_{-L}^L\left|\frac{q_A(a+qs)}q-1\right|\dd s
 =o(q^2).
\end{equation}

For a center with $D(a)\ge A^\epsilon$, set
$R=C_0\log(2+q)$ and let $M_*$ be the maximum of $M(y)$ over
mass points with $|y-a|\le C_1qR$. Choose the fixed constants
$C_0,C_1$ large enough to contain all windows used below.
Their depths are comparable to $D(a)$ because $qR=o(D(a))$.
In particular, Eq.~\eqref{eq:phase-subquadratic} gives
$M_*=o(q^2)$ uniformly. Label nodes relative to $x_0=a$, and
write $s_i=(x_i-a)/q$ and $Q_i=Q(x_i)$. The modulus in
Eq.~\eqref{eq:push8-cost-carrier-independent-modulus} implies
\begin{equation}
 q|Q_i-q|\le C|s_i|,\qquad |s_i|\le R.
\end{equation}

At each of these nodes, apply
Proposition~\ref{prop:push8-phase-norm-native-deficit} with height
$Q_i$. The choice of $C_1$ includes all centers required by
Eq.~\eqref{eq:push8-cost-carrier-Lp-bound}. Combining
Eqs.~\eqref{eq:cost-at-reference} and~\eqref{eq:push8-phase-norm-cost-error}
gives
\begin{equation}
 4\sum_{j\ne i}G_{Q_i}(x_i-x_j)
  =2Q_i^2-8\log Q_i+O(1+M_*^2/q^2).
\end{equation}
We may replace the height $Q_i$ by $q$ with error $O(|s_i|)$.
To see this, for $t$ between these heights,
\begin{equation}
 |\partial_tG_t(y)|\le\frac Cq e^{-c|y|/q},\qquad y\ne0.
\end{equation}
Eq.~\eqref{eq:hardy-count-tail-envelope} bounds the sum of these
derivatives over the other nodes by $Cq$. Multiplication by
$|Q_i-q|\le C|s_i|/q$ proves the claimed error.

Keep the mesh on $|s|\le2R$ and extend it beyond the outermost
retained nodes with spacing $2\pi h$, where $h=q^{-2}$.
Eq.~\eqref{eq:q-natural-gaps} gives the mesh bounds in
Eq.~\eqref{eq:physical-mesh}. For $|s_i|\le R$, the extension
changes the potential by $O(q^2e^{-cR})=o(1)$, using exponential
decay and Eq.~\eqref{eq:hardy-count-tail-envelope}. Since
$G_q(x_i-x_j)=G_1(s_i-s_j)$ and
$|Q_i^2-q^2|\le C|s_i|$, subtracting $2q^2-8\log q$ gives
\begin{equation}
 |P_i-2q^2+8\log q|\le C(1+|s_i|+M_*^2/q^2),
 \qquad |s_i|\le R.
\end{equation}
For the remaining nodes, Eq.~\eqref{eq:physical-log-quadrature}
and $|\psi'|\le Cq^2$ give the bound $Cq^2$. Their contribution
to the weighted sample norm is at most
\begin{equation}
 h\sum_{|s_i|>R}\omega(s_i)^2|P_i-2q^2+8\log q|^2
       \le Cq^4e^{-2\gamma R}.
\end{equation}
This is bounded when $C_0>2/\gamma$. On the central nodes, the
exponential weight absorbs $1+|s_i|$. Thus
Eq.~\eqref{eq:physical-local-inverse} yields
\begin{equation}
 M(a)\le C(1+M_*^2/q^2)\le C+\tfrac12M_*
\end{equation}
uniformly for large $A$. The last inequality uses
$M_*/q^2\to0$.

Starting from $D(a)\ge2A^\epsilon$, iterate this estimate
$\lceil2\log_2A\rceil$ times. Every new center lies within
$O(q\log A)$ of the previous one. All reference frequencies
within distance $D(a)/2$ are comparable to $q$, so the total
possible displacement is $O(q\log^2A)=o(D(a))$. Consequently
every center in the iteration has depth at least $A^\epsilon$.
The constant terms form a bounded geometric sum. By
Eq.~\eqref{eq:phase-subquadratic} and $q\le CA^{1/3}$, the final
term is bounded by $CA^{-2}A^{2/3}$ and tends to zero. This
proves the theorem.
\end{proof}

\subsection{The derivative of the counting phase}

The mean-square estimate controls the node displacements from a
uniform grid after a common translation. We next control their
successive differences. Eq.~\eqref{eq:strip-node-force} supplies
a small force at each node. After subtracting the contribution of
the distant uniform grid, its singular part is a finite sum of
reciprocal distances. Squaring this sum produces pair terms and
terms with three distinct indices. The latter combine into smooth
divided differences, leaving the pair terms to control neighboring
displacements.

\begin{theorem}[Uniform local phase regularity]\label{thm:paper-phase-entry}
Fix $\epsilon,L>0$. Let $a$ be a mass point of a fully saturated
optimizer with $D(a)\ge3A^\epsilon$, and put $q=Q(a)$. Then
\begin{equation}
 \psi_a(s)=\Theta_A(a+qs)-\Theta_A(a)-q^2s
\end{equation}
satisfies
\begin{equation}\label{eq:paper-phase-entry-regularity}
 \|\psi_a\|_{C^0[-L,L]}+\|\psi_a'\|_{L^2(-L,L)}\le C_{L,\epsilon}.
\end{equation}
The estimate remains valid when the corresponding physical
interval contains the origin.
\end{theorem}
\begin{proof}
Label the nodes relative to $x_0=a$, set $n=q^2$, and write
$s_i=(x_i-a)/q$. On $|s_i|\le R\log q$, with $R$ fixed and
sufficiently large, Eq.~\eqref{eq:q-natural-gaps} makes the
rescaled gaps comparable to $1/n$. Also,
Eq.~\eqref{eq:push8-cost-carrier-independent-modulus} gives
$q|Q(x_i)-q|\le C|s_i|$. The enlarged intervals used below
have depth at least $2A^\epsilon$.

\subsubsection{Displacements and the strip estimate}
Choose $b_0$ to minimize $\|\psi_a-b_0\|_{L^2(-2,2)}$,
and set $z_i=b_0-\psi_a(s_i)$. The shifted nodal coordinates are
\begin{equation}
 y_i=q(x_i-a)+b_0=2\pi i+z_i.
\end{equation}
We first establish the block estimate
\begin{equation}\label{eq:phase-block}
 \sum_{k\le s_i<k+1}|z_i|^2\le Cn(1+|k|)^4,
 \qquad |k|\le R\log q.
\end{equation}
Let $b=a+qs_b$ be the node nearest to $a+qk$, and put $Q_b=Q(b)$.
The definitions of the two phases give the exact identity
\begin{equation}
 \psi_a(s)=\psi_b\!\left(\frac q{Q_b}(s-s_b)\right)
      +\psi_a(s_b)+q(Q_b-q)(s-s_b).
\end{equation}
On $[k-1,k+2]$, the rescaled argument stays in a fixed interval
and the last term is $O(1+|k|)$. Since $q/Q_b=1+o(1)$,
Theorem~\ref{thm:paper-Lp-phase-entry} bounds the $L^2$ distance
of $\psi_a$ from a constant on this interval by $C(1+|k|)$.
The constants on consecutive intervals differ by the same bound,
using their overlap. Summation from the interval at zero bounds
the $L^2$ distance from $b_0$ by $C(1+|k|)^2$.
For an affine function on a cell of length $l$, its squared value
at either endpoint is at most $4/l$ times its squared $L^2$ norm.
Apply this inequality on the neighboring cells and use
$l\asymp1/n$ to obtain Eq.~\eqref{eq:phase-block}.

Define the rescaled strip kernel
\begin{equation}
 K(v)=\frac{2\pi}{n}\operatorname{csch}\frac{\pi v}{2n}.
\end{equation}
For each fixed $C_0$, we claim
\begin{equation}\label{eq:phase-force-full}
 \left|\sum_{j\ne i}K(y_i-y_j)\right|\le C/n,
 \qquad |i|\le C_0n.
\end{equation}
The sum is $2\mathcal S_i(q)/q$. The gap bounds make $|s_i|$
bounded for these indices, so $|Q_i-q|\le C/q$, where
$Q_i=Q(x_i)$. Theorem~\ref{thm:paper-Lp-phase-entry} bounds the
phase norms required at $x_i$, and
Eq.~\eqref{eq:push8-force-Hardy-calibration} gives
$|\mathcal S_i(Q_i)|\le C/q$. To compare heights, put
$z=\pi u/(2H)$. For $H$ between $Q_i$ and $q$,
\begin{equation}
 \left|\partial_H\left(\frac\pi H\operatorname{csch}z\right)\right|
 =\frac\pi{H^2}|\operatorname{csch}z\,(z\coth z-1)|
 \le Cq^{-2}e^{-c|u|/q},\qquad u\ne0.
\end{equation}
The factor $z\coth z-1=O(z^2)$ removes the apparent singularity
at zero. Summing the derivative bound with
Eq.~\eqref{eq:hardy-count-tail-envelope} gives $C$, so the change
in $\mathcal S_i$ is at most $C/q$. This proves
Eq.~\eqref{eq:phase-force-full}.

\subsubsection{Reduction to a finite sum of reciprocal distances}
Choose $J=\lceil C_0n\rceil$, where $C_0$ is large enough that
every cell meeting $[-L,L]$ has both indices in $[-J/16,J/16]$.
Unless stated otherwise, all sums in the rest of the proof use
indices between $-J$ and $J$. Put
\begin{equation}
 P_i(y)=\sum_{j\ne i}\frac1{y_i-y_j}.
\end{equation}
For $|v|\le5\pi J/4$, define
\begin{equation}
 d_J(v)=\sum_{j>J}\left(\frac1{2\pi j-v}-\frac1{2\pi j+v}\right).
\end{equation}
Multiply this series by a smooth cutoff in $v/J$ that equals one
on this interval and vanishes for $|v|\ge3\pi J/2$. The resulting
smooth extension satisfies
$\|d_J^{(r)}\|_\infty\le C_rn^{-r}$ for $0\le r\le3$,
by termwise differentiation. For the uniform grid $y_i^0=2\pi i$,
cancellation of the full reciprocal sum gives
$P_i(y^0)=d_J(y_i^0)$ for $|i|\le J/2$. We will show
\begin{equation}\label{eq:phase-force-square}
 \sum_{|i|\le J/2}|P_i(y)-d_J(y_i)|^2\le C/n.
\end{equation}

Fix $|i|\le J/2$ and subtract the full uniform-grid sum of $K$
from Eq.~\eqref{eq:phase-force-full}. That uniform sum is zero
by oddness. For $|j|\le J$, the derivative of $K(v)-4/v$ is
$O(n^{-2})$ on the relevant range. This follows by removing the
singularity at zero and using $J=O(n)$. Also,
Eq.~\eqref{eq:phase-block} gives $\sum_{|j|\le J}|z_j|\le Cn$.
The error made by replacing these kernel differences with the
corresponding reciprocal differences is therefore at most
$C(1+|z_i|)/n$.

For $|j|>J$ and $|s_j|\le R\log q$, the two arguments
$y_i-y_j$ and $2\pi(i-j)$ have the same sign and magnitude at
least $c|j|$. The derivative of $K$ between them is bounded by
$Cn^{-2}e^{-c|j|/n}$. Since $|j|/n\asymp|s_j|$, summing over
the unit blocks in Eq.~\eqref{eq:phase-block} gives another
error bounded by $C(1+|z_i|)/n$.
The actual nodes beyond this range contribute at most
\begin{equation}
 C\sum_{k\ge R\log q-O(1)}(1+k^{1/3})e^{-ck},
\end{equation}
by Eq.~\eqref{eq:hardy-count-tail-envelope}. The upper mesh bound
up to the cutoff places the omitted uniform indices at
$|j|\ge cnR\log q$. Their contribution is bounded by
$Ce^{-c'R\log q}$ after summing the geometric tail of $K$.
Both tails are $O(n^{-1})$ for sufficiently large $R$.
Finally $|d_J(y_i)-d_J(y_i^0)|\le C|z_i|/n$. Together these
estimates yield
\begin{equation}
 |4P_i(y)-4d_J(y_i)|\le C(1+|z_i|)/n,
 \qquad |i|\le J/2.
\end{equation}
Squaring, summing, and using Eq.~\eqref{eq:phase-block} proves
Eq.~\eqref{eq:phase-force-square}.

\subsubsection{Cancellation of the terms with three indices}
Choose a smooth function $\varphi$ equal to one on
$[-\pi/4,\pi/4]$ and zero outside $[-\pi/2,\pi/2]$, and put
$\chi(v)=\varphi(v/J)^2$. For $0\le t\le1$, set
$Y_i=y_i^0+tz_i$ and
\begin{equation}
 S(t)=\sum_i\chi(Y_i)\bigl(P_i(Y)-d_J(Y_i)\bigr)^2.
\end{equation}
Every gap of $Y$ is bounded above and below by positive constants,
because it is a convex combination of the actual and uniform
gaps. Eq.~\eqref{eq:phase-block} also gives
$\max_{|i|\le J}|z_i|\le C\sqrt n$. For large $n$, the weight
therefore vanishes when $|i|>J/2$ and equals one when
$|i|\le J/16$. The uniform-grid identity and
Eq.~\eqref{eq:phase-force-square} imply
$S(0)=S'(0)=0$ and $S(1)\le C/n$.

For a smooth function $f$, write
$f[u,v]=(f(u)-f(v))/(u-v)$ and
$f[u,v,w]=(f[u,v]-f[v,w])/(u-w)$.
Expanding the square in $S$ and grouping each unordered pair
and triple gives the exact identity
\begin{align}
 S(t)&=\sum_{i\ne j}\frac{\chi(Y_i)}{(Y_i-Y_j)^2}
       +2\sum_{i<j<k}\chi[Y_i,Y_j,Y_k]\notag\\
 &\quad-2\sum_{i<j}(\chi d_J)[Y_i,Y_j]
       +\sum_i(\chi d_J^2)(Y_i).
 \label{eq:phase-square-expansion}
\end{align}
For each triple, the coefficient of $\chi(Y_i)$ in its divided
difference is $1/((Y_i-Y_j)(Y_i-Y_k))$. This is the cancellation
that removes the apparent singularities from the triple term.

The second derivative in $t$ of each of the last three sums in
Eq.~\eqref{eq:phase-square-expansion} is bounded in absolute value
by $Cn^{-2}\sum_i z_i^2$. Indeed, the integral formulas
\begin{align}
 f[u,v]&=\int_0^1f'((1-r)u+rv)\dd r,\\
 f[u,v,w]&=\int_0^1\int_0^{1-r}
      f''((1-r-s)u+rv+sw)\dd s\dd r
\end{align}
bound the second derivatives in the arguments by $Cn^{-3}$
for the pair term and $Cn^{-4}$ for the triple term. Each index
occurs in $O(n)$ pairs and $O(n^2)$ triples. The last sum is
bounded using $\|(\chi d_J^2)''\|_\infty\le Cn^{-2}$.

For a summand in the first term, put $v=Y_i-Y_j$ and
$w=z_i-z_j$. The cutoff satisfies
$|\chi'|^2\le C\chi/n^2$ and $|\chi''|\le C/n^2$. Hence
\begin{align}
 \frac{\dd^2}{\dd t^2}\frac{\chi(Y_i)}{v^2}
 &=\frac{6\chi(Y_i)w^2}{v^4}
    -\frac{4\chi'(Y_i)z_iw}{v^3}
    +\frac{\chi''(Y_i)z_i^2}{v^2}\\
 &\ge\frac{3\chi(Y_i)w^2}{v^4}
       -\frac{Cz_i^2}{n^2|i-j|^2}.
\end{align}
Sum this inequality, retain the neighboring pairs in the central
interval, and use $\sum_i z_i^2\le Cn$. The estimates for the
remaining three terms then give
\begin{equation}
 S''(t)\ge c\sum_{|i|\le J/16}|z_{i+1}-z_i|^2-C/n.
\end{equation}
Integration against $1-t$, together with
$S(0)=S'(0)=0$ and $S(1)\le C/n$, yields
\begin{equation}
 \sum_{|i|\le J/16}|z_{i+1}-z_i|^2\le C/n.
\end{equation}
On each cell, $\psi_a$ has increment $z_i-z_{i+1}$ and the cell
length is at least $c/n$. Since the cells meeting $[-L,L]$ lie
in the central index range,
\begin{equation}
 \int_{-L}^L|\psi_a'(s)|^2\dd s
 \le Cn\sum_{|i|\le J/16}|z_{i+1}-z_i|^2\le C_L.
\end{equation}
Finally $\psi_a(0)=0$, so Cauchy--Schwarz bounds its supremum on
$[-L,L]$ by its derivative norm. This proves
Eq.~\eqref{eq:paper-phase-entry-regularity}.
\end{proof}

\section{The Initial and Terminal Boundary Conditions}\label{app:boundary}
\label{sec:phase-boundaries}

The two time boundaries encode the same mass point mesh in different
forms. At time zero, the spatial derivative of the heat field is the
derivative of an atomic measure. At time two, both the primitive $h$
and its derivative vanish at every interior mass point. We construct
one projection that turns these conditions into boundary estimates
for a complex field. The estimates retain the cancellation needed
after division by the small parameter in the spacing equation.

Throughout Appendices~\ref{app:boundary}--\ref{app:heat-correction},
assume full saturation and $0\le\eta=\lambda A^2\le M$. Fix a mass
point $x_0$ with $D(x_0)=A-|x_0|\ge A^\varepsilon$, where
$\varepsilon>0$ is fixed, and set $q=Q(x_0)$ as in
Eq.~\eqref{eq:push8-cost-carrier-inversion}. Then
$q^3\sim c_*D(x_0)$, and $A$ is bounded by a fixed power of $q$.
Introduce the variables
\begin{align}
 s&=\frac{x-x_0}{q},\\
 \kappa&=q^2,\\
 \delta&=q^{-2}.
\end{align}
Theorem~\ref{thm:paper-phase-entry}, applied with a smaller depth
exponent, gives a uniform local $H^1$ bound for
\begin{equation}\label{eq:boundary-phase}
 \psi(s)=\Theta_A(x_0+qs)-\Theta_A(x_0)-q^2s.
\end{equation}
All local estimates below are taken on a fixed interval contained
in a larger fixed interval, so that localization does not affect
the ends. If $x_1=x_0+qs_1$ is another mass point with
$|s_1|\le C\log q$, Eq.~\eqref{eq:push8-cost-carrier-independent-modulus}
gives
\begin{equation}\label{eq:local-frequency-change}
 |Q(x_1)^2-q^2|\le C(1+|s_1|).
\end{equation}
The fixed constant specifying a logarithmic interval may be enlarged
when needed. A sequence of reference points will be called admissible
if $x_0/q\to+\infty$. Every fixed interval in its $s$ coordinate
then lies on the positive side for all sufficiently large $A$.

\subsection{A common projection for both boundaries}
\label{subsec:weighted-phase-stability}
Let $u$ be the derivative field in
Eq.~\eqref{eq:main-two-stage-derivative}. Remove its Gaussian
attenuation and its oscillation at frequency $q$ by defining
\begin{equation}\label{eq:push8-exact-scalar-U}
 U(s,t)=\frac{e^{t\kappa/2-\ii \kappa s}}{\ii q}
                      u(t,x_0+qs).
\end{equation}
With
\begin{equation}
 \mathsf L_\delta=\partial_t-\ii \partial_s
                                      -\tfrac\delta2\partial_s^2,
\end{equation}
the first-stage equation becomes
\begin{equation}\label{eq:push8-exact-U-drift}
 \mathsf L_\delta U
  =-2\ii a(t)q(x_0+qs)U
    -2a(t)(x_0/q+s)U_s-2a(t)U.
\end{equation}
On the second stage, $\mathsf L_\delta U=0$.

Choose a real even smooth function $m$, supported in
$(-h_*,h_*)$ for some $0<h_*<1/4$, that equals one near zero. Set
\begin{align}
 M_1(\xi)&=(1-\xi)m(\xi),\\
 \widehat J(\xi)&=(1+\xi)M_1(\xi)=(1-\xi^2)m(\xi).
                 \label{eq:terminal-test-kernel}
\end{align}
Differentiation of a modulated function produces the factor
$1+\xi$. The additional factor $1-\xi$ makes $J$ real and even,
with integral one. For any kernel $K$, use the scaling
$K_\delta(s)=\delta^{-1}K(s/\delta)$. Choose a smooth cutoff $p$
equal to one on $|s|\le C\log q/2$ and supported in
$|s|\le C\log q$, with uniformly bounded derivatives. Write
$\mathsf D_s=-\ii\partial_s$ and define
\begin{equation}\label{eq:retained-field}
 w_\delta=M_1(\delta\mathsf D_s)(pU).
\end{equation}
The commutator identity
$[M_1(\delta\mathsf D_s),s]=-\ii \delta M_1'(\delta\mathsf D_s)$
gives the exact first-stage equation
\begin{equation}\label{eq:push8-exact-scalar-projection}
\begin{aligned}
 \mathsf L_\delta w_\delta
 ={}&-2\ii a(t)q(x_0+qs)w_\delta
   -2a(t)(x_0/q+s)\partial_sw_\delta-2a(t)w_\delta\\
 &-2a(t)M_1'(\delta\mathsf D_s)(1+\delta \mathsf D_s)(pU)
   +R_\delta .
\end{aligned}
\end{equation}
Here $R_\delta$ consists of terms containing derivatives of $p$.
On the second stage it is the only term on the right. The estimates
$q^3=O(A)$ and $\lambda A^2\le M$ imply
\begin{subequations}\label{eq:small-drift}
\begin{align}
 B_A:=\lambda x_0q^3&=O(1),\\
 \lambda&=O(\delta^3),\\
 \lambda x_0q&=\delta B_A.
\end{align}
\end{subequations}
Thus the first term on the right of
Eq.~\eqref{eq:push8-exact-scalar-projection} contributes to the
spacing equation at order $\delta$.

Write $[V]_1=V(\cdot,1+)-V(\cdot,1-)$ for the difference of the
two traces of a field $V$. Eq.~\eqref{eq:main-logarithmic-join}
and linearity give
\begin{align}
 [U]_1&=\bigl(\mathcal F(x_0+qs)^{-1}-1\bigr)U(s,1-),\\
 [w_\delta]_1&=M_1(\delta\mathsf D_s)\bigl(p[U]_1\bigr).
                 \label{eq:projected-join}
\end{align}
The reciprocal density therefore multiplies $U$ before the
projection is applied.

To relate the projected field to the zero count, introduce a field
that records both $u$ and its derivative:
\begin{equation}\label{eq:heat-auxiliary-definition}
 W(s,t)=\frac{u(t,x_0+qs)-\ii \partial_xu(t,x_0+qs)/q}{2\ii q}
                  e^{tq^2/2-\ii q^2s}.
\end{equation}
The reality of $u$ and direct differentiation yield
\begin{align}
 W&=(1+\tfrac\delta2\mathsf D_s)U,
       \label{eq:push8-exact-auxiliary-filter}\\
 U&=-e^{-2\ii \kappa s}\overline U.
\end{align}
Consequently,
\begin{align}
 U&=W-e^{-2\ii \kappa s}\overline W,\label{eq:heat-real-two-bands}\\
 \delta\mathsf D_sU&=2(W-U).
\end{align}
In particular, $|U|+|\delta\partial_sU|\le C|W|$.

\subsection{Localization of smooth projections}
\label{subsec:phase-projection-locality}
The following lemma makes precise the effect of spatial cutoffs.
Its second assertion also permits multiplication by smooth functions
without introducing frequencies outside a slightly wider band.

\begin{lemma}\label{lem:phase-projection-locality}
Let $m_0$ and $m_+$ be smooth compactly supported symbols, with
$m_+=1$ on a neighborhood of $\supp m_0$. Suppose $V_\delta$ is a
sum of finitely many derivatives of measures of uniformly bounded
order, and their total variations on the localization interval are
bounded by a fixed power of $\delta^{-1}$. If two smooth cutoffs
with uniformly bounded derivatives agree on a fixed neighborhood
of $I$, the corresponding fields
$m_0(\delta\mathsf D_s)(pV_\delta)$ differ on $I$ by
$O_N(\delta^N)$ in every fixed $C^j$ norm, for every $N$.

Moreover, if $v_\delta=m_0(\delta\mathsf D_s)(pV_\delta)$ and $a$
is smooth, has fixed compact support and has uniformly bounded
derivatives, then
\begin{equation}
 (1-m_+(\delta\mathsf D_s))(av_\delta)=O_N(\delta^N)
\end{equation}
in $L^2$ and in supremum norm, including after any fixed number
of derivatives.
\end{lemma}
\begin{proof}
Integration by parts in the inverse Fourier transform of $m_0$
gives, for every $j,L$,
\begin{equation}
 |\partial_s^j K_\delta(s)|\le C_{j,L}\delta^{-j-1}
                                      (1+|s|/\delta)^{-L}.
\end{equation}
The support of the difference of the two cutoffs has a fixed
positive distance from $I$. Transfer the distributional derivatives
of $V_\delta$ to the kernel and cutoffs. Taking $L$ sufficiently
large absorbs the polynomial total variation bound and proves
the first assertion.

Let $K_+$ be the inverse Fourier transform of $m_+$. In
\begin{equation}
 \int K_+(t)a(s-\delta t)v_\delta(s-\delta t)\dd t,
\end{equation}
expand $a(s-\delta t)$ at $s$. The constant term is $av_\delta$.
Every positive-order Taylor term vanishes because
$m_+^{(j)}m_0=0$ for $j\ge1$. The remainder of order $L$ is
bounded in either relevant norm by
\begin{equation}
 C_L\delta^L\|v_\delta\|_p\int |t|^L|K_+(t)|\dd t,\qquad p=2,\infty .
\end{equation}
The same argument applies after differentiation. All fixed
derivatives of $v_\delta$ have at most polynomial growth in
$\delta^{-1}$, so increasing $L$ proves the second assertion.
\end{proof}

At time zero the lemma applies to the derivative of the measure
in Eq.~\eqref{eq:heat-initial-measure}. It also applies to its
Gaussian averages in Eq.~\eqref{eq:heat-dilation} when
$0\le q^2t\le\log\log(e^e+q)$. Their masses are polynomially
bounded in $q$, because $A$ is polynomially bounded in $q$ in the
region under consideration. Moving spatial derivatives onto the
projection kernel and the modulation costs a fixed power of
$\delta^{-1}$. The factor $e^{tq^2/2}$ has the same property on
this time interval. At later times,
Eq.~\eqref{eq:heat-real-two-bands} supplies the needed estimates
whenever $W$, with the same normalization, is polynomially bounded
on the logarithmic interval. Under these conditions, $R_\delta$
and each fixed spatial derivative are $O_N(\delta^N)$ on inner
intervals for every $N$. The estimates also hold uniformly for
families of symbols with common compact support and uniform bounds
on all derivatives.

\subsection{A Gaussian window at the two boundaries}
\label{sec:push8-Holder-source}
Rescale the initial measure by
\begin{equation}
 \nu_\delta=\frac1q\sum_i\mu_0\{x_i\}\delta_{(x_i-x_0)/q}.
\end{equation}
Number its nodes $s_j$ relative to $s_0=0$, and write
$m_j=\nu_\delta\{s_j\}$. Proposition~\ref{prop:q-natural-separation}
gives $m_j=O(\delta)$ and gaps comparable to $\delta$ on fixed
intervals. Proposition~\ref{prop:weighted-flatness} gives total
mass $O(A/q)$. Eqs.~\eqref{eq:heat-dilation}
and~\eqref{eq:contact-heat} become
\begin{align}
 \mathcal F((x_0+qs)/b)-1&=\mathsf P_{b\delta}(\nu_\delta-\dd s)(s),\\
 h_q(s):=h(x_0+qs)&=\mathsf P_\delta g_q(s),\\
 g_q(s)&=\log \mathcal F(x_0+qs).
\end{align}
The logarithmic window remains at comparable depth because
$q\log q=o(D(x_0))$. The dilation changes a physical point by
$O_M(A^{-1})$. Corollary~\ref{cor:uniform-polynomial-depth}
therefore gives, for every fixed $L>3$ and $|s|\le L\log q$,
\begin{equation}\label{eq:push8-bootstrap-join-size}
 |\mathcal F((x_0+qs)/b)-1|+|\mathcal F(x_0+qs)-1|+|g_q(s)|
 \le e^{-\kappa/2+o(\kappa)} .
\end{equation}
If $U(1-)$ is polynomially bounded on $\supp p$, this estimate
and Eq.~\eqref{eq:projected-join} imply
\begin{equation}\label{eq:projected-join-small}
 \|\partial_s^j[w_\delta]_1\|_\infty\le C_{j,N}\delta^N,
 \qquad j,N\ge0 .
\end{equation}
Indeed the $L^1$ norm of the $j$th derivative of the projection
kernel is $O_j(\delta^{-j})$.

Choose $a\in C_c^\infty(\R)$ with $0\le a\le1$, equal to one
on a fixed enlargement of the interval of interest, and put
\begin{align}
 R&=\delta(\log^2 q+b),\\
 \chi_q&=\mathsf P_R a.
\end{align}
On that interval, the Gaussian tail makes $\chi_q-1$ and each
fixed derivative $O_N(\delta^N)$ for every $N$. For a measure $f$,
or a function identified with the measure $f(y)\dd y$, define
\begin{equation}
 \mathcal G_v f(z,\xi)=\int \phi_v(y-z)e^{-\ii \xi(y-z)}f(\dd y).
\end{equation}
Averaging over the center, followed by the Gaussian identity in
Lemma~\ref{lem:leading-gaussian-window}, yields
\begin{align}
 \widehat{\chi_q f}(\xi)&=\int a(z)e^{-\ii \xi z}\mathcal G_R f(z,\xi)\dd z,\\
 \mathcal G_v(\mathsf P_t f)(z,\xi)
 &=e^{-vt\xi^2/(2(v+t))}\mathcal G_{v+t}f\left(z,\frac{v\xi}{v+t}\right).
\end{align}
For $R-b\delta\le v\le R+\delta$, the Gaussian average of each
absolute value in Eq.~\eqref{eq:push8-bootstrap-join-size} is at
most $e^{-\kappa/2+o(\kappa)}$, uniformly in frequency and in
$z\in\supp a$. To check the part outside the logarithmic interval,
the Gaussian tail has exponent $-(L^2/2+o(1))\kappa$. This absorbs
the polynomial bound for the logarithm supplied by
Eqs.~\eqref{eq:wf-poly} and~\eqref{eq:weighted-output-identity}.

At the source boundary, solve the second Gaussian identity for
$\mathcal G_R$ with $v=R-b\delta$ and $t=b\delta$. At the terminal
boundary, apply it with $v=R$ and $t=\delta$. The resulting bounds are
\begin{align}
 |\widehat{\chi_q(\nu_\delta-\dd s)}(\xi)|
 &\le\exp\left\{-\kappa/2+o(\kappa)
             +\frac{b\delta R\xi^2}{2(R-b\delta)}\right\},\\
 |\widehat{e^\kappa\chi_q h_q}(\xi)|
 &\le\exp\left\{\kappa/2+o(\kappa)
             -\frac{\delta R\xi^2}{2(R+\delta)}\right\}.
\end{align}
Fix $1/2<h_1<1$ and $1<\gamma<3/2$. Since $b\to1$ and
$\delta/R\to0$, the source bound is exponentially small for
$|\xi|\le h_1/\delta$. Fourier inversion therefore gives
\begin{equation}\label{eq:srcnew-unit}
 K_\delta*\nu_\delta(s)=\int K+O_N(\delta^N)
\end{equation}
on the fixed inner interval for every smooth rapidly decreasing
kernel $K$ with Fourier support in $(-h_1,h_1)$. Removing $\chi_q$
uses its interior estimate, rapid kernel decay and the polynomial
total mass bound. At the terminal boundary, for
$|\xi|\ge\gamma\kappa$, a fixed positive part of the negative
quadratic exponent remains available for integration. Thus, for
each fixed integer $j\ge0$,
\begin{equation}\label{eq:push8-logarithmic-band-tail}
 \int_{|\xi|\ge\gamma\kappa}(1+|\xi|)^j
       |\widehat{e^\kappa\chi_q h_q}(\xi)|\dd\xi
       \le C_j e^{-c_\gamma\kappa}.
\end{equation}

\subsection{Integration on the mass point mesh}
The phase definition at the nodes and the local $H^1$ bound in
Eq.~\eqref{eq:paper-phase-entry-regularity} give
\begin{align}
 s_j/\delta+\psi(s_j)&=2\pi j,\label{eq:mesh-phase}\\
 |\psi(s)-\psi(t)|&\le C|s-t|^{1/2}.\label{eq:mesh-holder}
\end{align}
For later use, let $K$ and its derivative decrease rapidly on
each side of zero. On nested fixed intervals, these two estimates
imply
\begin{equation}\label{eq:mesh-sum}
 \sum_i\left|K\left(\frac{s_j-s_i}{\delta}\right)
                    -K(2\pi(j-i))\right|\le C_K\delta^{1/2}.
\end{equation}
Here $s_j$ lies in the inner interval and the sum is over nodes
in a larger interval. The diagonal term is zero. For $i\ne j$,
the arguments have the same sign and magnitudes comparable to
$|i-j|$. Their difference is at most
$C\delta^{1/2}|i-j|^{1/2}$ by Eqs.~\eqref{eq:mesh-phase}
and~\eqref{eq:mesh-holder}. The mean value theorem and the decay
of $K'$ then give Eq.~\eqref{eq:mesh-sum}. In the applications
below, nodes outside the larger interval contribute
$O_N(\delta^N)$ by rapid decay and the polynomial total mass bound.

Choose a real even smooth function $\rho$ of integral one,
supported in $(-(h_1-1/2),h_1-1/2)$, and define
\begin{equation}
 \widehat K=\mathbf1_{[-1/2,1/2]}*\rho.
\end{equation}
Then $\widehat K$ is smooth, is supported in $(-h_1,h_1)$ and
equals one at zero. Fourier inversion at $2\pi n$ gives
$K(2\pi n)=\mathbf1_{\{n=0\}}/(2\pi)$, because the integral
of $e^{2\pi \ii nt}$ over an interval of length one vanishes for
nonzero integers $n$. Applying Eq.~\eqref{eq:srcnew-unit} at $s_j$
and then Eq.~\eqref{eq:mesh-sum}, with the local bound on
$m_i/\delta$, gives
\begin{equation}
 1+O_N(\delta^N)
 =\sum_i\frac{m_i}{\delta}K\left(\frac{s_j-s_i}{\delta}\right)
 =\frac{m_j}{2\pi\delta}+O(\delta^{1/2}).
\end{equation}
Hence, on every smaller interval,
\begin{equation}\label{eq:push8-Holder-source-masses}
 m_j=2\pi\delta+O(\delta^{3/2}).
\end{equation}

We next establish a cancellation shared by $\nu_\delta$ and the
equal-weight measure
\begin{equation}
 \sigma_\delta=2\pi\delta\sum_j\delta_{s_j}.
\end{equation}
Let $\sigma$ denote either measure. For a rapidly decreasing
kernel $k$, write $k_\delta(t)=\delta^{-1}k(t/\delta)$.
On a fixed inner interval $I$, set
\begin{equation}
 D_\delta(s)=\int |k_\delta(s-y)|\,|\psi(y)-\psi(s)|\,\sigma(\dd y).
\end{equation}
Extend $\psi$ constantly outside a larger interval. Then
\begin{equation}\label{eq:mesh-first-l2}
 \|D_\delta\|_{L^2(I)}\le C\delta.
\end{equation}
Indeed, the contribution from
$n\delta\le|s-y|<(n+1)\delta$ inside the larger interval is at most
\begin{equation}
 C(1+n)^{-4}\int_{-(n+1)\delta}^{(n+1)\delta}|\psi'(s+t)|\dd t.
\end{equation}
Translation invariance bounds its $L^2$ norm by
$C(1+n)^{-3}\delta\|\psi'\|_2$. Summation over $n$
and rapid decay for the exterior terms prove
Eq.~\eqref{eq:mesh-first-l2}.

For the even kernel $J$ in Eq.~\eqref{eq:terminal-test-kernel}, define
\begin{equation}
 T_\sigma(s)=\int J_\delta(s-y)(\psi(y)-\psi(s))\,\sigma(\dd y).
\end{equation}
The cancellation needed at the boundaries is
\begin{subequations}\label{eq:mesh-integration}
\begin{align}
 \|T_\sigma\|_{L^2(I)}&\le C_I\delta,\\
 \delta^{-1}T_\sigma&\rightharpoonup0\quad\text{in }L^2(I).
\end{align}
\end{subequations}
The norm bound follows from Eq.~\eqref{eq:mesh-first-l2}. For weak
convergence, fix $\varphi\in C_c^\infty(I)$ and put $g=\varphi\psi$.
A change of variables and the evenness of $J$ give
\begin{equation}
 \int\varphi T_\sigma\dd s
 =\int J(t)\sum_j\sigma\{s_j\}
        \bigl(g(s_j)-g(s_j+\delta t)\bigr)\dd t+O_\varphi(\delta^2).
\end{equation}
The displayed error is
$\int\psi(J_\delta*\varphi-\varphi)\dd\sigma$. It is of order
$\delta^2$ by Taylor's formula and the zero first moment of $J$.
Terms beyond an enlarged interval are negligible. For the
equal-weight measure, their control follows from the polynomial
count bound in Eq.~\eqref{eq:natural-interval-count}.

It remains to estimate the translated sum. Restrict first to
$|t|\le\delta^{-1/4}$. Rapid decay makes the discarded integral
smaller than every power of $\delta$. Replacing the weights by
$2\pi\delta$ costs
$O_\varphi(\delta^{3/2}(1+|t|))$ by
Eq.~\eqref{eq:push8-Holder-source-masses}. To see this, write each
increment as an integral of $g'$ and note that the intervals from
$s_j$ to $s_j+\delta t$ overlap at most $C(1+|t|)$ times.
Write $t=2\pi(n+\theta)$, with $n\in\mathbb Z$ and
$0\le\theta<1$, and define
\begin{equation}
 y_j=(1-\theta)s_{j+n}+\theta s_{j+n+1}.
\end{equation}
Since $\psi$ is affine on each mesh cell,
Eqs.~\eqref{eq:mesh-phase} and~\eqref{eq:mesh-holder} imply
\begin{equation}
 |y_j-s_j-\delta t|=\delta|\psi(y_j)-\psi(s_j)|
       \le C\delta^{3/2}(1+|t|)^{1/2}=o(\delta).
\end{equation}
For the cells $I_j=[s_j,s_{j+1}]$ under consideration,
\begin{equation}
 \delta\sum_j\sup_{I_j^\circ}|g'|+
       \sum_j\int_{I_j^\circ}|g''|\dd s\le C_\varphi.
\end{equation}
This uses the constant slope of $\psi$ on each cell and its local
$H^1$ bound. Replacing $s_j+\delta t$ by $y_j$ in the weighted sum
therefore costs at most
$C_\varphi\delta^{3/2}(1+|t|)^{1/2}$. The displacement meets only
the cell containing $y_j$ and its immediate neighbors. Replacing
$g(y_j)$ by its linear interpolant costs at most
$C\delta\int_{I_{j+n}^\circ}|g''|$ per node, and hence
$O_\varphi(\delta^2)$ in the weighted sum. The interpolated values
sum exactly to $\sum_jg(s_j)$ by shifting the indices.
Integration against $J$ gives $O_\varphi(\delta^{3/2})$ in total.
The uniform $L^2$ bound and density of smooth tests establish
Eq.~\eqref{eq:mesh-integration}.

\subsection{The two boundary traces}\label{sec:push8-terminal-Robin}
The same even kernel now yields the two trace estimates. We allow
all three fields $U,W,w_\delta$ to be multiplied by a common factor
$0<c_\delta\le1$. This convention does not change the phase or
the mass point mesh.

\begin{proposition}\label{prop:boundary-traces}
On every fixed inner interval $I$,
\begin{equation}\label{eq:initial-comparison-input}
 w_\delta(s,0)=c_\delta e^{\ii \psi(s)}+r_{0,\delta}(s).
\end{equation}
If $W(\cdot,2)$ is uniformly bounded on fixed intervals and bounded
by a fixed power of $q$ on a sufficiently large logarithmic interval,
then
\begin{equation}\label{eq:terminal-phase-trace}
 \operatorname{Im}\bigl(e^{-\ii \psi(s)}w_\delta(s,2)\bigr)
       =r_{2,\delta}(s).
\end{equation}
Both remainders are $O(\delta)$ in $L^2(I)$, and
$r_{0,\delta}/\delta\rightharpoonup0$ there. If
$e^{-\ii \psi}W(\cdot,2)$ converges locally uniformly to a continuous
real function, then also $r_{2,\delta}/\delta\rightharpoonup0$.
\end{proposition}
\begin{proof}
At time zero, transfer the derivative of the rescaled measure
through the modulation. This produces $1+\delta\mathsf D_s$,
while Eq.~\eqref{eq:mesh-phase} gives
$e^{-\ii s_j/\delta}=e^{\ii \psi(s_j)}$. Eqs.~\eqref{eq:terminal-test-kernel}
and~\eqref{eq:srcnew-unit} consequently give
\begin{align}
 w_\delta(\cdot,0)&=c_\delta J_\delta*(e^{\ii \psi}\nu_\delta)
                              +O_N(\delta^N),\\
 r_{0,\delta}&=\ii c_\delta e^{\ii \psi}T_{\nu_\delta}
                              +O_{L^2(I)}(\delta^{3/2}).
\end{align}
Lemma~\ref{lem:phase-projection-locality} removes the spatial cutoff.
For the Taylor remainder, bound one factor of the phase difference
by $C\sqrt\delta\,|(s-y)/\delta|^{1/2}$ and apply
Eq.~\eqref{eq:mesh-first-l2} to the other, with the corresponding
weight included in the kernel. Multiplication by $e^{\ii \psi}$
preserves the weak limit in Eq.~\eqref{eq:mesh-integration}, because
Eq.~\eqref{eq:mesh-holder} makes these factors precompact uniformly
on $I$. This proves the assertions at time zero.

At time two, set $H=c_\delta e^\kappa\chi_q h_q$. The definition
of $W$ bounds the first two scaled derivatives of
$c_\delta e^\kappa h_q$ on fixed intervals. Integrating from the
nearest contact, at distance $O(\delta)$, also bounds the function.
The same reasoning gives polynomial bounds on the logarithmic
interval. Beyond $|s|\le L\log q$ with $L>3$, the Gaussian decay
of $\chi_q$ absorbs $e^\kappa$ and the polynomial growth of $h_q$.
Thus $H$ is polynomially bounded on the line. All fixed scaled
derivatives are bounded locally: apply a smooth frequency cutoff
equal to one on $|\xi|\le\gamma\kappa$, use
Lemma~\ref{lem:phase-projection-locality} for its kernel, and control
the complementary part by Eq.~\eqref{eq:push8-logarithmic-band-tail}.

For fixed $s$, translate a uniform grid by putting
$t_j=\delta(2\pi j-\beta)$ and define the real periodic function
\begin{equation}
 C_s(\beta)=2\pi\delta\sum_{j\in\mathbb Z}J_\delta(s-t_j)H(t_j).
\end{equation}
Its Fourier coefficients are obtained by changing variables in
the grid sum:
\begin{align}
 C_s(\beta)&=\sum_{n\in\mathbb Z}c_n(s)e^{-\ii n\beta},\\
 c_n(s)&=\int J_\delta(s-y)H(y)e^{-\ii n\kappa y}\dd y.
\end{align}
For $|n|\ge2$, the bands $|\xi-n\kappa|\le h_*\kappa$ are
disjoint and lie beyond $\gamma\kappa$. Eq.~\eqref{eq:push8-logarithmic-band-tail}
and Fourier inversion give
$\sum_{|n|\ge2}|n c_n(s)|\le Ce^{-c\kappa}$.
For $n=1$, Eq.~\eqref{eq:terminal-test-kernel} gives the exact identity
\begin{equation}
 c_1=M_1(\delta\mathsf D_s)
              \left(e^{-\ii \kappa s}\frac{\delta H'}{\ii }\right).
\end{equation}
On a fixed enlarged interval, $\chi_q-1$ and its derivatives are
negligible. Outside it, the scaled derivatives of $H$ and the
cutoff field $pU$ have polynomial bounds. Rapid kernel decay
therefore gives $c_1=w_\delta(\cdot,2)+O_N(\delta^N)$ locally.
Since $C_s$ is real, its first two Fourier modes imply
\begin{equation}
 r_{2,\delta}(s)=\tfrac12 C_s'(\psi(s))+O_N(\delta^N).
\end{equation}

At $\beta=\psi(s)$, the mesh identity gives
$t_j-s_j=\delta\Delta_j$, where
$\Delta_j=\psi(s_j)-\psi(s)$. The contacts satisfy
$H(s_j)=H'(s_j)=0$ on the enlarged interval. Taylor's formula
and the scaled derivative bounds yield
\begin{align}
 H(t_j)&=O(\Delta_j^2),\\
 \delta H'(t_j)&=\delta^2H''(s_j)\Delta_j+O(\Delta_j^2).
\end{align}
Differentiate the grid sum, using $\partial_\beta t_j=-\delta$.
The term involving $J_\delta'$ is quadratic in $\Delta_j$.
Replacing $t_j$ by $s_j$ in the remaining kernel introduces
another quadratic error. The weighted estimate used at time zero
therefore gives
\begin{equation}\label{eq:terminal-discrete-linear}
 r_{2,\delta}(s)=-\pi\delta\sum_j J_\delta(s-s_j)
           \delta^2 H''(s_j)\Delta_j+O_{L^2(I)}(\delta^{3/2}).
\end{equation}
The sum is over the enlarged interval. Eq.~\eqref{eq:mesh-first-l2}
proves the asserted $L^2$ bound.

Finally, suppose $e^{-\ii \psi}W(\cdot,2)\to b_*$ locally uniformly.
At a node, Eq.~\eqref{eq:heat-auxiliary-definition} gives
\begin{equation}
 \delta^2 H''(s_j)=-2\operatorname{Re}
        \bigl(e^{-\ii \psi(s_j)}W(s_j,2)\bigr)+o(1)
      =-2b_*(s_j)+o(1).
\end{equation}
Uniform continuity permits replacement of $b_*(s_j)$ by $b_*(s)$
in Eq.~\eqref{eq:terminal-discrete-linear}, with an error
$o_{L^2(I)}(\delta)$. For this estimate, use
Eq.~\eqref{eq:mesh-first-l2} within a fixed distance of $s$,
rapid decay outside that distance, and then let the distance decrease
to zero. We obtain
$r_{2,\delta}=b_*T_{\sigma_\delta}+o_{L^2(I)}(\delta)$.
Eq.~\eqref{eq:mesh-integration} completes the proof.
\end{proof}

\section{Uniform Bounds and the Argument of the Heat Field}\label{app:heat-envelopes}
\label{sec:phase-uniform-envelopes}

The boundary estimates concern the projected field $w_\delta$,
whereas the zero count concerns $W$. We first prove compactness
of $w_\delta$ under a common normalization that bounds $W$.
A limit on the scale of one gap then identifies the two fields.
These results allow us to remove the normalization and to determine
the continuous change of argument from the initial to the terminal
boundary.

\subsection{Compactness up to the time boundaries}\label{sec:push8-Lp-Robin}
Set $T_q=\log\log(e^e+q)$ and $\tau=\delta T_q$. Temporarily
assume that multiplication by a common factor $0<c_\delta\le1$
makes $W$ uniformly bounded on fixed intervals for
$\tau\le t\le2$, and polynomially bounded on each prescribed
logarithmic interval. Apply the same factor to $U$ and $w_\delta$.
We prove local uniform compactness of $w_\delta$ on the closed
time strip, including time zero.

For $\tau\le t\le2$, Eq.~\eqref{eq:heat-real-two-bands} bounds
$U$ locally. Convolution with the projection kernel bounds
$w_\delta$, $\delta\partial_s w_\delta$, and the term containing
$M_1'$ in Eq.~\eqref{eq:push8-exact-scalar-projection} before its
coefficient is included. The coefficient of $\partial_s w_\delta$
is $O(\delta^2)$. Eqs.~\eqref{eq:push8-exact-scalar-projection}
and~\eqref{eq:small-drift} consequently give
$\mathsf L_\delta w_\delta=O(\delta)$ locally on this time interval.

For $0\le t=\delta T\le\tau$, use $c=c(t)$ from
Eq.~\eqref{eq:heat-dilation} and put $z_c=cs+(c-1)x_0/q$.
That equation takes the form
\begin{equation}\label{eq:early-gaussian-evolution}
 B(t,x_0+qs)=(\mathsf P_{c\delta^2T}\nu_\delta)(z_c),
\end{equation}
with a measure as its initial value. On fixed enlarged intervals,
the initial measure has mass $O(\delta)$ in every interval of
length $\delta$, by the gap and mass bounds. Gaussian averaging
preserves this estimate. Translations of size at most one are
controlled on a larger interval, and the Gaussian tail absorbs
the polynomial total mass for the remaining translations. Also,
$c\to1$ and $z_c-s=o(\delta)$ locally.

In $U$, the spatial derivative of this averaged measure is
multiplied by $\delta e^{T/2-\ii s/\delta}c_\delta/\ii $. Transfer
$\delta\partial_s$ to the projection kernel and the exponential.
The resulting kernels, including any fixed number of scaled
derivatives, are bounded by
$C_N\delta^{-1}(1+|s|/\delta)^{-N}$ in the difference variable.
The local mass estimate therefore bounds each retained field and
each fixed scaled derivative by $Ce^{T/2}$. Thus all the preceding
bounds extend to $0\le t\le\tau$ with the additional factor
$e^{T_q/2}$.

To estimate Fourier tails, first remove the boundary phase.
Choose a smooth real cutoff $\chi$ equal to one on the interval
of interest. Let $a_\delta$ be the convolution of
$\chi e^{-\ii \psi}$ with a smooth probability density obtained by
dilating a fixed density to support $[-\delta,\delta]$.
The $H^1$ translation estimate gives
\begin{align}
 \|a_\delta-\chi e^{-\ii \psi}\|_2&\le C\delta,\\
 \|a_\delta\|_\infty+\|a_\delta'\|_2+\delta\|a_\delta''\|_2&\le C .
\end{align}
For the second derivative, assign one derivative to the density
and one to $\chi e^{-\ii \psi}$. Choose a real even symbol $m_+$
equal to one near $\supp m$ and supported in $(-h,h)$, where
$h_*<h<1/4$, and set $P=m_+(\delta\mathsf D_s)$. Define
\begin{align}
 z&=P(a_\delta w_\delta),\\
 f&=\mathsf L_\delta z
 =P\left(a_\delta\mathsf L_\delta w_\delta
  -\ii a_\delta'w_\delta-\delta a_\delta'\partial_s w_\delta
  -\tfrac\delta2 a_\delta''w_\delta\right).
\end{align}
The estimates above imply
\begin{equation}
 \|z(t)\|_2+\|f(t)\|_2\le
 \begin{cases} Ce^{T_q/2},&0\le t<\tau,\\ C,&\tau\le t\le2.\end{cases}
\end{equation}
Eq.~\eqref{eq:projected-join-small} gives
$\|[z]_1\|_2=O_N(\delta^N)$ for every $N$. At the two boundaries,
Proposition~\ref{prop:boundary-traces} yields
\begin{equation}\label{eq:real-boundaries}
 \|z(0)-c_\delta P\chi\|_2+\|\operatorname{Im}z(2)\|_2\le C\delta .
\end{equation}
Here $P$ preserves real functions. At time two the smoothing error
in the phase multiplies a bounded field. At time zero, apply that
error to the bounded principal term of
Eq.~\eqref{eq:initial-comparison-input}, and use the uniform bound
on $a_\delta$ for the remainder.

On the frequency band $|\delta\xi|\le h$, the equation is
\begin{align}
 \partial_t\widehat z+p_\delta(\xi)\widehat z&=\widehat f,\\
 p_\delta(\xi)&=\xi+\delta\xi^2/2 .
\end{align}
The function $p_\delta$ has the sign of $\xi$ and satisfies
$|p_\delta(\xi)|\ge(1-h/2)|\xi|$. Integrate forward in time for
$\xi\ge K$ and backward for $\xi\le-K$, where $K\ge1$.
For a positive time separation $r$, Cauchy--Schwarz gives
\begin{equation}
 \int_{|\xi|\ge K}e^{-cr|\xi|}|\widehat f(\xi,v)|\dd\xi
       \le C r^{-1/2}e^{-crK}\|f(v)\|_2 .
\end{equation}
Integration over $v$ bounds the forcing contribution by
$O(K^{-1/2})+O(\sqrt\tau e^{T_q/2})$, and the second term tends
to zero. The band has length $2h/\delta$, so the boundary errors
in Eq.~\eqref{eq:real-boundaries} have Fourier $L^1$ norm
$O(\sqrt\delta)$. The jump has Fourier $L^1$ norm $o(1)$.
Rapid decay of $\widehat\chi$ now bounds the positive-frequency
tail by $CK^{-1/2}+o(1)$ at every time. At time two, complex
conjugation and Eq.~\eqref{eq:real-boundaries} give the same bound
for the negative-frequency tail. Backward integration then yields
\begin{equation}
 \sup_t\int_{|\xi|\ge K}|\widehat z(\xi,t)|\dd\xi
       \le CK^{-1/2}+o(1).
\end{equation}

On $|\xi|\le K$, integrate the equation from time zero. Since
$p_\delta$ is bounded on this band and
$\int_0^2\|f(t)\|_2^2\dd t=O(1)$, the low-frequency part has a
uniform $L^2$ bound. Its inverse transform has spatial derivative
bounded by $C_K$ and time increments bounded by
$C_K(|t-t'|+\sqrt{|t-t'|})$ on each stage. These estimates, the
tail bound and the vanishing jump give local uniform compactness
of $z$, with matching limits at time one.

Finally, $Pw_\delta=w_\delta$. The commutator of $P$ with
multiplication by $a_\delta$ is
$O(\sqrt\delta e^{T_q/2})$ locally. This follows from the uniform
$1/2$-H\"older bound on $a_\delta$ and the finite absolute
half-moment of the kernel of $P$. Contributions beyond a fixed
margin are negligible by Lemma~\ref{lem:phase-projection-locality}.
On the set where $\chi=1$, every subsequential limit of
$a_\delta$ has modulus one. The compactness of $z$ therefore
gives the same compactness for $w_\delta$.

Each limit is holomorphic in $s+\ii t$ for $0<t<2$. Indeed, testing
the projected equation against a smooth function transfers
$\delta\partial_s^2$ to the test. The forcing and the jump tend
to zero, so the limit satisfies $\partial_t w=\ii \partial_s w$
in distributions. Convolution with a smooth approximate identity
on an interior rectangle gives holomorphic functions converging
uniformly to $w$, which proves the assertion.

\subsection{Comparison on the scale of a gap}\label{sec:push8-scalar-auxiliary}

\subsubsection{The initial maxima}
We first use the original, unnormalized fields to compare the
early evolution with that of a uniform grid. Fix a sufficiently
small $t_0>0$, and let $t_0\le T=q^2t\le2T_q$. At a given $s$,
use comparison nodes $z_j=2\pi\delta j-\delta\psi(s)$ with
masses $2\pi\delta$. Hold this grid fixed when differentiating
and evaluate the derivatives at $s$. The mesh and mass estimates give
\begin{align}
 |s_j-z_j|&\le C\delta|s_j-s|^{1/2},\\
 |m_j-2\pi\delta|&\le C\delta^{3/2}.
\end{align}
In Eq.~\eqref{eq:early-gaussian-evolution}, the relations
$\lambda=O(\delta^3)$ and $\lambda x_0q^3=O(1)$ imply
$|c-1|\le C\delta^4T$ and $|z_c-s|/\delta\le C\delta^2T$
on fixed intervals. Replacing $c$ by one and replacing the nodes
and masses by those of the uniform grid changes the averaged
field and its first two scaled derivatives by at most
$C\sqrt\delta(1+T)^M$.

For completeness, in the variable $(s-s_j)/\delta$, each fixed
Gaussian derivative is bounded by
$C_{N,t_0}(1+T)^{M_N}(1+|s-s_j|/\delta)^{-N}$. The node error
in this variable is at most
$C\sqrt\delta(1+|s-s_j|/\delta)^{1/2}$. Apply the mean value
theorem and sum over the separated nodes. Variance perturbations
are estimated by the second Gaussian derivative, and the same
argument applies to higher fixed derivative orders. The Gaussian
tail controls nodes outside the enlarged interval.

The Fourier series of the periodic Gaussian sum, inserted into
Eq.~\eqref{eq:heat-auxiliary-definition}, now gives
\begin{equation}\label{eq:early-full-grid}
 W(s,\delta T)=
 \sum_{n\in\mathbb Z}\frac{n(1+n)}2 e^{-(n^2-1)T/2}
   e^{\ii (n-1)s/\delta+\ii n\psi(s)}
 +O\!\left(\sqrt\delta(1+T)^M e^{T/2}\right).
\end{equation}
The remainder is uniformly $o(1)$ in the stated range. For
$T_q/2\le T\le2T_q$, only $n=1$ survives in the limit, so
$W(s,\tau)=e^{\ii \psi(s)}+o(1)$ locally uniformly. The full field
is also bounded between the comparison times associated with
nearby references. On fixed or logarithmic intervals their
frequencies satisfy $q_1/q\to1$, and their comparison times lie
in this same range of $T$.

This convergence determines an argument only modulo $2\pi$.
To identify its continuous real lift, we return to the initial
critical maxima. For $0<T\le t_0$, the Gaussian from the atom
at $x_i$ dominates on
$|q(x-x_i/c(t))|\le\sqrt T/2$. Its second derivative is negative
there, and its first derivative has opposite signs at the two
endpoints. The mass and gap bounds make the other Gaussians at
most $O(e^{-c/T})$ times the absolute value of this first derivative
at the endpoints and of this second derivative throughout the
interval. The local contributions are bounded by
$C\sum_{j\ge1}e^{-cj^2/T}$ after the polynomial factors are
absorbed into the exponential. Outside a fixed slow interval,
the Gaussian tail absorbs the polynomial total mass.

There is therefore a unique critical maximum $r_i(T)$ in this
interval. For fixed $A$ and sufficiently small time, the same
argument gives one maximum near each atom and at least one
minimum between consecutive maxima. The exact count in
Eq.~\eqref{eq:early-simple-roots} exhausts these zeros and preserves
their order, so $r_i(T)$ has index $2i-1$ for $0<T\le t_0$.
At $T=t_0$, the grid comparison bounds the first scaled derivative
at $x_i$ by $C\sqrt\delta$, while Gaussian dominance bounds the
absolute value of the second scaled derivative below. The mean
value theorem consequently gives
$q(r_i(t_0)-x_i)=O(\delta^{1/2})$.

The second derivative is negative between $r_i(t_0)$ and $x_i$.
Thus $(u-\ii u_x/q)/\ii $ has positive real part on that segment and
is positive real at the maximum. At $x_i$, the derivative bounds
give $q|u|/|u_x|=O(\sqrt\delta)$. The modulation changes its
argument by only $O(\sqrt\delta)$ along the segment. The index
of the maximum therefore fixes the lifted argument at the
reference point up to an error tending to zero.

For $t_0\le T\le T_q$, evaluate Eq.~\eqref{eq:early-full-grid}
at $s=0$, where $\psi(0)=0$, and pair $n$ with $-n$:
\begin{equation}
 W(0,\delta T)=\sum_{n\ge1}n^2e^{-(n^2-1)T/2}+o(1).
\end{equation}
The sum is real and at least one, so this path remains in the
right half-plane. The lift fixed by the source maximum at time
$t_0q^{-2}$ therefore continues to $\tau$ without a change by
$2\pi$. At $T=T_q$ the sum tends to one, and this lifted argument
tends to zero. On each fixed interval,
$W(s,\tau)e^{-\ii \psi(s)}$ lies in a fixed neighborhood of one.
Continuity and agreement at $s=0$ identify the same branch
throughout the interval. With the global index normalization of
the saturated winding argument, we have
\begin{equation}
        \arg W(s,\tau)-\psi(s)\longrightarrow0
\end{equation}
locally uniformly as an equality of continuous real lifts.

\subsubsection{The limiting heat equation on one gap}
Restore the common normalization assumed in
Section~\ref{sec:push8-Lp-Robin}. We prove
\begin{equation}\label{eq:microscopic-agreement}
 \sup_{s\in I,\,\tau\le t\le2}|W(s,t)-w_\delta(s,t)|\longrightarrow0
\end{equation}
for every compact interval $I$. Choose arbitrary points
$(s_n,t_n)$ from this supremum along a sequence $\delta\to0$.
If $(t_n-\tau)/\delta$ is bounded, the conclusion follows from
Eq.~\eqref{eq:early-full-grid}, compactness down to time zero,
and Eq.~\eqref{eq:initial-comparison-input}. Equicontinuity of
the phases identifies the common initial limit. It remains to
consider $(t_n-\tau)/\delta\to\infty$.

If $(2-t_n)/\delta\to\infty$, set $t_n^*=t_n$. Otherwise, pass
to a subsequence on which this ratio has a finite limit and set
$t_n^*=2$. In coordinates $s=s_n+\delta y$ and
$t=t_n^*+\delta T$, define
\begin{equation}
 V_n(y,T)=\chi(s)e^{\ii \kappa s}U(s,t),
\end{equation}
where $\chi$ is smooth, compactly supported and equal to one
on a fixed neighborhood of $I$. Eq.~\eqref{eq:heat-real-two-bands}
bounds $V_n$ and $\partial_yV_n$ uniformly. The exact equation
for $U$ gives
\begin{equation}
 \partial_TV_n=\tfrac12(\partial_y^2V_n+V_n)+O(\delta).
\end{equation}
The cutoff contributes
\begin{equation}
 -\delta^2\chi'\partial_s(e^{\ii \kappa s}U)
 -\frac{\delta^2}{2}\chi''e^{\ii \kappa s}U,
\end{equation}
and time rescaling contributes an additional factor $\delta$ to
the drift. The jump of $V_n$
and its first $y$-derivative is $o(1)$ by
Eqs.~\eqref{eq:main-logarithmic-join}
and~\eqref{eq:push8-bootstrap-join-size}. Here the derivative
estimate following Eq.~\eqref{eq:wf-interior-derivatives}
bounds $\mathcal F'$ uniformly.

For any fixed $l>0$ such that both times are available, the heat
kernel formula yields
\begin{equation}
 V_n(\cdot,T)=e^{l/2}\mathsf P_l V_n(\cdot,T-l)+o(1),
\end{equation}
uniformly through one spatial derivative. The forcing error is
bounded by $C\delta\int_0^l(1+r^{-1/2})e^{r/2}\dd r$, because
$\|\phi_r'\|_1=O(r^{-1/2})$. A jump is controlled using its
own derivative estimate. Starting the formula one unit before a
compact time interval gives equicontinuity of $V_n$ and
$\partial_yV_n$. A diagonal subsequence therefore converges locally,
through one spatial derivative, to a bounded solution of
\begin{equation}\label{eq:microscopic-heat}
 V(\cdot,T)=e^{l/2}\mathsf P_l V(\cdot,T-l),\qquad l>0.
\end{equation}
Gaussian tails justify the integral over the whole line. The
limit exists for all $T\in\R$ in the first case and for $T\le0$
in the second.

In the first case, $V(y,\cdot)$ extends to an entire function.
The formula starting at any real time $a$ defines an analytic
extension to $\operatorname{Re}z>a$ using the complex Gaussian
of variance $z-a$, and these extensions agree on overlaps.
Taking $a=\operatorname{Re}z-1$ bounds its absolute integral by
$|1+\ii \operatorname{Im}z|^{1/2}$. The Cauchy estimate on circles
of increasing radius then forces the time derivative to vanish.
The heat equation reduces to $V_{yy}+V=0$.

In the second case, Eq.~\eqref{eq:microscopic-heat} gives an
entire spatial extension at time zero, with
\begin{equation}
 |V(y+\ii v,0)|\le C e^{l/2+v^2/(2l)}\le C e^{|v|}
 \quad\text{when }l=|v|>0.
\end{equation}
A nearest mass point has bounded $y$ coordinate by
Eq.~\eqref{eq:q-natural-gaps}. After passage to a subsequence,
let its coordinate tend to $y_*$. For each fixed integer $j$,
the corresponding neighboring mass point tends to
$y_*+2\pi j$ by Eqs.~\eqref{eq:mesh-phase}
and~\eqref{eq:mesh-holder}. On compact intervals, the derivative
of $c_\delta e^\kappa h_q(s_n+\delta y)$ is $\ii V_n(y,0)$.
Both this primitive and its derivative vanish at the interior
mass points. Thus the limiting primitive $H'=\ii V(\cdot,0)$,
normalized by $H(y_*)=0$, has a zero of order at least two
at each point of $y_*+2\pi\mathbb Z$.

Integrating from a nearest zero bounds $H$ on the real axis.
Vertical integration gives $|H(y+\ii v)|\le Ce^{|v|}$. Therefore
\begin{equation}
 \frac{H(z)}{1-\cos(z-y_*)}
\end{equation}
is entire and bounded. Away from fixed small disks about the
zeros, the denominator has modulus at least
$ce^{|\operatorname{Im}z|}$. The maximum principle supplies the
same bound inside the disks. Liouville's theorem makes the quotient
constant, so $V(\cdot,0)$ is sinusoidal. This trace has a stationary
extension to positive times under Eq.~\eqref{eq:microscopic-heat}.
The analytic time extension from every earlier time agrees with
it for positive times by the semigroup law. The identity theorem
then makes the solution stationary at all earlier times as well.

In either case, $V(y,T)=a_+e^{\ii y}+a_-e^{-\ii y}$. Let
$T=\lim_n(t_n-t_n^*)/\delta$. Eq.~\eqref{eq:heat-auxiliary-definition}
gives
\begin{equation}
 e^{\ii \kappa s_n}W(s_n,t_n)\longrightarrow
       \tfrac12(V-\ii V_y)(0,T)=a_+ .
\end{equation}
The projected field has the same limit. In the $y$ coordinate,
Eq.~\eqref{eq:retained-field} applies $M_1$ to
$e^{-\ii y}V(y,T)$ at zero, and $M_1(0)=1$, $M_1(-2)=0$.
Rapid kernel decay and the polynomial bound on the cutoff support
justify passage to the limit. This proves
Eq.~\eqref{eq:microscopic-agreement}.

\subsection{Uniform upper bounds by maximum selection}
\label{sec:push8-selected-field-maximum}
The carrier $Q$ is locally Lipschitz and satisfies
Eq.~\eqref{eq:push8-cost-carrier-independent-modulus}. Define
\begin{equation}
 d_Q(x,y)=\left|\int_x^y\frac{\dd u}{Q(u)}\right|
\end{equation}
on the polynomial-depth interval used below.

\begin{proposition}\label{prop:push8-uniform-field-bound}
Fix $0<\varepsilon<1$ and $R_0>0$. At a fully saturated optimizer,
let $W_x$ be the auxiliary field centered at a mass point $x$ with
carrier $q=Q(x)$. Put $d_A=A^\varepsilon$ and
$\tau_x=q^{-2}T_q$. Then
\begin{equation}\label{eq:heat-uniform-field-bound}
 \sup_{|s|\le R_0,\,\tau_x\le t\le2}|W_x(s,t)|\le C,
 \qquad A-|x|\ge2d_A.
\end{equation}
The supremum includes both traces at time one, and the constant
is uniform for $0\le\eta\le M$.
\end{proposition}
\begin{proof}
Write $D(x)=A-|x|$, and denote the supremum in
Eq.~\eqref{eq:heat-uniform-field-bound} by $M_A(x)$. On
$D(y)\ge d_A$, Theorem~\ref{thm:paper-phase-entry}, with exponent
$\varepsilon/2$, gives the local phase bound used above. First,
\begin{equation}
 \log(1+M_A(y))\le Q(y)^2+C\log A
\end{equation}
follows from polynomial bounds on the unmodulated field. For the
first stage and $t\ge Q(y)^{-2}$, differentiate
Eq.~\eqref{eq:heat-dilation} twice and use
$\mu_0(\R)=O_M(A)$ with the Gaussian derivative bounds.
For the second stage, average the identities
\begin{align}
 (\log \mathcal F)'(x)&=m_p(x)-bx,\\
 (\log \mathcal F)''(x)&=\Var(X\mid Y=x)-b.
\end{align}
The second identity follows by differentiating the posterior
weights. Since $|X|\le A$, these quantities are polynomially
bounded on the relevant intervals. The only exponential factor
left in Eq.~\eqref{eq:heat-auxiliary-definition} is
$e^{tQ(y)^2/2}$.

Suppose that some mass points $x_A$ satisfy $D(x_A)\ge2d_A$ and
$M_A(x_A)\to\infty$. Among mass points with $D(y)\ge d_A$, choose
$y_A$ maximizing
\begin{equation}
 \log(1+M_A(y))-\zeta d_Q(y,x_A).
\end{equation}
For $D(y)\le3d_A/2$, the first term is at most
$C_0d_A^{2/3}$. The path to $x_A$ crosses all depths from
$3d_A/2$ to $2d_A$, and $Q\asymp D^{1/3}$, so
$d_Q(y,x_A)\ge c_0d_A^{2/3}$. Choose $\zeta>C_0/c_0$.
Testing at $x_A$ gives a positive maximum, whereas the score
in this boundary region is nonpositive. Hence $D(y_A)>3d_A/2$.
Every prescribed logarithmic interval about $y_A$ remains in
$D\ge d_A$, because $Q\log Q=o(D)$.

Maximality and the triangle inequality give
\begin{equation}\label{eq:heat-selected-reference-bound}
 \frac{1+M_A(z)}{1+M_A(y_A)}\le e^{\zeta d_Q(z,y_A)}
\end{equation}
for each mass point $z$ in this region. The score at $y_A$
is at least the score at $x_A$, so $M_A(y_A)\to\infty$.
Along a sequence, put $q_n=Q(y_{A_n})$ and
$B_n=M_{A_n}(y_{A_n})\to\infty$, and divide $U,W,w_\delta$
by $B_n$.

We check the compactness hypotheses by comparing fields at the
same physical point and time. The numerator in
Eq.~\eqref{eq:heat-auxiliary-definition} has modulus
$(u^2+u_x^2/q^2)^{1/2}$. For $z=y_{A_n}+q_ns_z$ in a
logarithmic interval,
\begin{align}
 Q(z)/q_n&=1+o(1),\\
 |Q(z)^2-q_n^2|&\le C(1+|s_z|).
\end{align}
Changing the frequency from $Q(z)$ to $q_n$ costs at most
$Ce^{C|s_z|}$, including the temporal exponential. Every physical
point is within $O(1/q_n)$ of a mass point $z$ by
Eq.~\eqref{eq:q-natural-gaps}, and
$d_Q(z,y_{A_n})\le C|s_z|$. If $\tau_z$ exceeds
$\tau_{y_{A_n}}$, Eq.~\eqref{eq:early-full-grid} bounds the
intervening times. At later times use
Eq.~\eqref{eq:heat-selected-reference-bound}. Thus the normalized
field is uniformly bounded on fixed intervals and polynomially
bounded on logarithmic intervals. Eq.~\eqref{eq:heat-real-two-bands}
gives the same bounds for $U$.

Section~\ref{sec:push8-Lp-Robin} gives a subsequence of the
normalized $w_\delta$ converging locally uniformly to a holomorphic
function continuous on the closed strip. Its lower boundary is
zero by Eq.~\eqref{eq:initial-comparison-input}, because
$c_\delta=1/B_n\to0$. Schwarz reflection and the identity theorem
force the limit to vanish identically. On the compact reference
box, however, the normalized $W$ attains modulus one, contrary to
Eq.~\eqref{eq:microscopic-agreement}.
\end{proof}

\subsection{The change of argument between the two boundaries}
\label{sec:push7-envelope-rigidity}
For an admissible sequence, we may now take $c_\delta=1$.
The comparison between nearby references, together with
Eq.~\eqref{eq:heat-uniform-field-bound} at a smaller depth exponent,
also gives the polynomial bound on each logarithmic interval.
We next determine the terminal argument as a continuous real lift.

For a real function $u$ with simple real zeros, define
\begin{equation}
 V_q(x)=u(x)-\ii u_x(x)/q,\qquad q>0.
\end{equation}
Suppose $u$ is positive on the far left and its zeros are numbered
in increasing order. Then its continuous spatial argument satisfies
\begin{equation}\label{eq:push7-critical-phase-index}
 \arg V_q(r_j)=(j-\tfrac12)\pi,
\end{equation}
when the lift before the first zero is chosen in
$(-\pi/2,\pi/2)$. Between consecutive zeros,
$u=\operatorname{Re}V_q$ has a fixed sign, so $V_q$ stays in
one open half-plane. At each zero, the sign of $u_x$ fixes the
endpoint on the imaginary axis. Induction proves
Eq.~\eqref{eq:push7-critical-phase-index}. A terminal triple zero
at the origin is treated by the limiting lift from earlier
times with simple zeros.

At full saturation, the initial maximum associated with $x_i$
has critical index $2i-1$. At time two, each positive occupied
interior source $x_i$ has critical index $2i$. The ordinary
interior-contact index is $2i-2$. For even support size, the
unsupported central contact contributes one minimum and one
neighboring maximum below each positive source. For odd support
size, the central triple zero contributes two additional
multiplicities. In both cases the positive-side index increases
by two.

Take $x_0=x_{i_0}>0$ and $s=(x-x_0)/q$. The phase satisfies
\begin{gather}
 \Theta_A(x_i)-\Theta_A(x_{i_0})=2\pi(i-i_0),\\
 \psi_A(s)=\Theta_A(x_0+qs)-\Theta_A(x_0)-q^2s.
\end{gather}
For $W_A$ in Eq.~\eqref{eq:heat-auxiliary-definition}, choose
\begin{equation}
 \arg W_A(s,t)=\arg V_q(x_0+qs)-\frac{\pi}{2}-q^2s-2\pi(i_0-1),
\end{equation}
where $V_q$ is formed from $u(t,\cdot)$. The first two subtractions
account for division by $\ii $ and for modulation. The last normalizes
the initial maximum at $x_{i_0}$. At a positive interior mass point,
the terminal index $2i$ gives
\begin{equation}\label{eq:push7-unwrapped-nodal-phase}
 \arg W_A(s_{i-i_0},2)=\psi_A(s_{i-i_0})+\pi.
\end{equation}
Eqs.~\eqref{eq:early-simple-roots}
and~\eqref{eq:late-simple-roots}, with the terminal multiplicity
argument following them, identify this lift with continuation
from the initial maxima. The early grid comparison identifies
its value at the moving time $\tau$, so no unknown multiple of
$2\pi$ remains.

The same zero counts exclude a common zero of $u$ and $u_x$
before time two. The only possible multiple terminal zero is
at the origin, outside the positive windows. Across the join,
interpolate by $u_\theta=\mathcal F^{-\theta}u^-$ for
$0\le\theta\le1$, where $u^-=u(1-,\cdot)$. This preserves each
simple zero and its crossing direction, so the auxiliary numerator
remains nonzero. The product rule gives
\begin{equation}
 \frac{u_\theta-\ii u_\theta'/q}{u^--\ii (u^-)'/q}
 =\mathcal F^{-\theta}
    +\frac{\ii \theta u^- \mathcal F'}{q\mathcal F^{1+\theta}(u^--\ii (u^-)'/q)} .
\end{equation}
Since $|u^-|\le|u^--\ii (u^-)'/q|$, the ratio tends uniformly to
one on fixed intervals by Eq.~\eqref{eq:push8-bootstrap-join-size}
and the bound on $\mathcal F'$. Insert this interpolation into
a time interval whose length tends to zero, then rescale time
to $[0,2]$. This preserves the local uniform limit and its chosen
lift. Extend $W_A$ constantly from $\tau$ to zero.
Eq.~\eqref{eq:early-full-grid} identifies its lower-boundary
limit with that of $w_\delta$.

\begin{proposition}\label{prop:push7-envelope-nozeros}
Every admissible sequence has a subsequence such that
$\psi_A\to\psi_*$ and $w_\delta,W_A\to w_*$ locally uniformly,
including both time boundaries. The limit $w_*(s+\ii t)$ is
holomorphic inside the strip, extends analytically across both
edges, and has no zeros on the closed strip. Its logarithm has
a branch satisfying
\begin{align}
 \log w_*(s)&=\ii \psi_*(s),\\
 \operatorname{Im}\log w_*(s+2\ii )&=\psi_*(s)+\pi.
                        \label{eq:push7-limiting-log-boundaries}
\end{align}
\end{proposition}
\begin{proof}
Compactness follows from Eq.~\eqref{eq:mesh-holder},
Section~\ref{sec:push8-Lp-Robin} and
Eq.~\eqref{eq:microscopic-agreement}. Write $W=w_*$ and
$\psi=\psi_*$. The lower boundary has modulus one, so $W$
is nontrivial. An interior zero of multiplicity $m\ge1$ would
give a small surrounding circle whose image has winding number
$m$. Uniform convergence gives the same winding for $W_A$.
But $W_A$ extends continuously and without zeros over the disk,
so its boundary winding number is zero. This excludes interior
zeros. The lower-boundary modulus excludes zeros there as well.

Schwarz reflection extends $W$ across the lower edge by
$W(\overline z)=1/\overline{W(z)}$, so the boundary phase is
locally real analytic. For each real $s$, choose terminal nodes
tending to $s$. Uniform convergence and the nodal argument give
\begin{equation}
 W(s+2\ii )=-a(s)e^{\ii \psi(s)},\qquad a(s)\ge0.
\end{equation}
On a small lower half-neighborhood of the real axis, the quotient
\begin{equation}
 R(z)=W(z+2\ii )/W(z)
\end{equation}
is analytic, continuous up to the boundary and real nonpositive
there. The lower-edge extension makes its denominator nonzero.
Reflecting $R$ extends $W$ across the upper edge. Any zero there
has a finite positive order.

Suppose such a zero occurs at $s_*+2\ii$, of order $m$. Choose a
small lower half-disk of radius $\rho$ containing no other zero
of the extension. Move its upper endpoints to the nearest terminal
mass points, whose coordinates tend to $s_*\pm\rho$. Form a loop
from the lower semicircle, oriented left to right, and the upper
segment, oriented right to left. Its image under $W_A$ has winding
number zero. Along the lower arc, the argument increment converges
to that of $W$. On the upper segment, the continuous nodal lift
gives the exact increment
\begin{equation}
 -\{\psi_A(s_{\rm right})-\psi_A(s_{\rm left})\}.
\end{equation}
Passing to the amplitude limit equates the lower-arc increment
of $\arg W$ to $\psi(s_*+\rho)-\psi(s_*-\rho)$.
The factorization $W(z)=(z-s_*-2\ii )^mG(z)$, with
$G(s_*+2\ii )\ne0$, makes the first quantity $m\pi+O(\rho)$.
The second tends to zero by continuity of $\psi$. Letting
$\rho\downarrow0$ gives a contradiction, excluding upper-edge zeros.

The nonvanishing function $W$ has an analytic logarithm on the
simply connected strip. Choose its lower-boundary lift to be
$\ii \psi$. Uniform convergence through compact rectangles where
$W$ is nonzero passes the continued argument lifts to the limit.
The terminal nodal identities give
Eq.~\eqref{eq:push7-limiting-log-boundaries}.
\end{proof}

Thus $|w_\delta|$ is bounded below on each fixed closed rectangle
along an admissible sequence, for all sufficiently large $A$.
Otherwise a violating subsequence would have a limit with a zero.
The same conclusion holds for any fixed wider choice of $m$
supported in $(-1/4,1/4)$.

\section{Proof of Proposition~\ref{prop:paper-uniform-flux}}\label{app:heat-correction}

We derive the two orders of the spacing equation from one identity
for the logarithm of the projected field. The difference of the
boundary arguments determines the leading phase curvature.
The heat term and the first-stage drift determine its correction.
To pass to that correction, we first prove strong convergence of
the spatial logarithmic derivatives.

\subsection{Convergence of the spatial derivatives}
Fix an admissible sequence and take a subsequence supplied by
Proposition~\ref{prop:push7-envelope-nozeros}. Write $w=w_\delta$
without additional normalization. On a fixed closed rectangle,
choose $L=\log w$ with argument close to $\psi$ at time zero,
and continue across the join by the smaller argument increment.
Uniform convergence to the nonvanishing limit and
Eq.~\eqref{eq:projected-join-small} make this choice possible for
all sufficiently large $A$. Then $L\to L_*=\log w_*$ uniformly,
with the branch in Eq.~\eqref{eq:push7-limiting-log-boundaries}.
Define the trace errors
\begin{align}
 b_0(s)&=L(s,0)-\ii \psi(s),\label{eq:log-source}\\
 b_2(s)&=\operatorname{Im}L(s,2)-\psi(s)-\pi.
                                    \label{eq:log-terminal}
\end{align}
They are $O(\delta)$ in local $L^2$, and
$b_j/\delta\rightharpoonup0$ for $j=0,2$. At time zero, use
$\log(1+z)=z+O(|z|^2)$ with
$z=e^{-\ii \psi}r_{0,\delta}=o(1)$ uniformly. At time two,
\begin{equation}
 \sin b_2=-\frac{r_{2,\delta}}{|w(\cdot,2)|}.
\end{equation}
Here $b_2\to0$ uniformly and
$e^{-\ii \psi}W(\cdot,2)\to-|w_*(\cdot+2\ii )|$ locally uniformly.
Proposition~\ref{prop:boundary-traces} therefore gives the claimed
norm and weak limits. Uniform convergence of the multiplying
factors preserves those weak limits, and the quadratic remainders
are $o(\delta)$ in $L^2$.

For every bounded interval $I$, we will show
\begin{equation}\label{eq:strong-log-gradient}
 L_s\longrightarrow L_*'\quad\text{in }L^2(I\times[0,2]).
\end{equation}
Choose a real smooth compactly supported cutoff $\chi$ equal to
one on $I$, and set $z=\chi w$, $z_*=\chi w_*$. First,
$\delta w_s\to0$ uniformly on fixed intervals. To verify this,
reproduce $w$ with a wider smooth projection. The scaled derivative
of its kernel has integral zero, so local uniform convergence
gives the assertion, while Lemma~\ref{lem:phase-projection-locality}
controls its tails. Eqs.~\eqref{eq:push8-exact-scalar-projection}
and~\eqref{eq:small-drift}, together with the early-time estimate
in Section~\ref{sec:push8-Lp-Robin}, now give
\begin{equation}\label{eq:cutoff-equation-limit}
\begin{aligned}
 f:=\mathsf L_\delta z
 &=\chi\mathsf L_\delta w-\ii \chi'w-\delta\chi'w_s
                 -\tfrac\delta2\chi''w\\
 &\longrightarrow-\ii \chi'w_*
 \quad\text{in }L^2(\R\times[0,2]).
\end{aligned}
\end{equation}
Write $\mathsf L_\delta=\partial_t+\mathsf A_\delta$, where
$\mathsf A_\delta=\mathsf D_s+\delta\mathsf D_s^2/2$, and use
the spatial inner product
$\langle v,u\rangle=\int\overline v u\dd s$. Set
\begin{equation}
 E(t)=\langle z,\mathsf A_\delta z\rangle.
\end{equation}
Expanding the square of $z_t+\mathsf A_\delta z$ and integrating
on each time stage gives
\begin{equation}\label{eq:strip-square-identity}
 \int_0^2(\|z_t\|_2^2+\|\mathsf A_\delta z\|_2^2)\dd t
 =\int_0^2\|f\|_2^2\dd t+E(0)-E(2)+o(1).
\end{equation}
Indeed, spatial integration by parts gives
$2\operatorname{Re}\langle z_t,\mathsf A_\delta z\rangle=E'(t)$.
One may first integrate from positive time and then let that time
decrease to zero. For fixed $A$, the projected Gaussian formula
in Eq.~\eqref{eq:early-gaussian-evolution} supplies the traces of
$z$ and $z_s$ at zero. The jump contributes $o(1)$ by
Eq.~\eqref{eq:projected-join-small} and the polynomial derivative
bounds.

At either time boundary, write $e^{-\ii \psi}z=u_1+\ii u_2$ with
real $u_1,u_2$. Integration by parts gives
\begin{equation}
 \langle z,\mathsf D_s z\rangle
     =\int\psi'|z|^2\dd s-2\int u_2u_1'\dd s.
\end{equation}
The second term is $o(1)$, since
$\|u_2\|_2=O(\delta)$ by Proposition~\ref{prop:boundary-traces}
and $\delta\|u_1'\|_2=o(1)$. In the first term,
$\psi'\rightharpoonup\psi_*'$ by the local $H^1$ bound,
while $|z|^2$ converges uniformly on the fixed support. The
limiting boundary arguments identify this limit with
$\langle z_*,\mathsf D_s z_*\rangle$.

The remaining part of $E(t)$ is
$\delta\|z_s(t)\|_2^2/2$. Its terminal contribution to
Eq.~\eqref{eq:strip-square-identity} is nonpositive and may be
discarded in an upper bound. Its initial contribution tends to
zero because $\|z_s(0)\|_2=O(1)$. To prove that estimate,
reproduce $z(0)$, up to negligible error, with the wider projection
in Lemma~\ref{lem:phase-projection-locality}. On the principal
term $\chi e^{\ii \psi}$, the derivative is bounded in $L^2$.
On the $O_{L^2}(\delta)$ remainder, the differentiated projection
has operator norm $O(\delta^{-1})$.

It follows that the upper limit of the left side of
Eq.~\eqref{eq:strip-square-identity} is at most its value for
$z_*$ and $\delta=0$. Here we use
Eq.~\eqref{eq:cutoff-equation-limit} and the same identity for
$z_*$. Distributional testing identifies the weak limits of
$z_t$ and $\mathsf A_\delta z$ as $z_{*,t}$ and
$\mathsf D_s z_*$. The upper bound on the sum of squared norms
then gives strong convergence of both terms.

Choose a smooth symbol $m_+$ equal to one near $\supp M_1$
and supported in $(-1/4,1/4)$. The multiplier
\begin{equation}
 \frac{m_+(\delta\xi)}{1+\delta\xi/2}
\end{equation}
is uniformly bounded and tends pointwise to one. Applied to
$\mathsf A_\delta z$, it gives
$m_+(\delta\mathsf D_s)\mathsf D_s z$. By the derivative version
of Lemma~\ref{lem:phase-projection-locality}, this differs from
$\mathsf D_s z$ by $o_{L^2}(1)$. Plancherel's identity therefore
gives strong convergence of $z_s$ to $z_{*,s}$. Division by $w$,
which is uniformly separated from zero on the rectangle over $I$,
proves Eq.~\eqref{eq:strong-log-gradient}.

\subsection{Bounds on the interval used for integration}
The test identity below uses an interval growing logarithmically
with $q$. Set $R=6\log q$ and suppose $x_0/q\ge3R$.
Choose $p=1$ on $[-2R,2R]$ with support in $[-3R,3R]$.
Every mass point of slow coordinate $|s_1|\le R+2$ is then an
admissible reference with depth comparable to $D(x_0)$. The
fixed-interval estimates above hold uniformly over these references.
A sequence violating any such bound would itself satisfy the
hypotheses of the preceding compactness arguments.

Let $x_1=x_0+qs_1$ be one of these mass points. Write
$q_1=Q(x_1)$, $r=q_1/q$, $\Delta=q_1^2-q^2$, and
$d=q_1(q_1-q)$. In the coordinate $v=(s-s_1)/r$, a subscript
$1$ denotes the quantities centered at $x_1$. The definitions give
\begin{align}
 \psi(s)&=\psi(s_1)+dv+\psi_1(v),\label{eq:log-phase-change}\\
 U(s,t)&=r e^{-t\Delta/2+\ii \psi(s_1)+\ii dv} U_1(v,t).
                                      \label{eq:log-field-change}
\end{align}
The second formula uses $e^{-\ii q^2s_1}=e^{\ii \psi(s_1)}$.
Eq.~\eqref{eq:local-frequency-change} implies
\begin{equation}
 |\Delta|+|d|+\delta^{-1}|r-1|\le C(1+|s_1|).
\end{equation}
The same transformation applies to $w$ when $w_1$ is replaced
by a field $\widetilde w_1$ with the transformed spatial cutoff
and symbol $M_1(r\xi+r-1)$, where frequency is scaled by
$q_1^{-2}$. Indeed, after removing the exponential in
Eq.~\eqref{eq:log-field-change}, $\delta\mathsf D_s$ becomes
$rq_1^{-2}\mathsf D_v+r-1$. The cutoff $p(s_1+rv)$ is one
on a fixed enlargement of $|v|\le2$ and supported in
$|v|\le5R$ for large $q$. Its support is therefore covered by
the polynomial bounds at the new reference. On $|v|\le2$,
\begin{equation}\label{eq:shifted-projection}
 |\widetilde w_1-w_1|+q_1^{-2}|\partial_v(\widetilde w_1-w_1)|
       \le C|r-1|+O_N(\delta^N).
\end{equation}
To prove this, the difference of the two symbols is
$O(|r-1|)$ with all fixed derivatives on a common compact
support. Divide it by a wider symbol $(1-\xi)m_+(\xi)$,
where $m_+=1$ on that support. Two integrations by parts outside
a unit interval bound the integral norms of the resulting kernel
and its scaled derivative by $O(|r-1|)$. The wider projected
field is locally bounded by Appendix~\ref{app:heat-envelopes}.
Changes of cutoff and kernel tails are negligible by
Lemma~\ref{lem:phase-projection-locality}. This reasoning also
bounds projections with any fixed smooth symbol supported in
the narrower band, including one scaled derivative.

The field $\widetilde w_1$ is consequently bounded away from zero
on these rectangles. The logarithm on the full interval is given
locally by
\begin{equation}\label{eq:log-change}
 L(s,t)=\log r-\tfrac12 t\Delta+\ii \psi(s_1)+\ii dv
                        +\log\widetilde w_1(v,t).
\end{equation}
Choose the last logarithm close to $\log w_1$. At time zero,
Eq.~\eqref{eq:log-phase-change} makes the resulting argument
differ from $\psi(s)$ by $o(1)$. Thus the branches agree on
overlaps at the lower boundary. Continuation on each stage and
across the small jump preserves this agreement. In fact,
$|w|\ge ce^{-C(1+|s|)}$ on the full interval. The jump of $L$
is therefore still $O_N(\delta^N)$ by
Eq.~\eqref{eq:projected-join-small}.

Every unit interval $I_k=[k,k+1]$ meeting $[-R,R]$ is covered
by a reference rectangle, by Eq.~\eqref{eq:q-natural-gaps}.
With $\omega_k=1+|k|$, we obtain
\begin{align}
 \sup_{I_k\times[0,2]}|L|+\sup_{I_k}|\psi|&\le C\omega_k^2,\\
 \|L_s\|_{L^2(I_k\times[0,2])}&\le C\omega_k,\label{eq:log-gradient-growth}\\
 \|b_0\|_{L^2(I_k)}+\|b_2\|_{L^2(I_k)}&\le C\delta\omega_k.
                                        \label{eq:log-trace-growth}
\end{align}
Here the intervals are intersected with $[-R,R]$. To obtain the
first bound, Eq.~\eqref{eq:log-phase-change} bounds the phase
increment on each unit interval by $C\omega_k$. Sum these
increments from $\psi(0)=0$ and use Eq.~\eqref{eq:log-change}.
For the derivative bound, use Eq.~\eqref{eq:strong-log-gradient}
at the new reference and Eq.~\eqref{eq:shifted-projection}, noting
that $q_1^2|r-1|\le C\omega_k$. In the trace errors the phase
offsets cancel exactly, leaving the local errors, the source
term $\log r$, and the projection difference.

Define the residual
\begin{equation}
 R_A(s,t)=\frac{\mathsf L_\delta w}{\delta w}
                    +2\ii B_A\mathbf1_{(0,1)}(t).
\end{equation}
It tends uniformly to zero on fixed intervals of each stage and
satisfies $|R_A|\le C\omega_k^2$ on the rectangles above.
Indeed, in Eq.~\eqref{eq:push8-exact-scalar-projection},
$a(t)q(x_0+qs)-\delta B_A=O(\delta^2\omega_k)$. The
coefficient of $w_s$ is $O(\delta^2)$, and
$\delta w_s/w$ is bounded by Eq.~\eqref{eq:log-change} and
the scaled kernel estimate, with limit zero on fixed intervals.
The term containing $M_1'$, including its coefficient and divided
by $w$, is $O(\delta^3)$. Its transformed symbol is uniformly
smooth, and the factor in Eq.~\eqref{eq:log-field-change}
cancels. Finally, $\supp p'$ has distance at least $R$ from
$[-R,R]$. Lemma~\ref{lem:phase-projection-locality} and the
polynomial bounds on the cutoff support give
$R_\delta=O_N(\delta^N)$ there, also after division by $w$.

\subsection{A single identity for the two orders of the phase}
Continue to assume $x_0/q\ge18\log q$. For a real test function
$\varphi\in C_c^\infty(\R)$, we construct an analytic function
whose upper trace is real and whose upper trace minus the real
part of its lower trace equals $\varphi''$. These conditions
match the two logarithmic traces in Eqs.~\eqref{eq:log-source}
and~\eqref{eq:log-terminal}. Write $K_t(s)=K(s+\ii t)$ and define
\begin{equation}\label{eq:strip-test}
 \widehat K_t(\xi)=e^{(2-t)\xi}
       \frac{\xi^2}{2\sinh^2\xi}\,\widehat\varphi(\xi),
       \qquad 0\le t\le2,
\end{equation}
with the quotient interpreted as $1/2$ at zero. Fourier inversion
gives $\partial_tK_t=\ii \partial_sK_t$, and $K_2$ is real.
Taking the real part of $K_0$ replaces $e^{2\xi}$ by
$\cosh(2\xi)$. Since $1-\cosh(2\xi)=-2\sinh^2\xi$,
\begin{equation}\label{eq:strip-test-traces}
 K_2-\operatorname{Re}K_0=\varphi''.
\end{equation}
For every fixed $j$,
\begin{equation}\label{eq:strip-test-decay}
 |\partial_s^jK_t(s)|\le C_{j,\varphi}e^{-|s|}.
\end{equation}
To verify this estimate, move the Fourier contour to
$\operatorname{Im}\xi=1$ when $s>0$ and to $-1$ when $s<0$.
The singularity at zero is removable, and the nearest remaining
poles are at $\pm \ii \pi$. On the shifted contours, the multiplier
grows at most quadratically, uniformly in $t$. Repeated integration
by parts gives rapid decay of $\widehat\varphi$ throughout the
intervening strip, so the vertical sides vanish. The resulting
bounds are uniform when the tests have common compact support
and uniformly bounded derivatives.

On each time stage, the logarithm satisfies the exact equation
\begin{equation}\label{eq:log-heat}
 (\partial_t-\ii \partial_s)L
 =\delta\left\{\tfrac12(L_{ss}+L_s^2)
                 -2\ii B_A\mathbf1_{(0,1)}(t)+R_A\right\}.
\end{equation}
Choose a smooth cutoff $\chi_R$ equal to one on $[-R+1,R-1]$
and supported in $[-R,R]$, with uniformly bounded derivatives.
Integrate $\partial_t(\chi_RK_tL)$ over both stages and take
imaginary parts. The terms with one spatial derivative combine
to $\ii \chi_R\partial_s(K_tL)$. Their integral is
$O((1+R)^2e^{-R})=o(\delta)$, and the jump is negligible.
The errors $b_0,b_2$ contribute $o(\delta)$ as well. On fixed
intervals this follows from their weak limits after division by
$\delta$. Outside a fixed interval, use the summable bounds in
Eqs.~\eqref{eq:log-trace-growth} and~\eqref{eq:strip-test-decay}
and then enlarge the interval. Eq.~\eqref{eq:strip-test-traces}
and $\int K_2=\tfrac12\int\varphi$ give
\begin{equation}\label{eq:phase-both-orders}
 \int\psi\varphi''\dd s+\frac\pi2\int\varphi\dd s
  =\delta\,\operatorname{Im}\int_0^2\!\int_\R
      \chi_RK_t\left\{\tfrac12(L_{ss}+L_s^2)
                       -2\ii B_A\mathbf1_{(0,1)}(t)\right\}\dd s\,\dd t
   +o(\delta).
\end{equation}
The residual contributes $o(\delta)$ by its local limit and
polynomial growth bound. Integrate the $L_{ss}$ term once by
parts in $s$. Eq.~\eqref{eq:log-gradient-growth} bounds the
resulting integrals, while Eq.~\eqref{eq:strong-log-gradient}
also justifies passage to the limit in $L_s^2$. The same argument
applies to tests converging with all derivatives on a common
compact support, since their kernels obey the uniform decay
estimate in Eq.~\eqref{eq:strip-test-decay}.

Letting $A\to\infty$ in Eq.~\eqref{eq:phase-both-orders} first
gives $\psi_*''=-\pi/2$ in distributions. Thus
$\psi_*+\pi s^2/4$ is affine. This can also be seen by convolving
with a smooth approximate identity on compact intervals and
passing to the locally uniform limit. Since $\psi_*(0)=0$,
there is a real constant $\beta$ such that
\begin{subequations}\label{eq:leading-strip-phase}
\begin{align}
 \psi_*(s)&=-\frac{\pi s^2}{4}+\beta s,\\
 L_*(z)&=-\frac{\ii \pi z^2}{4}+\ii \beta z.
\end{align}
\end{subequations}
The second identity follows from the first by the identity theorem:
$L_*$ extends analytically across the lower edge and equals
$\ii \psi_*$ there.

For the next order, pass to a subsequence with $B_A\to B$ and
divide Eq.~\eqref{eq:phase-both-orders} by $\delta$. With
$z=s+\ii t$, the limiting heat term is
\begin{equation}
 \tfrac12\bigl(L_*''(z)+L_*'(z)^2\bigr)
       =-\frac{\ii \pi}{4}-\frac{\pi^2z^2}{8}
                          +\frac{\pi\beta z}{2}-\frac{\beta^2}{2}.
\end{equation}
For $j=0,1,2$, integration by parts shows that
$\int(s+\ii t)^jK_t(s)\dd s$ is independent of $t$. At time two,
$K_2$ is real, and its zeroth and first moments are half those
of $\varphi$, as follows from Eq.~\eqref{eq:strip-test} at zero
frequency. Consequently,
\begin{align}
 \operatorname{Im}\int zK_t(s)\dd s&=\int\varphi(s)\dd s,\\
 \operatorname{Im}\int z^2K_t(s)\dd s&=2\int s\varphi(s)\dd s.
\end{align}
The heat term acts for two time units and the drift for one.
Substitution therefore gives
\begin{equation}\label{eq:phase-curvature-limit}
 \frac1\delta\int\left(\psi\varphi''+\frac\pi2\varphi\right)\dd s
 \longrightarrow
 \int\left(-\frac\pi4-\frac{\pi^2s}{2}+\pi\beta-B\right)
                                            \varphi(s)\dd s.
\end{equation}
Although $\beta$ depends on the centering frequency, it cancels
when this identity is expressed in terms of the averaged frequency.

\subsection{From the phase to the spacing equation}
Fix $0\le x\le A-D_0$, put $D=A-x$, and choose a nearest mass
point $x_0$. Eq.~\eqref{eq:q-natural-gaps} gives
$|x-x_0|\le CD^{-1/3}$. The averaging interval in
Eq.~\eqref{eq:main-smoothed-frequency} has depth comparable to
$D$, because $\ell_A(x)=o(D)$ uniformly. On this interval the
gap bounds give $q_A\asymp D^{1/3}$ almost everywhere. The
averaging weights are nonnegative for sufficiently large $A$
and have integral one. This proves
Eq.~\eqref{eq:push8-global-smoothed-natural}.

Put $q=Q(x_0)\asymp D^{1/3}$, $\delta=q^{-2}$ and
$s_x=(x-x_0)/q=O(\delta)$. In the coordinate centered at $x_0$,
define
\begin{align}
 \psi(s)&=\Theta_A(x_0+qs)-\Theta_A(x_0)-q^2s,\\
 a(s)&=\ell_A(x_0+qs)/q,\\
 \overline\psi(s)&=\int_{-1}^1\varpi(v)\psi(s+a(s)v)\dd v.
\end{align}
Use the same formula for $\ell_A$ on a neighborhood of the
averaging interval when taking endpoint derivatives. On each
fixed bounded $s$ interval, Eq.~\eqref{eq:main-smoothing-width}
gives
\begin{subequations}\label{eq:phase-width-derivatives}
\begin{align}
 a(s)&\asymp1,\\
 |a'(s)|&\le C\delta,\\
 |a''(s)|&\le C\delta^2.
\end{align}
\end{subequations}
The constants may depend on the fixed positive averaging-width
parameter. No smallness assumption on that fixed parameter is
needed, since all phase estimates hold on arbitrary fixed enlarged
intervals. The even averaging kernel preserves affine functions,
so Eq.~\eqref{eq:main-smoothed-phase} gives
\begin{align}
 \overline\Theta_A(x_0+qs)&=\Theta_A(x_0)+q^2s+\overline\psi(s),\\
 \overline q_A(x)&=q\bigl(1+\delta\overline\psi'(s_x)\bigr),
                  \label{eq:phase-count-first}\\
 \overline q_A'(x)&=\delta\overline\psi''(s_x).
                  \label{eq:phase-count-second}
\end{align}

Write the averaging kernel as
\begin{equation}
 H(s,t)=\frac1{a(s)}\varpi\left(\frac{t-s}{a(s)}\right).
\end{equation}
For bounded $s$, this kernel and its first two $s$ derivatives
are uniformly bounded and supported in a fixed bounded interval
of $t$. The phase estimate in
Eq.~\eqref{eq:paper-phase-entry-regularity} therefore bounds
$\overline\psi''(s_x)$ uniformly. It applies with depth exponent
$1/8$, because $D\ge A^{1/4}$. In the central interval
$0\le x\le x_*$, we have $q\asymp A^{1/3}$, so
Eq.~\eqref{eq:phase-count-second} gives
Eq.~\eqref{eq:count-central-frequency-derivative}.

Now suppose $x_*\le x\le A-D_0$. The inequalities
$x_0\ge x_*-O(q^{-1})$ and $q\le CA^{1/3}$ give
$x_0/q\ge18\log q$ once the fixed $K_*$ is sufficiently large.
Also $q\log q=o(D)$, so all translated intervals remain at
polynomial depth. Pass to a subsequence with the limits in
Eq.~\eqref{eq:leading-strip-phase}, $B_A\to B$ and
$a(s_x)\to a_*>0$. The tests $\varphi_A(t)=H(s_x,t)$ have
integral one and converge with all derivatives, on common compact
support, to the even test $a_*^{-1}\varpi(t/a_*)$.

The first derivative of the average of the limiting polynomial
tends to $\beta$, because $s_x\to0$ and $a'=O(\delta)$.
Its second derivative is $-\pi/2+O(\delta^2)$. Indeed, the
only additional term produced by averaging its quadratic part is
\begin{equation}
 -\frac\pi4 a(s)^2\int_{-1}^1v^2\varpi(v)\dd v.
\end{equation}
The remainder $\psi-\psi_*$ tends uniformly to zero on the
support. The chain rule and the width derivative estimates give
\begin{equation}
 \|\partial_s^2H(s_x,\cdot)-\varphi_A''\|_\infty=O(\delta),
\end{equation}
because each term in the difference contains $a'$ or $a''$.
Replacing the second averaging derivative by $\varphi_A''$
therefore costs $o(\delta)$ on that remainder. Apply
Eq.~\eqref{eq:phase-curvature-limit} with $\varphi_A$ to obtain
\begin{align}
 \overline\psi'(s_x)&=\beta+o(1),\\
 \overline\psi''(s_x)&=-\frac\pi2+
            \delta\left(-\frac\pi4+\pi\beta-B_A\right)+o(\delta).
\end{align}
Substituting into Eqs.~\eqref{eq:phase-count-first}
and~\eqref{eq:phase-count-second} gives
\begin{align}
 \left(3\overline q_A(x)^2-\frac32\right)\overline q_A'(x)
 &=\left(3+(6\beta-\tfrac32)\delta+o(\delta)\right)
                      \overline\psi''(s_x)\\
 &=-\frac{3\pi}{2}-3\delta B_A+o(\delta).
\end{align}
The terms containing $\beta$ cancel. The constant contributions
$-3\pi/4$ and $3\pi/4$ at order $\delta$ also cancel.
Since $\delta B_A=\lambda x_0q$, $|x-x_0|=O(q^{-1})$ and
$\overline q_A(x)-q=O(q^{-1})$, we have
\begin{equation}
 q^2\lambda|x\overline q_A(x)-x_0q|
 \le C_M\frac{q^2+Aq}{A^2}=o(1).
\end{equation}
This proves Eq.~\eqref{eq:push8-global-smoothed-flux} along the
chosen subsequence. Every sequence of targets and bounded
multipliers has a subsequence with the limits used above.
Because $\delta\asymp D^{-2/3}$, a sequence violating
Eq.~\eqref{eq:paper-uniform-flux-remainder} would contradict the
same argument. The remainder is therefore uniform, completing
the proof of Proposition~\ref{prop:paper-uniform-flux}.


\end{document}